\documentclass[twocolumn,twocolappendix]{aastex631}

\usepackage{lipsum}
\usepackage{placeins}
\usepackage{amsmath}
\let\tablenum\relax
\usepackage{siunitx}
\usepackage{xfrac}
\usepackage[normalem]{ulem}
\usepackage{orcidlink}  
\usepackage{natbib}
\usepackage{graphicx}
\usepackage{booktabs}
\usepackage{rotating}

\definecolor{darkgreen}{RGB}{0,102,51}
\renewcommand{\textcolor}[2]{#2}
 
\newcounter{class3}
\newcounter{class1}
\newcounter{class0}
\shorttitle{From Inheritance to Reprocessing with JWST/MIRI}
\shortauthors{Prathap et al.}

\begin{document}



\title{From Inheritance to Reprocessing: Chemical Evolution of Protostellar Ices from Class 0 to Class I Revealed by JWST/MIRI}

\correspondingauthor{Liton Majumdar}
\email{liton@niser.ac.in, dr.liton.majumdar@gmail.com}

\author{Prathap Rayalacheruvu\,\orcidlink{0009-0001-6483-7366}}
\affiliation{Exoplanets and Planetary Formation Group, School of Earth and Planetary Sciences, National Institute of Science Education and Research, Jatni 752050, Odisha, India}
\affiliation{Homi Bhabha National Institute, Training School Complex, Anushaktinagar, Mumbai 400094, India}

\author{Liton Majumdar\,\orcidlink{0000-0001-7031-8039}}
\affiliation{Exoplanets and Planetary Formation Group, School of Earth and Planetary Sciences, National Institute of Science Education and Research, Jatni 752050, Odisha, India}
\affiliation{Homi Bhabha National Institute, Training School Complex, Anushaktinagar, Mumbai 400094, India}

\author{Ewine F. van Dishoeck\,\orcidlink{0000-0001-7591-1907}}
\affiliation{Leiden Observatory, Leiden University, PO Box 9513, 2300 RA Leiden, The Netherlands}
\affiliation{Max Planck Institut f{\"u}r Extraterrestrische Physik (MPE), Giessen-bachstrasse 1, 85748 Garching, Germany}

\author{Michael E. Ressler\,\orcidlink{0000-0001-5644-8830}}

\author{Adwin Boogert\,\orcidlink{0000-0001-9344-0096}}
\affiliation{University of Hawaii, Institute for Astronomy, 2680 Woodlawn Drive, Honolulu, HI 96822, USA}

\author{Karen Willacy\,\orcidlink{0000-0001-6124-5974}}
\affiliation{Jet Propulsion Laboratory, California Institute of Technology, 4800 Oak Grove Drive, Pasadena, CA 91109, USA}

\author{D. C. Lis\,\orcidlink{0000-0002-0500-4700}}
\affiliation{Jet Propulsion Laboratory, California Institute of Technology, 4800 Oak Grove Drive, Pasadena, CA 91109, USA}

\author{Yuan Chen\,\orcidlink{0000-0002-3395-5634}}
\affiliation{Leiden Observatory, Leiden University, PO Box 9513, 2300 RA Leiden, The Netherlands}
\affiliation{Max Planck Institut f{\"u}r Extraterrestrische Physik (MPE), Giessen-bachstrasse 1, 85748 Garching, Germany}

\author{Nashanty Brunken\,\orcidlink{0000-0001-7826-7934}}
\affiliation{Leiden Observatory, Leiden University, PO Box 9513, 2300 RA Leiden, The Netherlands}

\author{Katerina Slavicinska\,\orcidlink{0000-0002-7433-1035}}
\affiliation{Leiden Observatory, Leiden University, PO Box 9513, 2300 RA Leiden, The Netherlands}
\affiliation{Laboratory for Astrophysics, Leiden Observatory, Leiden University, PO Box 9513, 2300 RA Leiden, The Netherlands}

\author{S. Maitrey\,\orcidlink{0000-0003-3412-9454}}
\affiliation{Exoplanets and Planetary Formation Group, School of Earth and Planetary Sciences, National Institute of Science Education and Research, Jatni 752050, Odisha, India}
\affiliation{Homi Bhabha National Institute, Training School Complex, Anushaktinagar, Mumbai 400094, India}


\author{Sheng-Yuan Liu\,\orcidlink{0000-0003-4603-7119}}
\affiliation{Academia Sinica Institute of Astronomy and Astrophysics, PO Box 23-141, Taipei 106, Taiwan}

\author{Valentin J. M. Le Gouellec\,\orcidlink{0000-0002-5714-799X}}
\affiliation{Institut de Cienciès de l’Espai (ICE-CSIC), Campus UAB, Carrer de Can Magrans S/N, E-08193 Cerdanyola del Vallès, Spain}
\affiliation{Institut d’Estudis Espacials de Catalunya (IEEC), c/ Gran Capitá, 2--4, 08034 Barcelona, Spain}

\author{Alessio Caratti o Garatti\,\orcidlink{0000-0001-8876-6614}}
\affiliation{INAF – Osservatorio Astronomico di Capodimonte, Salita Moiariello 16, 80131 Napoli, Italy}

\author{\L{}ukasz Tychoniec\,\orcidlink{0000-0002-9470-2358}}
\affiliation{Leiden Observatory, Leiden University, PO Box 9513, 2300 RA Leiden, The Netherlands}




\begin{abstract}

The inheritance and reprocessing of interstellar ices during 
protostellar evolution remains poorly constrained, limiting our 
understanding of the chemical inventories available to forming 
planetary systems. We characterize the ice inventories of four 
embedded low-mass protostars spanning the Class~0--Class~I 
transition through global decomposition of JWST/MIRI-MRS 
absorption spectra using \texttt{INDRA}, comparing their 
abundances with cold-cloud \texttt{PEGASIS} models and 
comet~67P measurements. The total measured ice column density 
decreases by a factor of $\sim$10 from IRS2B to TMC1A. 
H$_2$O, CO, CO$_2$, NH$_4^+$, and NH$_3$ account for 
89--97\% of the measured ice inventory. Several volatile and 
complex organic species peak toward IRAS~2A and decline toward 
the Class~I sources, without a monotonic dependence on 
bolometric temperature. CO and CO$_2$ dominate the ice-phase 
carbon budget, while the refractory organic carbon fraction 
increases from $\sim$12--15\% in Class~0 to $\sim$18--24\% 
in Class~I sources. The NH$_4^+$/OCN$^-$ ratio varies little, 
whereas the central value of NH$_4^+$/NH$_3$ increases from 
$\sim$0.8 to $\sim$4.5, consistent 
with nitrogen retention in ammonium-bearing salts. CO$_2$ 
absorption profiles indicate thermal segregation or 
crystallization in three sources. Non-diffusive grain-surface 
chemistry models reproduce 64--90\% of detected species, 
compared with 30--64\% for diffusive models. Approximately 
42--70\% of the compared species agree with comet~67P 
abundances within an order of magnitude, with identical 
aggregate fractions (55\%) for both classes. Our findings 
support partial inheritance of molecular-cloud ices, with 
non-diffusive grain-surface chemistry providing an effective 
formation pathway under cold prestellar conditions, followed 
by selective preservation and reprocessing during protostellar 
evolution, with direct implications for the volatile and 
refractory organic reservoirs available to forming planetary 
systems.

\end{abstract}


\section{Introduction} \label{sec:intro}
Low-mass star formation originates within molecular clouds where dense regions of gas and dust collapse into cores and evolve to form protostellar systems \citep{tobin2024, vandishoeck2025}. The composition of ices in these protostellar systems holds fundamental \textcolor{red}{information} for understanding the chemical evolution that connects molecular clouds to planetary systems \textcolor{red}{\citep{boogert2015}}. Ices lock up the bulk reservoirs of volatile elements \textcolor{red}{in their envelopes during} the cold phases of star formation and provide a \textcolor{red}{fundamental} reservoir of molecular species that can subsequently become available in the gas and solid phases during the evolution toward protoplanetary disks and planetary systems \citep{rocha2024}. Characterizing these ice inventories is therefore essential for tracing the chemical evolution from molecular clouds to planetary bodies such as comets \citep{rocha2024,rayalacheruvu2025}.

The advent of the James Webb Space Telescope (JWST) has significantly expanded our ability to probe these icy reservoirs with unprecedented sensitivity and spectral coverage, enabling the detection and characterization of ice species and spectral features that were difficult to detect or disentangle with previous ground-based and space-based observations \citep{mcclure2023}. \textcolor{red}{Furthermore, JWST has opened new opportunities to investigate the ice composition of deeply embedded objects at earlier evolutionary stages, including prestellar cores and young protostars, providing new insights into the chemical evolution of star-forming regions \citep{vandishoeck2025}}. JWST's Near-Infrared Spectrograph (NIRSpec) and Mid-Infrared Instrument (MIRI) together provide broad wavelength coverage across the critical infrared vibrational modes of several ice species, covering approximately 2.3 to over 28 $\mu$m. This coverage enables detailed characterization and decomposition of ice absorption features and more comprehensive inventories of protostellar ices \textcolor{red}{\citep{yang2022,rocha2024, chen2024, brunken2024, rayalacheruvu2025}}. \textcolor{darkgreen}{Alternative spectral decompositions of JWST/MIRI 
ice observations have also been presented by \citet{turner2026}, based on laboratory measurements and astrochemical knowledge of ice chemistry.}

The ice inventory evolves with the physical and chemical conditions of the protostellar system. \textcolor{red}{These systems comprise a central protostar, an envelope, a rotationally supported disk, and bipolar outflow cavities that provide pathways for radiation to reach the envelope and influence ice processing.} Class 0 and Class I protostars represent distinct evolutionary stages with different physical properties, envelope masses, and timescales. Class 0 sources are deeply embedded, heavily accreting objects with most of their mass still in the envelope and are characterized by mid-infrared (mid-IR) ice absorptions, while Class I sources are more evolved with reduced envelope masses and emerging circumstellar disks and show signatures of warmed ices \citep{tyagi2025, tychoniec2024}. \textcolor{red}{Protostars} are primarily classified using the near-IR spectral index ($\alpha = d \log(\lambda F_{\lambda})/d \log \lambda$) and bolometric temperature ($T_{\mathrm{bol}}$) \citep{lada1987,andre1993,chen1995}: sources with $\alpha > 0$ are classified as Class I, while Class 0 and Class I correspond to $20\,\mathrm{K} < T_{\mathrm{bol}} < 70\,\mathrm{K}$ and $70\,\mathrm{K} < T_{\mathrm{bol}} < 650\,\mathrm{K}$, respectively. Class 0 sources can also be identified by $L_{\mathrm{submm}}/L_{\mathrm{bol}} > 0.005$ \citep{andre1993} and \textcolor{red}{are typically associated with molecular outflows driven by protostellar accretion and ejection processes}. These classifications are typically interpreted as an evolutionary sequence from heavily embedded protostars to pre-main-sequence stars, though viewing geometry can significantly influence the observed classification \textcolor{red}{ \citep{crapsi2008,sheehan2022b, tobin2024}}. 

\textcolor{red}{Since a fraction of the ice inventory may originate during the preceding molecular-cloud phase, chemical models provide a useful reference for examining the extent to which the observed protostellar ices can be produced under cloud-like conditions. In this context, \citet{maitrey2025} presented PEGASIS models of ice chemistry under physical conditions representative of the TMC-1 molecular cloud. The models include both diffusive and non-diffusive treatments of grain-surface chemistry, allowing the predicted ice composition to be examined under different assumptions about molecular mobility on grain surfaces. Also, \citet{jimenezserra2025} compared predictions from several astrochemical codes with JWST ice observations toward background stars in the Chamaeleon I molecular cloud, highlighting differences in predicted ice abundances and the sensitivity of chemical outcomes to the adopted model assumptions. Such cloud-chemistry models provide a useful baseline for assessing the potential inheritance of interstellar ices by protostellar envelopes, while subsequent protostellar evolution can introduce additional thermal and chemical processing.}

Recent JWST observations have revealed a rich and diverse ice chemistry in deeply embedded Class 0 protostars. The \textcolor{red}{JWST Observations of Young protoStars (JOYS)} survey has detected ice species ranging from the major components H$_2$O, CO$_2$, and CH$_4$ to CH$_3$OH and a growing inventory of COMs toward low-mass Class 0 sources such as NGC 1333 IRAS 2A and B1-c \textcolor{red}{\citep{rocha2024,chen2024,chen2026,rayalacheruvu2025,vandishoeck2025}}. Several icy COMs, including CH$_3$CHO (acetaldehyde), CH$_3$CH$_2$OH (ethanol), CH$_3$OCHO (methyl formate), and CH$_3$OCH$_3$ (dimethyl ether), have been identified in the 6.9--9.0 $\mu$m COM fingerprint region, together with HCOOH, SO$_2$, OCN$^-$, and HCOO$^-$ \citep{rocha2024,chen2024,rayalacheruvu2025}. The JOYS analysis confirms the presence of OCN$^-$ through its 7.6 $\mu$m band and identifies HCOO$^-$ as an important contributor to the 7.2 and 7.4 $\mu$m absorption features \textcolor{red}{\citep{chen2026, rayalacheruvu2025, slavicinska2025}}. Together with the ubiquitous NH$_4^+$ band near 6.85 $\mu$m, these species indicate the presence of ammonium salts formed through acid--base chemistry in the ice mantles. Furthermore, the global analysis of MIRI absorption spectra of IRAS 2A revealed a broad absorption feature from organic refractory materials extending from approximately 5.5 to 11 $\mu$m\textcolor{red}{, reminiscent of the C5 component found by \cite{boogert2008}}. These materials contain carbonyl, hydroxyl, amine, and C-H functional groups and could represent products of energetic processing of simpler ice constituents \citep{munozcaro2003,rayalacheruvu2025}. CO$_2$ ice toward \textcolor{red}{IRAS 2A, Ced 110 IRS4A, IRS4B, Per-emb 35, IRAS 20126 shows spectral signatures associated with thermal processing, ice segregation, and distillation \citep{rocha2024,rocha2025,rayalacheruvu2025, brunken2025}}. \textcolor{red}{These refractory organic components, ionic species, and COMs demonstrate the chemical diversity of protostellar ices, which JWST's sensitivity and broad infrared coverage enable us to characterize even toward faint targets.} The detection of HDO ice provides an additional constraint on the history of water. \textcolor{red}{JWST observations have detected HDO ice toward the Class 0 source B1-c, with HDO/H$_2$O ice ratios of approximately $4\times10^{-3}$ \citep{vandishoeck2025}.} These values are comparable to HDO/H$_2$O ratios measured in the warm gas of isolated low-mass protostars and young disks \textcolor{red}{\citep{jensen2019}}, supporting the possibility that a substantial fraction of protostellar water ice is inherited from earlier stages and survives into the disk \textcolor{red}{\citep{visser2009,cleeves2014}}.

Complementary JWST observations of Class I protostars indicate that ice chemistry established during the Class 0 phase can persist into more evolved stages while retaining signatures of thermal and dynamical processing. The EPISODE survey of the periodically accreting Class I source EC 53 identified the major ice species H$_2$O, NH$_3$, CO$_2$, CH$_3$OH, CO, and CH$_4$, along with the ionic species OCN$^-$ at 4.62 $\mu$m and NH$_4^+$ at 6.85 $\mu$m \textcolor{orange}{\citep{kim2026}}. Tentative contributions from HCOOH, H$_2$CO, CH$_3$COOH, CH$_3$CHO, CH$_3$CH$_2$OH, and NH$_2$CHO were also reported, with several of these species showing abundances relative to H$_2$O that are higher than those typically measured toward other embedded protostars \citep{kim2026}. After accounting for the silicate contribution, EC 53 shows no measurable variation in its ice absorption features between quiescent and outburst phases, suggesting that moderate accretion bursts do not substantially modify the bulk envelope ice reservoir \citep{kim2026}. \textcolor{red}{This does not exclude longer-term chemical effects of episodic accretion, as previous modeling and observations suggest that stronger or more prolonged bursts can thermally process CO$_2$ ice and leave persistent chemical signatures \citep{kim2012}}. Evidence for thermal processing is seen toward the intermediate-mass Class 0/I source HOPS 370, where the double-peaked $^{13}$CO$_2$ feature has been attributed to ice segregation resulting from thermal processing \citep{brunken2024}. The same source also shows tentative detections of the nitrile-bearing species CH$_3$CN and C$_2$H$_5$CN, whose consistency between gas- and ice-phase abundances has been interpreted as evidence for an origin in the cold prestellar phase \citep{nazari2024}. HDO ice has further been detected and spectrally resolved toward HOPS 370, requiring both amorphous and crystalline components and yielding an HDO/H$_2$O ice ratio of $\sim4.6\times10^{-3}$, comparable to that measured toward the more massive protostar IRAS 20126+4104 \citep{slavicinska2024}. Similarly, the isolated low-mass Class 0/I source L1527 shows both amorphous and crystalline HDO ice, with an HDO/H$_2$O ratio of $\sim4\times10^{-3}$. Its CH$_3$OH ice abundance also falls within the range measured in pre-JWST samples dominated by Class I protostars \citep{slavicinska2025b}. Together, these observations indicate that inherited molecular inventories, ionic chemistry, and deuterium fractionation can persist into the Class I phase while crystalline HDO, segregated CO$_2$, and other signatures reveal continued thermal and accretion-driven processing.

The Class 0--Class I transition is a critical stage in which inherited interstellar ices, including H$_2$O, CO, CH$_3$OH, and OCS formed through grain-surface reactions in prestellar cores, undergo further evolution \citep{andre2000,dunham2014,boogert2015,mcclure2023,yang2022}. \textcolor{red}{As the system evolves toward the Class I stage, changes in the envelope structure and temperature distribution can lead to increased thermal processing, desorption of volatile species, and chemical modification of the remaining ices. Thermal and radiative processes, including UV and X-ray irradiation, can contribute to this evolution, with their effects depending on the local physical conditions and the degree of shielding. These processes can also influence the formation of complex organic molecules and the delivery of material to the nascent disk \citep{brunken2024, brunken2025, nazari2024, vanthoff2023}. The ices inherited from the prestellar phase and retained in Class 0 envelopes contribute to the material available for incorporation into emerging disks, which can already form during this stage. As the system evolves through the Class I stage, continued material transport, together with thermal and chemical processing, influences the composition of the material incorporated into planetesimals, comets, and ultimately, the volatile and organic content of planets \citep{oberg2011, drozdovskaya2016, drozdovskaya2019}.} \textcolor{darkgreen}{For example, the splitting of the 15\,$\mu$m CO$_2$ bending mode is a long-established tracer of heated ices: the splitting was first seen in ISO spectra and reproduced in laboratory experiments on $^{12}$CO$_2$ and $^{13}$CO$_2$, and is attributed to CO$_2$ segregation or crystallization during warming \citep{gerakines1999, ehrenfreund1999, boogert2000, kim2012, brunken2024}.} This evolution from inheritance to reprocessing and disk incorporation constrains the volatile and organic inventory available to forming planetary systems and its implications for prebiotic chemistry \citep{oberg2021,drozdovskaya2019,bergin2024}.


In this study, we analyze JWST ice absorption spectra and column densities of major and minor ice species toward Class~0 and Class~I protostars to investigate differences in their ice composition and constrain their physical and chemical evolution. Section~\ref{sec:observations} describes the sources and observations, Section~\ref{sec:methodology} presents the column-density estimation method, Section~\ref{sec:results} presents the spectral fitting results and derived ice column densities, and Section~\ref{sec:discussions} discusses the ice chemistry and thermal processing, and examines the chemical links from inheritance to reprocessing across the protostellar evolutionary sequence. Section~\ref{sec:conclusion} summarizes the main conclusions.

\section{Observations}\label{sec:observations}
\begin{figure}[htbp]
	\centering
	\includegraphics[width=\linewidth]{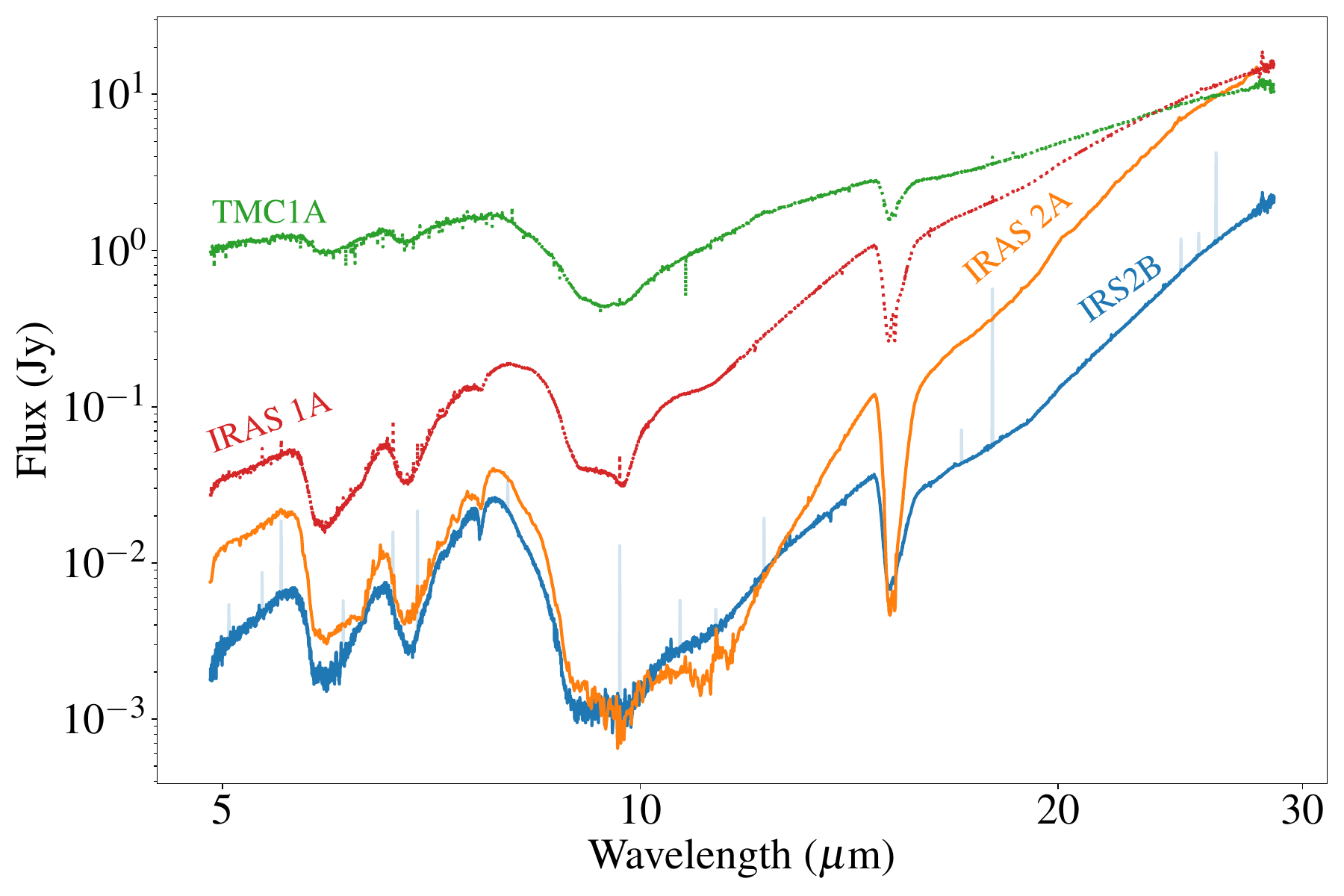}
	\caption{\textcolor{red}{JWST/MIRI-MRS spectra of the target protostars spanning the Class 0 and Class I evolutionary stages. Solid and dotted lines denote Class 0 and Class I sources, respectively.}
}
	\label{fig:flux_plot}
\end{figure}

Our sample consists of four embedded low-mass protostars, comprising two Class 0 and two Class I sources that are shown in the Figure \ref{fig:flux_plot}. The Class 0 sources are NGC 1333 IRAS 2A (Per-emb 27; $T_{\rm bol}=69$ K, $L_{\rm bol}=19\,L_\odot$) and L1448--IRS2B (Per-emb 22B; $T_{\rm bol}=43$ K, $L_{\rm bol}=3.6,L_\odot$), while the Class I sources are NGC 1333 IRAS 1A (Per-emb 35A; $T_{\rm bol}=103$ K, $L_{\rm bol}=9.1,L_\odot$) and TMC1A (IRAS 04365+2535; $T_{\rm bol}=189$ K, $L_{\rm bol}=2.7,L_\odot$). The bolometric temperatures and luminosities are from \citet{tobin2016}, except for TMC1A, for which we adopt the values reported by \citet{vandishoeck2025}. The ice absorption analysis of NGC 1333 IRAS 2A was presented in \citet{rayalacheruvu2025} and is incorporated here as part of the comparative sample. The three Perseus sources are located at a distance of 293 pc, whereas TMC1A is located in the Taurus Molecular Cloud at a distance of 140 pc.

The sources were observed with the JWST/MIRI-MRS as part of two Guaranteed Time Observation (GTO) programs: GTO 1236 (JOYS+; PI M. E. Ressler) and GTO 1290 (JOYS; PI E. F. van Dishoeck). NGC 1333 IRAS 2A, L1448--IRS2B, and NGC 1333 IRAS 1A were observed as part of JOYS+, while TMC1A was observed as part of JOYS. The MIRI-MRS observations provide integral-field spectroscopy over 4.9-28.6 $\mu$m, covering the mid-infrared ice absorption features considered in this work.

The JOYS and JOYS+ observations were reduced following the procedures described by \citet{vangelder2024a,vangelder2024}. For TMC1A, the MIRI-MRS observations have a total integration time of 600 s, with three MRS sub-bands observed using 36 groups in FASTR1 readout mode and two dither positions. The data were processed using the standard JWST calibration pipeline, including detector calibration, fringe correction, background subtraction, flux calibration, and spectral-cube reconstruction. The resulting MIRI-MRS spectra provide a consistent data set for comparing the mid-infrared ice absorption features across the four protostars.

\section{Methodology} \label{sec:methodology}
\begin{figure*}[htbp]
	\centering
	\includegraphics[width=\textwidth]{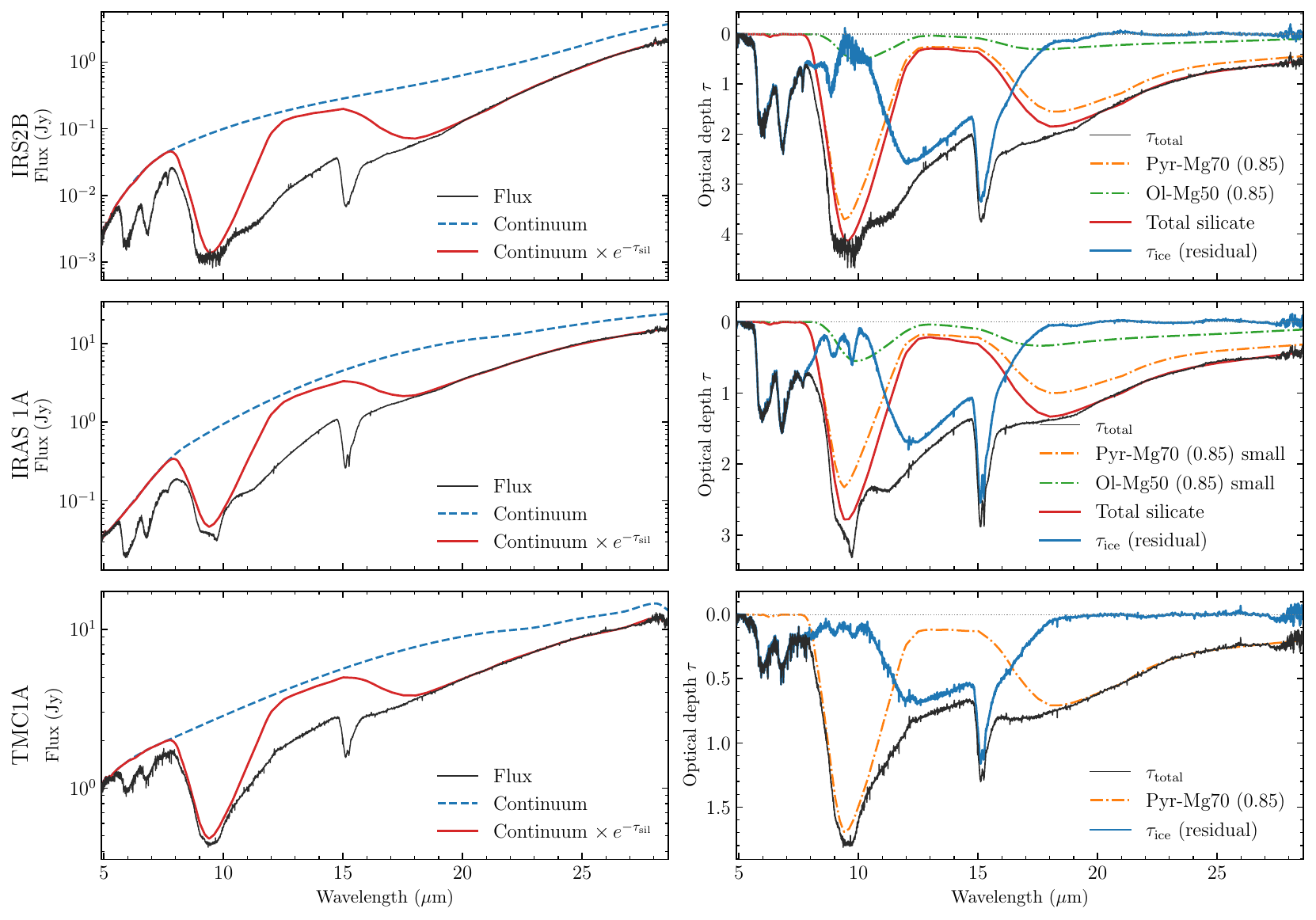}
    \caption{Silicate-aware continuum determination for the target protostellar spectra. \textbf{Left:} Observed spectrum (black), intrinsic continuum (blue dashed) \textcolor{red}{inferred after the modelling of} continuum attenuated by the best-fitting silicate absorption profile (red). \textcolor{red}{The silicate model comprises either amorphous olivine or amorphous pyroxene mixed with carbon, with the silicate mass fraction fixed at 0.85 for all models (values in parentheses in the legend).} \textbf{Right:} Decomposition of the total silicate optical depth into amorphous pyroxene and olivine components, with the residual optical depth (blue) after silicate removal, used to analyse ice absorption.}
	\label{fig:silicatecontinnum}
\end{figure*}

In this study, we use \texttt{INDRA 2.0}, an updated version of \texttt{INDRA 1.0} (Ice-fitting with NNLS-based Decomposition and Retrieval Algorithm), originally introduced by \citet{rayalacheruvu2025}.\footnote{\texttt{INDRA~2.0} has yet to be released as open-source software. Researchers may obtain access upon reasonable request by contacting the corresponding author at the 
email address listed in this article.} \texttt{INDRA 2.0} incorporates a Graphical User Interface (GUI) and provides a streamlined workflow for ice spectral analysis, covering the full fitting process from the preparation of observed and laboratory spectra to spectral decomposition, ice column-density estimation, and the quantification of statistical uncertainties.

\begin{figure*}[htbp]
	\centering
	\includegraphics[width=\textwidth]{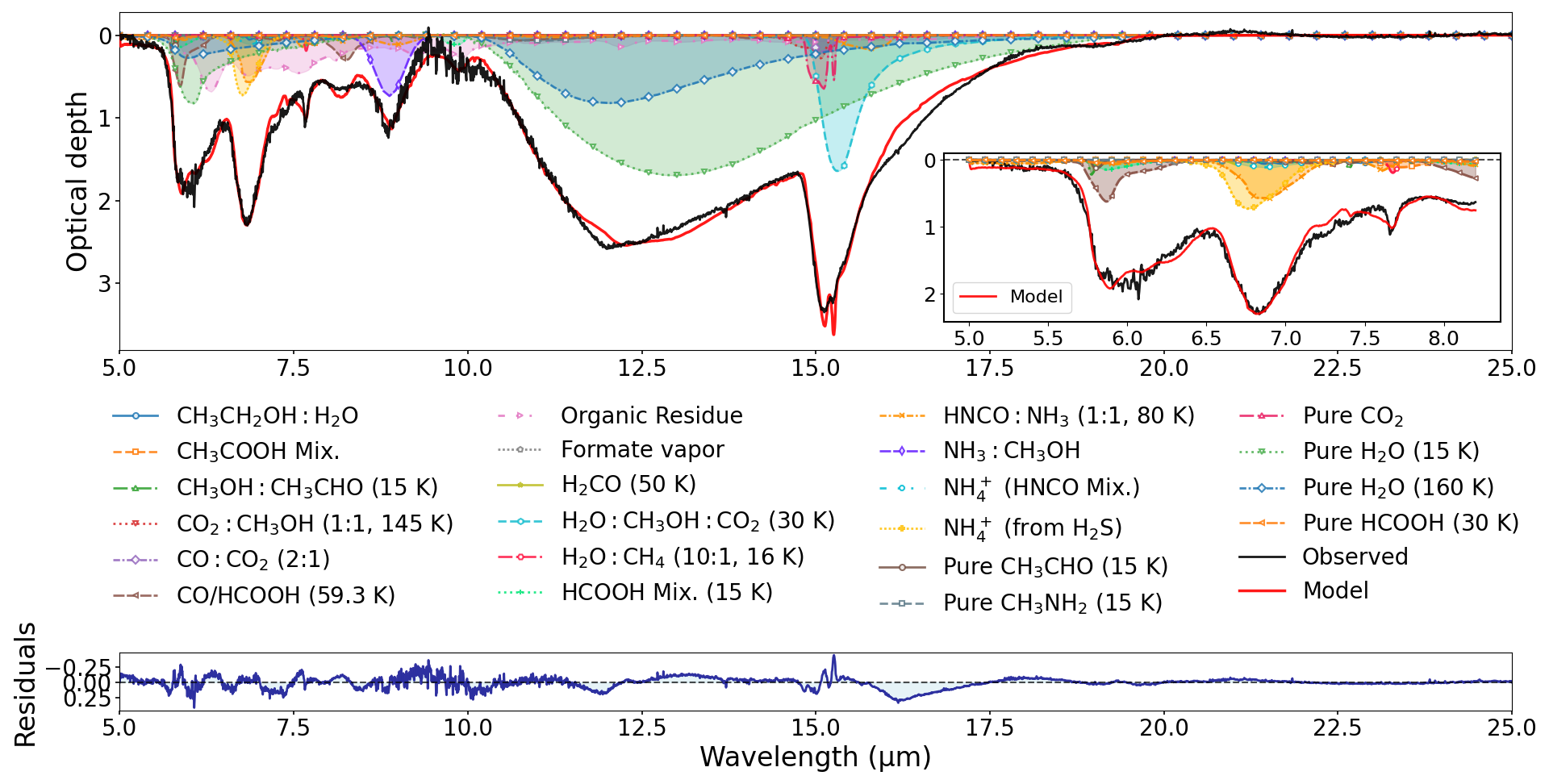}
	\caption{Spectral decomposition of the Class 0 protostar IRS2B. The observed MIRI-MRS optical depth spectrum is shown in black whereas the modelled spectrum is shown in red. The solution components are shown in the legend using different line styles and markers. The inset highlights the $5$-$8.2,\mu\mathrm{m}$ region, while the bottom panel shows the residual between the observed spectrum and the best-fit model.
}
	\label{fig:IRS2Bicefit}
\end{figure*}
Ice absorption features in protostellar sources are typically superposed on the source continuum, which is shaped by the source flux. To isolate the intrinsic ice features, the continuum and silicate absorption must be removed. In \cite{rayalacheruvu2025}, we performed these steps sequentially, following \cite{rocha2024}. However, continuum estimation and silicate removal are not independent problems: uncertainties in the adopted continuum affect the inferred silicate absorption, while the silicate contribution influences the recovered continuum. These uncertainties propagate into the derived ice optical depths and column densities. This is particularly important because MIRI spectra contain H$_2$O, CO$_2$, and complex organic molecule (COM) absorption features that overlap with silicate absorption near 9.8 and 18~$\mu$m. For example, uncertainties in the continuum and silicate subtraction can alter the apparent strengths of the H$_2$O bending and libration modes near 6 and 13~$\mu$m, respectively, affecting their consistency with laboratory ice spectra and, consequently, the overall ice fitting. \textcolor{red}{To address this coupling, we iteratively model the continuum and silicate absorption. The observed spectrum is represented as
\begin{equation}
F_{\rm obs}(\lambda)=F_{\rm cont}(\lambda)
\exp\!\left[-\sum_k a_k\tau_{{\rm sil},k}(\lambda)\right]
\exp\!\left[-\tau_{\rm ice}(\lambda)\right],
\end{equation}
where $F_{\rm cont}(\lambda)$ is the intrinsic continuum, $\tau_{{\rm sil},k}(\lambda)$ are the adopted silicate optical-depth profiles, $a_k\geq0$ are their scaling factors, and $\tau_{\rm ice}(\lambda)$ is the residual ice optical depth. The continuum is constructed using a piecewise cubic Hermite interpolating polynomial (PCHIP) of $\ln F_{\rm cont}$ through user-defined anchor points and five automatically generated knots beyond 20~$\mu$m. In this long-wavelength region, ice absorption is assumed to be negligible, allowing the continuum and silicate scaling factors to be constrained iteratively. A third-order polynomial in $\ln F_{\rm cont}$ is used only to initialise the fitting procedure, which converges when the fractional change falls below $10^{-5}$. The continuum is constrained to lie at or above the observed flux. The total optical depth is then calculated as
\begin{equation}
\tau_{\rm total}(\lambda)=\ln\!\left(\frac{F_{\rm cont}(\lambda)}{F_{\rm obs}(\lambda)}\right),
\end{equation}
and the scaled silicate contribution is subtracted to obtain $\tau_{\rm ice}(\lambda)$. We estimate uncertainties using bootstrap realisations in which the continuum-anchor fluxes and wavelengths are perturbed by 2\% and 0.02~$\mu$m, respectively. This approach provides a consistent decomposition of the observed spectrum while retaining the simplifying assumptions inherent in the adopted continuum and silicate profiles.} 

Prior to ice fitting, the laboratory spectra are prepared within the \texttt{INDRA 2.0} framework. The current \texttt{INDRA 2.0} database contains more than 1161 laboratory ice spectra compiled from publicly available resources, including the Leiden Ice Database\footnote{\url{https://icedb.strw.leidenuniv.nl}}, NASA Cosmic Ice Laboratory\footnote{\url{https://science.gsfc.nasa.gov/691/cosmicice/spectra.html}}, UNIVAP\footnote{\url{https://www1.univap.br/gaa/nkabs-database/data.html}}, and the Optical Constants Database\footnote{\url{https://ocdb.smce.nasa.gov/}}. The database spans a broad range of pure and mixed ice compositions measured at different temperatures, providing the diversity required to represent the ice environments of both Class 0 and Class I protostars. \textcolor{red}{Before incorporating the laboratory spectra into the analysis, each spectrum is inspected for baseline variations and other potential spectral artefacts. Baseline variations are addressed as discussed in Appendix C of \cite{rayalacheruvu2025}, while the spectra are also checked for noise that could affect their subsequent analysis}. \texttt{INDRA 2.0} provides dedicated tools for performing these corrections and for identifying potential ice contributors within selected wavelength regions. Laboratory spectra that reproduce individual or localized absorption features can therefore be retained as candidate components for the subsequent global fitting. The resulting curated spectral library is then used to identify the combination of ice components that best reproduces the observed optical-depth spectrum.

\par
\textcolor{red}{
Once the observed optical-depth spectrum and the curated laboratory spectra are prepared, we perform the ice fitting using \texttt{INDRA 2.0}. The fitting employs the weighted Non-Negative Least Squares (NNLS) algorithm described in \citet{rayalacheruvu2025}, which determines the non-negative scaling factors of the laboratory ice spectra by minimizing the weighted squared residuals, as expressed in Equation~\ref{eq:nnls}.
\begin{equation}
\label{eq:nnls}
\min_{\mathbf{x} \geq 0}
\sum_{i=1}^{n} w_i^2
\left( y_i - \sum_{j=1}^{m} A_{ij} x_j \right)^2 .
\end{equation}
Here, \(y_i\) is the observed optical depth at the \(i\)-th spectral channel, \(A_{ij}\) is the optical depth of the \(j\)-th laboratory ice spectrum at that channel, \(x_j\) is its non-negative scaling factor, and \(w_i\) is the corresponding weight. Following the empirical noise-estimation approach described in \citet{rayalacheruvu2025}, based on the method of \citet{chen2024}, we estimate the noise from multiple spectral regions relatively free of strong absorption features. In each region, baseline variations are modelled and removed using an appropriate polynomial, and the noise level is estimated from the standard deviation of the resulting residual optical-depth values:
\begin{equation}
\label{eq:sigma}
\sigma_k =
\sqrt{\frac{1}{N_k}
\sum_{i=1}^{N_k}
(y_i^{\mathrm{res}}-\bar{y}_k^{\mathrm{res}})^2},
\end{equation}
where \(y_i^{\mathrm{res}}\) is the polynomial-subtracted optical depth at the \(i\)-th spectral channel in the \(k\)-th selected region, \(\bar{y}_k^{\mathrm{res}}\) is the mean residual optical depth in that region, and \(N_k\) is the number of spectral channels included. The noise estimates obtained from the selected regions are averaged to obtain a representative empirical noise level, \(\sigma\), for the spectrum. The weights are then defined as \(w_i=1/\sigma\) when a single noise estimate is applied across the fitted wavelength range. This approach accounts for baseline fluctuations and provides an empirical estimate of the spectral noise without assuming a fixed fractional uncertainty across the entire spectrum.}
These coefficient bounds were propagated to the estimation of column densities, calculated as:

\begin{equation}
	N_{\text{ice}} = \frac{1}{A} \int_{\nu_1}^{\nu_2} \tau_{\text{lab}}(\nu) \, d\nu,
	\label{eq:colden}
\end{equation}

where \( A \) is the vibrational mode band strength and \( \tau_{\text{lab}}(\nu) \) is the laboratory-measured optical depth of the corresponding ice component. Band strength values were adopted from the literature and include typical uncertainties of 15\% for pure ices and up to 30\% for mixed ices (\citealt{rachid2022, slavicinska2023, rocha2024, brunken2024}). \textcolor{darkgreen}{The CO ice column densities were not derived from the MIRI spectra but are adopted from \citet{brunken2024b}; no uncertainties are available for them, so CO is shown without error bars and is not included in the significance estimates below}.
\subsection{Statistical significance of the fitted components}
\label{subsec:significance}
A non-zero NNLS coefficient does not by itself show that a component is required by the data.
We therefore assessed each component in two ways. (i) The observational noise was estimated
directly from each spectrum with a robust second-difference estimator
\citep[DER\_SNR;][]{stoehr2008} in a sliding $0.5\,\micron$ window, allowing for the correlation
between neighbouring channels, and the best-fit model was refitted $10^3$ times after adding
correlated Gaussian noise of this amplitude \citep[parametric bootstrap;][]{efron1979}; the
significance is the signal-to-noise ratio of a coefficient, i.e.\ its value divided by the scatter of its refitted values (the refits use the same weights as the original fit).
(ii) Each component was removed in turn, the remaining ones were refitted, and the increase in
the residual was tested with an $F$-test in which the residual variance was scaled to
$\chi^2_{\rm red}=1$ and the number of channels was replaced by the effective number of
independent channels given by the residual autocorrelation \citep{bretherton1999}. The first
measure is the significance if the laboratory spectra describe the ices exactly, whereas the
second treats the mismatch between laboratory and observed band profiles as an additional, correlated uncertainty. Both tests include only the spectral noise and this mismatch; the continuum, silicate and band-strength uncertainties enter the column-density errors but not the significance, \textcolor{darkgreen}{and no correction was applied for testing several components.}
\subsection{Upper limits for undetected species}
\label{subsec:upperlimits}
\textcolor{darkgreen}{For species whose fitted contribution lies below its $3\sigma$ detection threshold, or that were not required in a given source, we derive $3\sigma$ upper limits. As in \citet{oberg2008}, the limit is the largest amount of ice that could be hidden within the noise. We implement this by scaling the laboratory optical-depth spectrum until its peak, at the diagnostic band $\lambda_{\rm b}$, equals three times the local noise,
\begin{equation}
x_{\rm ul} = \frac{3\,\sigma(\lambda_{\rm b})}{\tau_{\rm lab}(\lambda_{\rm b})},
\label{eq:xul}
\end{equation}
and the scaled profile is integrated with the band strength as in Equation~\ref{eq:colden},
\begin{equation}
N_{\rm ul} = \frac{x_{\rm ul}}{A}\int_{\nu_1}^{\nu_2}\tau_{\rm lab}(\nu)\,d\nu .
\label{eq:nul}
\end{equation}
Here $\sigma(\lambda_{\rm b})$ is the local, data-only noise obtained with the second-difference estimator of Section~\ref{subsec:significance}. For fitted species this is equivalent to $N_{\rm ul}=N_{\rm fit}\,3\sigma(\lambda_{\rm b})/\tau_{\rm fit}(\lambda_{\rm b})$, where $\tau_{\rm fit}(\lambda_{\rm b})$ is the peak optical depth of the fitted component, and carries the band strength adopted in the fit. A fitted value below its threshold is quoted as an upper limit equal to that threshold. For species not fitted toward a source, the laboratory component fitted toward the other sources is used, so those limits assume the same ice composition and temperature; for CH$_3$NH$_2$ this is the amorphous 15~K component fitted toward IRS2B, whose strongest band is the NH$_2$ wag at 11.06~$\mu$m \citep{rachid2021}. For CH$_3$OH, whose 9.74~$\mu$m band is blended with the silicate feature, a Gaussian profile of width 20~cm$^{-1}$ was adopted. Limits are expressed relative to $N({\rm H_2O})$. Because the $6$--$10~\mu$m region is limited by the mismatch between laboratory and observed profiles rather than by noise, the limits quoted here are noise-based and represent the formal sensitivity; limits that adopt the larger of the noise and the local residual rms are higher by factors of $\sim$2--6. The noise-based upper limits therefore represent lower bounds on the true detection threshold in this spectral region.}

\begin{figure*}[htbp]
	\centering
	\includegraphics[width=\textwidth]{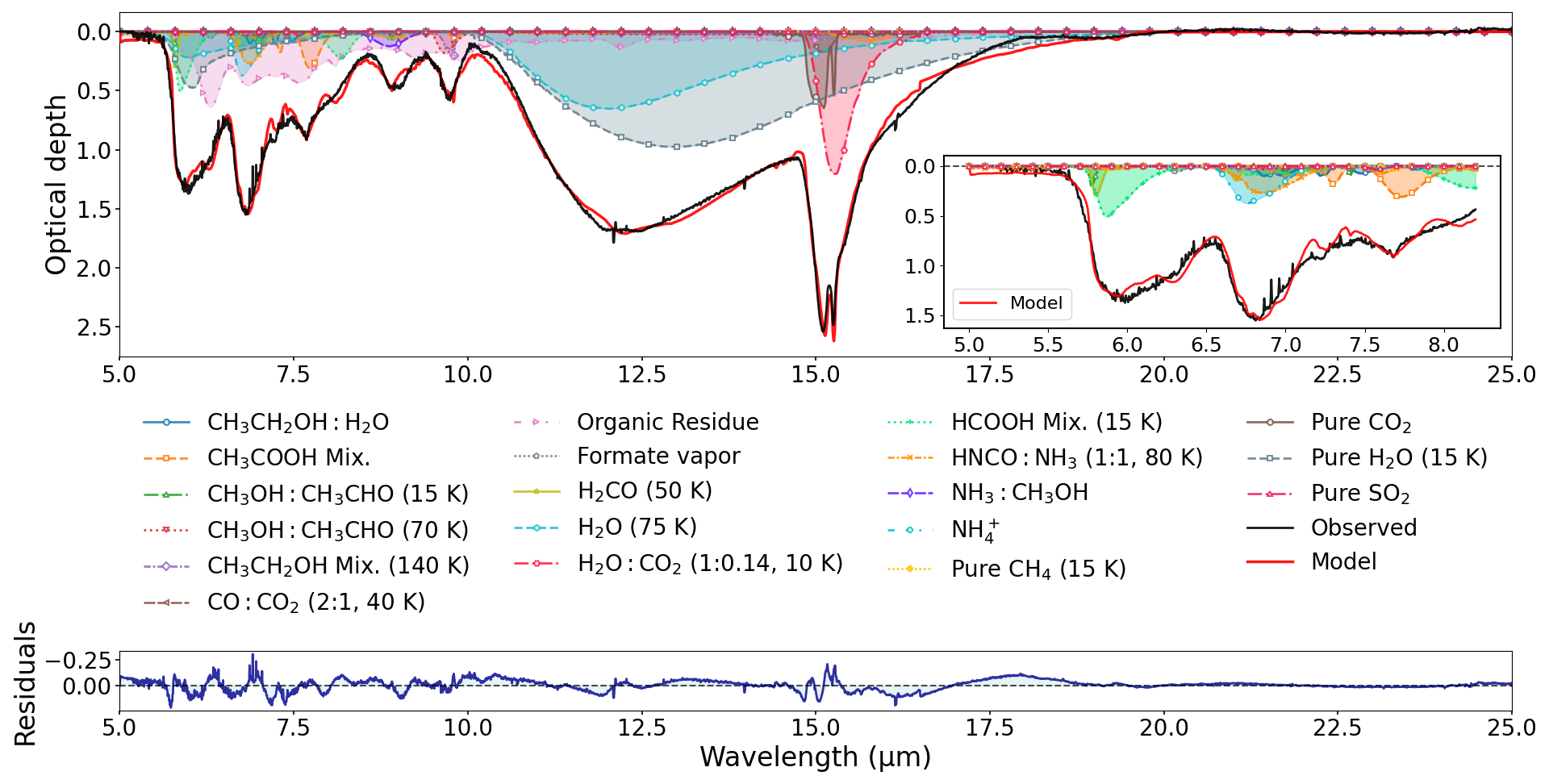}
	\caption{Spectral decomposition of the Class I protostar IRAS 1A. The observed MIRI-MRS optical depth spectrum is shown in black whereas the modelled spectrum is shown in red. The solution components are shown in the legend using different line styles and markers. The inset highlights the $5$-$8.2,\mu\mathrm{m}$ region, while the bottom panel shows the residual between the observed spectrum and the best-fit model.}
	\label{fig:IRAS1Aicefit}
\end{figure*}

\begin{figure*}[tbp]
	\centering	\includegraphics[width=\linewidth]{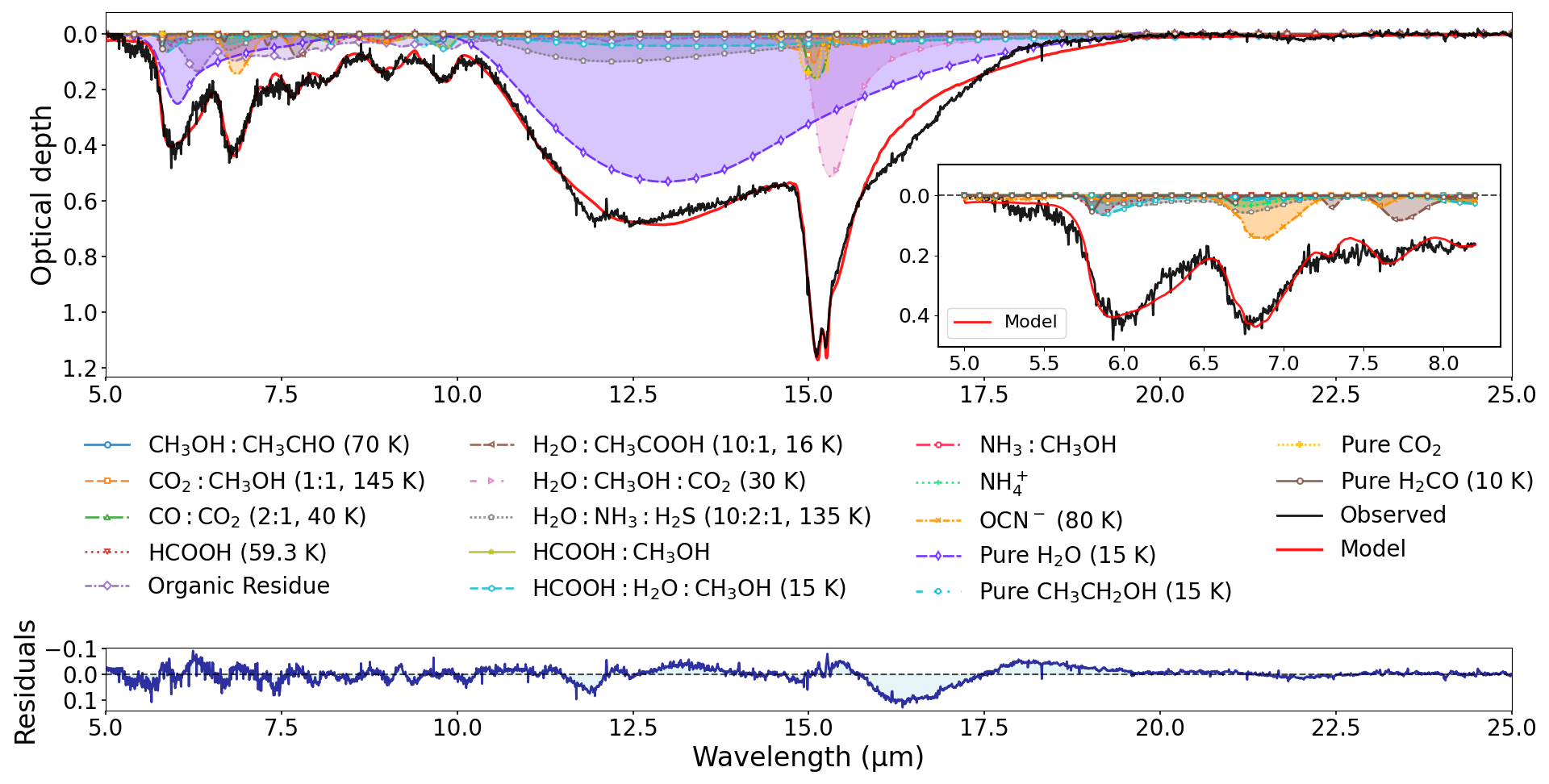}
	\caption{Spectral decomposition of the Class I protostar TMC1A. The observed MIRI-MRS optical depth spectrum is shown in black whereas the modelled spectrum is shown in red. The solution components are shown in the legend using different line styles and markers. The inset highlights the $5$-$8.2,\mu\mathrm{m}$ region, while the bottom panel shows the residual between the observed spectrum and the best-fit model.}
	\label{fig:TMC1Aicefit}
\end{figure*}
\section{Results} \label{sec:results}
In this section, we present the MIRI analysis of the target sources, including their continuum SEDs, the silicate opacity models applied, and the derived ice column densities. We further compare the inferred ice abundances with the evolutionary diagnostics to assess the physical conditions of these sources.
\subsection{Continuum and Silicate Removal} \label{subsec:continuum_silicate}
The broad silicate absorption bands at around 9.7 and 18 $\mu$m strongly modify the mid-IR continua of the embedded protostars. As shown in Figure \ref{fig:silicatecontinnum}, the intrinsic continuum inferred from the SED is substantially higher than the observed flux across the 8-13 $\mu$m region, with the difference being largest for IRS2B and smallest for TMC1A among the three target sources. Applying the fitted silicate attenuation to the intrinsic continuum produces an optical depth \textcolor{red}{spectrum} that preserves the minor ice absorption bands while also allowing the simultaneous fitting of broad H$_2$O bands as discussed in the Section \ref{subsec:icefitting}. \textcolor{red}{ This treatment is consistent with recent JWST analyses that emphasize the importance of accurately accounting for the underlying continuum and silicate absorption when deriving ice optical-depth spectra. For example, \cite{gieser2026} simultaneously considered the silicate absorption and broad H$_2$O ice absorption in their analysis, while \cite{thompson2026} demonstrated that the adopted continuum and radiative-transfer treatment can significantly affect the derived optical depths, particularly across the 6--10~$\mu$m region where weaker ice features are superposed on the broad H$_2$O and silicate absorption profiles. These studies therefore provide a useful context for the coupled continuum, silicate, and ice treatment adopted here.}

The silicate profiles also require different effective grain populations. IRS2B is well reproduced by a model extending to grain radii of $\sim1~\mu$m, whereas IRAS 1A requires a substantially smaller grain population spanning 0.01--0.1~$\mu$m to better reproduce the blue-ward shifted 9.7~$\mu$m peak. TMC1A is also reproduced using the larger grain population. These differences are reflected in the shapes and widths of the modeled 9.7 and 18~$\mu$m silicate bands. We note here that the silicate profiles adopted here should be regarded as effective silicate populations selected to provide a better representation of the observed silicate absorption features, rather than as a direct determination of the underlying grain properties. \textcolor{red}{For IRS2B, the observed spectrum approaches the noise floor near the minimum of the 9.7~$\mu$m silicate absorption feature, limiting the constraints on its intrinsic profile. Since the adopted silicate profile is coupled to the continuum estimation and spectral decomposition, this limitation may introduce additional uncertainty into the inferred silicate parameters and ice column densities.} Accurately constraining the silicate composition and grain-size distribution would require detailed radiative-transfer modeling, which is beyond the scope of the present work.

\subsection{Spectral fitting results}
\label{subsec:icefitting}
In this section, we show the spectral fitting results for IRS2B (Figure \ref{fig:IRS2Bicefit}), IRAS 1A (Figure \ref{fig:IRAS1Aicefit}), and TMC1A (Figure \ref{fig:TMC1Aicefit}). For each source, we present the fitted molecular and solid-state components grouped into four categories: simple ices, COMs, ionic species, and organic refractory species. This categorization allows us to examine the relative contributions of the different classes of species to the observed spectra. 
\subsubsection*{Simple ices}
Across all three sources, the ice inventory is dominated by H$_2$O and CO$_2$, though the specific thermal history and mixing state of these components differ. The $6$ and $13\,\micron$ H$_2$O bands require two temperature components in IRS2B (15 and 160 K) and IRAS 1A (15 and 75 K). TMC1A, by contrast, is reproduced almost entirely by a single cold (15 K) pure-H$_2$O component, with only a minor contribution from a warm (135 K) H$_2$O:NH$_3$:H$_2$S mixture. The $15\,\micron$ CO$_2$ band requires a combination of pure and mixed CO$_2$-bearing components in all three sources with pure CO$_2$, and CO:CO$_2$ appearing in all the sources. The H$_2$O:CH$_3$OH:CO$_2$ component remains as a dominant contributor to the band in IRS2B and TMC1A, whereas IRAS 1A instead shows its dominant CO$_2$ contribution from H$_2$O:CO$_2$ mixture. In all three sources, an NH$_3$:CH$_3$OH component is required to reproduce the $\sim9\,\micron$ ammonia feature. CH$_4$ is identified in two of the three sources, but through different carriers: in IRS2B the $7.7\,\micron$ band is reproduced by an H$_2$O:CH$_4$ mixture, whereas IRAS~1A requires a pure
CH$_4$ component. CH$_4$ is not needed in TMC1A. \textcolor{red}{In this source, the absorption around $7.7\,\micron$ is instead primarily reproduced by the OCN$^-$ and CH$_3$COOH components, rather than by CH$_4$.}

\subsubsection*{Complex organic molecules}
The $6$-$10\,\micron$ region requires a rich and largely overlapping COM-bearing ice components in all three sources. CH$_3$OH:CH$_3$CHO mixtures, HCOOH-bearing components (pure and in combination with H$_2$O and/or CH$_3$OH), CH$_3$CH$_2$OH-bearing mixtures, and H$_2$CO are common to all three spectra, while CH$_3$COOH is also required in each source, as an H$_2$O:CH$_3$COOH mixture. IRS2B stands out as requiring the largest and most diverse set of ice components among the target sources, including CH$_3$CHO:H$_2$O and CH$_3$CH$_2$OH:H$_2$O mixtures much like IRAS 2A from \cite{rayalacheruvu2025}, alongside minor contributions from CH$_3$NH$_2$ \textcolor{red}{(tentative)}. IRAS 1A requires a comparably broad set of COM components, with the CH$_3$OH:CH$_3$CHO mixture appearing at both 15 and 70 K. TMC1A shows a qualitatively similar COM inventory to IRAS 1A and IRS2B, with HCOOH appearing in multiple mixing states (pure, with CH$_3$OH, and with H$_2$O:CH$_3$OH), but lacks the CH$_3$CHO:H$_2$O combination seen in IRS2B, and its organic bands are, on the whole, less structurally complex than those of IRS2B. Overall, the COM inventory such as CH$_3$CHO, CH$_3$CH$_2$OH, HCOOH, CH$_3$COOH, and H$_2$CO, is common to all three sources.

\subsubsection*{Ion-bearing species}
All three sources require the same set of ion-bearing ice components: OCN$^-$ (via an NH$_3$:HNCO mixture) and NH$_4^+$, to reproduce the structured absorption in the $\sim6$--$9\,\micron$ region. The OCN$^-$-associated NH$_3$:HNCO component contributes over a consistent $\sim6.7$--$8.3\,\micron$ range in both IRS2B and IRAS 1A, while in TMC1A the ion-bearing components (OCN$^-$, NH$_4^+$, and the H$_2$O:NH$_3$:H$_2$S mixture) are more broadly grouped and contribute across $\sim6$--$8\,\micron$. The NH$_4^+$ contribution appears through different carrier mixtures across the three sources: IRS2B requires both an H$_2$O:NH$_3$:H$_2$S mixture and an HNCO-based component near $\sim6.7$ and $\sim8$--$9\,\micron$, whereas IRAS 1A is reproduced by a single NH$_4^+$ component near $\sim6.5$--$7\,\micron$, and TMC1A again uses the H$_2$O:NH$_3$:H$_2$S mixture as in IRS2B. The HCOO$^-$ ion contributes near $\sim6.3$, $7.2$, and $7.4\,\micron$ in IRS2B, and near $\sim7.2$--$7.4\,\micron$ in IRAS 1A, but is not seen in the TMC1A fit. In all three sources these ionic features are strongly blended with the neighbouring molecular ice bands, and together with the COM components they account for much of the substructure observed across $6$--$9\,\micron$.

\subsubsection*{Organic refractory material}
A broad organic-residue component, spanning approximately $5.5$--$10\,\micron$, is required in all three sources to reproduce the underlying continuum absorption beneath the narrower volatile, molecular, and ionic ice features. \textcolor{red}{This component qualitatively resembles the C5 component identified by \citet{boogert2008}, particularly in the $5$--$8,\micron$ region. However, the physical origin of C5 remains uncertain, and its absorption may arise from a combination of contributions, including the bending mode of H$_2$O ice, ionic species, and organic refractory material}. In each case, the organic refractory component does not correspond to a single discrete spectral feature but instead provides a smooth, broad contribution that is essential for matching the overall depth and shape of the absorption profile in the regions of heaviest spectral blending.

\subsubsection*{Statistical significance of the fitted components}

The median noise in optical depth is $0.008$, $0.004$, and $0.006$ for IRS2B, IRAS~1A, and TMC1A, respectively (Section~\ref{subsec:significance}). The noise is highest between 5 and $8\,\micron$ ($\sigma\simeq0.014$--$0.037$), and particularly between 8 and $12\,\micron$ for IRS2B ($\sigma\simeq0.03$--$0.06$), where the flux is strongly attenuated by silicate absorption. Beyond $16\,\micron$, it decreases to $0.002$--$0.006$. Relative to the observational noise, all fitted components toward IRAS~1A (19) and TMC1A (17), and 18 of the 22 components toward IRS2B, are significant at $>5\sigma$. The remaining IRS2B components have significances of $4.6$--$4.9\sigma$, except HCOO$^-$, which is detected at only $1.6\sigma$; its derived column density is therefore treated as an upper limit.

The residual rms values of the global fits are $0.088$, $0.053$, and $0.030$ for IRS2B, IRAS~1A, and TMC1A, respectively, corresponding to 11, 13, and 5 times the median observational noise. Their strong channel-to-channel correlations ($r_1=0.92$, 0.96, and 0.94) yield effective sample sizes of approximately 170, 90, and 120 channels, respectively, indicating that systematic differences between laboratory and astronomical band profiles dominate the residuals. When these discrepancies are incorporated into the significance assessment, only 7 of the 22 components toward IRS2B, 8 of the 19 toward IRAS~1A, and 3 of the 17 toward TMC1A remain significant at $>3\sigma$. These include H$_2$O, the dominant CO$_2$-bearing component, and the organic residue in all three sources, along with NH$_3$:CH$_3$OH toward IRS2B, the HCOOH- and CH$_3$COOH-bearing mixtures toward IRAS~1A, and NH$_4^+$ toward IRS2B and TMC1A. The weaker, strongly blended components, particularly in the $6$--$10\,\micron$ region, are consequently less well constrained, and their derived column densities carry greater uncertainty.

The CH$_3$NH$_2$ component toward IRS2B illustrates this distinction. Although significant relative to the observational noise ($14.4\sigma$), its removal increases the residual sum of squares by 0.9\%, corresponding to $6.0\sigma$ when channels are treated as independent. This improvement decreases to $1.2\sigma$ after accounting for residual correlations. We therefore regard its identification toward IRS2B as tentative.

\subsection{Derived Ice Column Densities}
\label{sec:columndens}
In this section, we present the column density estimates of the individual ice components observed toward the target sources, as decomposed using \texttt{INDRA 2.0}, following the formulation given in Equation~\ref{eq:colden}. All the computed column densities are listed in the Table \ref{tab:ice_cd_compare}. A separate table is furnished noting down the percentage values relative to the H$_2$O column densities and comparison is made with astrochemical simulations and observations towards different sources in the Table \ref{tab:model_obs_comparison_full}.
\startlongtable
\begingroup
\setlength{\tabcolsep}{3pt} 
\begin{deluxetable}{lcccc}
\tabletypesize{\scriptsize}
\tablewidth{0pt}
\tablecaption{Ice column densities toward two Class~0 and two Class~I protostars \label{tab:ice_cd_compare}}
\tablehead{
\colhead{} & \multicolumn{2}{c}{\textbf{Class 0}} & \multicolumn{2}{c}{\textbf{Class I}} \\
\cline{2-3} \cline{4-5}
\colhead{Species} & \colhead{IRAS 2A} & \colhead{IRS2B} & \colhead{IRAS 1A} & \colhead{TMC1A} \\
\colhead{} & \multicolumn{4}{c}{$N_{\rm ice}$ ($10^{17}$ cm$^{-2}$)}
}
\startdata
H$_2$O          & $324^{+180}_{-119}$       & $274.54^{+55.39}_{-55.41}$ & $104.56^{+21.99}_{-21.58}$ & $23.74^{+7.32}_{-7.32}$   \\   
$^{12}$CO$_2$   & $43.50^{+50.10}_{-8.10}$  & $41.57^{+8.36}_{-8.37}$    & $19.30^{+2.35}_{-2.52}$    & $4.11^{+1.54}_{-1.64}$    \\   
CO \tablenotemark{b} & 65 & 56 & 28 & 12 \\
CH$_4$          & $4.55^{+1.75}_{-2.12}$    & $0.46^{+0.33}_{-0.33}$     & $0.01^{+0.01}_{-0.01}$     & $<0.065$                    \\   
SO$_2$          & $0.63^{+0.35}_{-0.33}$    & $<0.015$                     & $<0.007$  & \ldots                    \\
NH$_3$          & $16.20^{+7.80}_{-6.20}$   & $19.49^{+12.68}_{-12.92}$  & $1.07^{+0.75}_{-0.75}$     & $0.26^{+0.18}_{-0.18}$    \\   
NH$_4^+$        & $37.30^{+17.90}_{-14.20}$ & $16.29^{+11.42}_{-11.14}$  & $3.58^{+2.51}_{-2.51}$     & $1.17^{+0.82}_{-0.82}$    \\   
HCOOH           & $3.97^{+1.37}_{-1.82}$    & $4.34^{+3.03}_{-3.03}$     & $2.28^{+1.60}_{-1.60}$     & $0.11^{+0.07}_{-0.07}$    \\   
CH$_3$OH        & $13.88^{+4.78}_{-6.36}$   & $0.32^{+0.23}_{-0.22}$     & $1.01^{+0.71}_{-0.71}$     & $0.13^{+0.09}_{-0.09}$    \\
OCN$^-$         & $4.90^{+1.60}_{-2.22}$    & $3.08^{+2.16}_{-2.16}$     & $0.68^{+0.47}_{-0.47}$     & $0.19^{+0.13}_{-0.13}$    \\   
CH$_3$CH$_2$OH  & $5.70^{+3.19}_{-2.05}$    & $0.16^{+0.11}_{-0.12}$     & $0.55^{+0.39}_{-0.39}$     & $0.04^{+0.03}_{-0.03}$    \\
HCOO$^-$        & $1.58^{+6.69}_{-0.64}$    & $<0.05$\tablenotemark{c}   & $0.04^{+0.03}_{-0.03}$     & \ldots                    \\
H$_2$CO         & $15.10^{+4.80}_{-6.82}$   & $0.36^{+0.25}_{-0.25}$     & $1.80^{+1.26}_{-1.26}$     & $0.06^{+0.04}_{-0.04}$    \\   
CH$_3$COOH      & $1.05^{+0.60}_{-0.40}$    & $0.13^{+0.09}_{-0.09}$     & $1.05^{+0.73}_{-0.73}$     & $0.08^{+0.06}_{-0.06}$    \\   
CH$_3$CHO       & $1.94^{+1.21}_{-0.81}$    & $0.49^{+0.34}_{-0.34}$     & $0.32^{+0.23}_{-0.22}$     & $0.001^{+0.001}_{-0.001}$ \\
CH$_3$OCHO\tablenotemark{e}      & $0.34^{+0.10}_{-0.16}$    & $<0.13$                      & $<0.07$                     & $<0.07$                    \\
CH$_3$NH$_2$\tablenotemark{d} & \ldots      & $<0.32$                    & $<0.07$                    & $<0.09$                   \\
\tableline
\multicolumn{5}{l}{\textit{Organic refractory subcomponents}\tablenotemark{a}} \\
\tableline
NH$_4^+$ & 0.75 & 0.60 & 0.56 & 0.12 \\
HMT      & 3.15 & 2.51 & 2.35 & 0.49 \\
CA salt  & 1.66 & 1.32 & 1.24 & 0.26 \\
POM      & 0.39 & 0.31 & 0.29 & 0.06 \\
Amide    & 0.21 & 0.17 & 0.16 & 0.03 \\
Ester    & 0.17 & 0.14 & 0.13 & 0.03 \\
\enddata
\tablenotetext{a}{Model-dependent, order-of-magnitude estimates (uncertainties $\lesssim$20\%).}
\tablenotetext{b}{Values obtained from \cite{brunken2024b}; no uncertainties are available.}
\tablenotetext{c}{Detected at only $1.6\sigma$ (Section~\ref{subsec:icefitting}); the value is an upper limit.}
\tablenotetext{d}{CH$_3$NH$_2$ is tentatively identified toward IRS2B ($0.26^{+0.18}_{-0.18}\times10^{17}$ cm$^{-2}$), but this lies below its $3\sigma$ detection threshold. Values preceded by $<$ for CH$_4$, SO$_2$ and CH$_3$NH$_2$ are $3\sigma$ upper limits (Section~\ref{subsec:upperlimits}).}
\tablenotetext{e}{$3\sigma$ upper limits from the 8.25~$\mu$m C--O stretch of CH$_3$OCHO, which is blended with CH$_3$OH and H$_2$CO. Limits that adopt the local residual rms instead of the noise are $<0.75$, $<0.51$ and $<0.18$ ($10^{17}$ cm$^{-2}$) toward IRS2B, IRAS~1A and TMC1A, respectively (Section~\ref{subsec:upperlimits}).}
\end{deluxetable}
\endgroup

\section{Discussion} \label{sec:discussions}

\paragraph{Robustness of the fits.} The column densities discussed below carry the uncertainties of Table~\ref{tab:ice_cd_compare}, which combine the \texttt{INDRA} confidence bounds with the 15--30\% band-strength uncertainty; blended components are uncertain by $\sim$65--70\%. The residuals of the global fits are 5--14 times the median observational noise and strongly correlated between channels ($r_1=0.92$--0.96), so that, once the effective number of independent channels is taken into account, 7 of 22, 8 of 19 and 3 of 17 components toward IRS2B, IRAS~1A and TMC1A remain significant at $>3\sigma$. These include H$_2$O, the dominant CO$_2$-bearing component and the organic refractory residue in all sources, together with NH$_3$:CH$_3$OH (IRS2B), the HCOOH- and CH$_3$COOH-bearing mixtures (IRAS~1A) and NH$_4^+$ (IRS2B, TMC1A). The weaker, strongly blended components in the 6--10\,$\mu$m region, including CH$_3$NH$_2$ (tentative; $1.2\sigma$ after accounting for correlated residuals), are not used for any conclusion. Trends across the four sources are therefore described as tendencies in the central values, and are interpreted only where they exceed the uncertainties.

\subsection{Mid-Infrared Continua and Constraints on Envelope Structure}
The mid-infrared continua of Class 0 sources (Figure \ref{fig:flux_plot}) show markedly different behavior from that of Class I sources and  this contrast provides insight into differences in envelope structure and geometry. The Class 0 sources, IRAS 2A and IRS2B, show a steeply rising and curved continuum across the MIRI wavelength range, due to the cold, optically thick envelope dust that dominates the longwave emission \citep{zinnecker1992, jorgensen2005, rocha2024}. In contrast, TMC1A has the most prominent mid-infrared emission and a comparatively shallow absorption features, that suggests a directly exposed warm inner region or lower optical-depth along the line of sight. IRAS 1A, however, shows deep absorption features and a strongly rising continuum beyond $\sim10~\mu$m, suggesting that despite its Class I classification, a substantial column of cool envelope material remains along the line of sight, that may be due to a more inclined or geometrically embedded configuration.

The comparison in Figure \ref{fig:silicatecontinnum} shows that the broad silicate absorption bands must be accounted for when determining the continuum against which ice absorption features are measured. Previous analyses of low-mass protostars have likewise accounted explicitly for the continuum and silicate absorption before measuring ice absorptions \citep{boogert2008,rocha2024,rayalacheruvu2025}. These studies, however, treated the continuum and silicate absorption independently and obtained reasonable estimates of the ice column densities.  The H$_2$O libration mode occurs broadly around 12-13 $\mu$m and overlaps with the long-wavelength wing of the 9.7 $\mu$m silicate feature. The identification and measurement of this band have historically been challenging because the shape of the H$_2$O absorption around 12-13 $\mu$m can also be affected by the silicate profile itself and by radiative-transfer effects \citep{smith2011,robinson2012}. Hence, the determination of the continuum and silicate absorption is a coupled problem that needs to be addressed simultaneously. We achieve two objectives by doing this: first, a consistent and reliable estimation of both the continuum and silicate profiles, and second, a consistent optical-depth spectrum in which the H$_2$O bands remain mutually consistent during the ice-fitting process.
\subsection{Ice Analysis}
\begin{figure*}[tbp]
	\centering	\includegraphics[width=\linewidth]{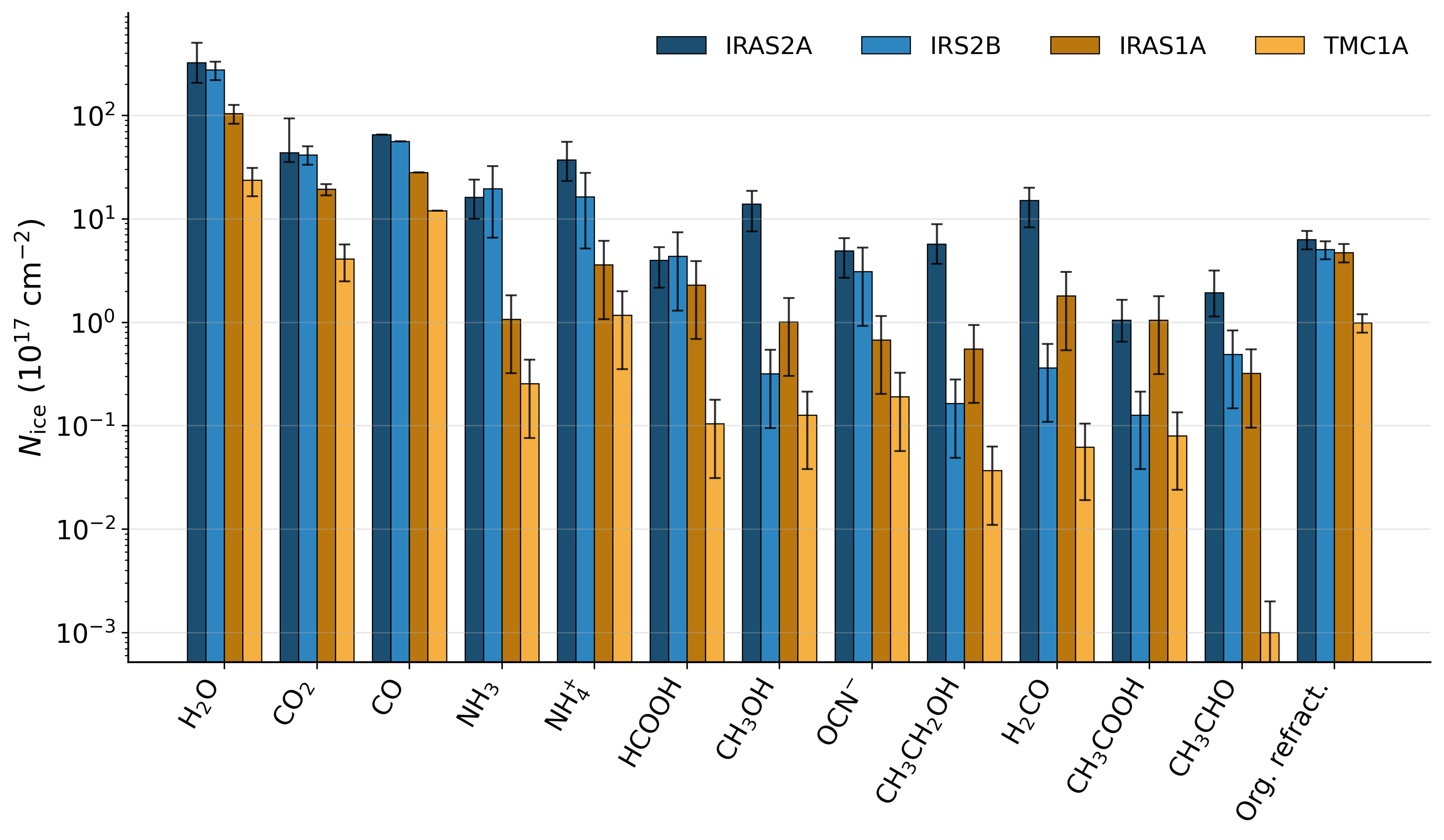}
	\caption{Ice column densities of the common molecular species detected toward IRAS 2A, IRS2B, IRAS 1A, and TMC1A, including CO and the organic refractory component. Error bars represent the uncertainties in the derived column densities; CO is adopted from \citet{brunken2024b}.}
	\label{fig:common_abscd}
\end{figure*}

A notable difference is observed in ice absorption strength and composition between the Class 0 and Class I sources. Class 0 protostars retain massive, cold envelopes that preserve ices and provide long path lengths through ice-rich material, resulting in strong absorption bands \citep{boogert2002, vandishoeck2006, boogert2015}. This thick envelopes combined with the low temperatures ($<$50 K) that prevent sublimation, explains the pronounced and chemically diverse ice signatures in Class 0 spectra. In contrast, Class I sources have: (1) reduced envelope mass and optical depth (2) warmer inner regions ($T > 70$--100 K), where sublimation of volatile ices such as CH$_4$ occurs and (3) \textcolor{red}{larger} outflow cavities and disk surfaces in the observed geometry that reduce the ice abundances \citep{dunham2014, drozdovskaya2019}.

The laboratory ice components required to reproduce the mid-infrared spectra of IRS2B, IRAS 1A, TMC1A, and IRAS 2A (Figures \ref{fig:IRS2Bicefit} - \ref{fig:TMC1Aicefit} and ice fitting \textcolor{red}{Figure 4} from \cite{rayalacheruvu2025}) reveals both a common chemical components and clear source-to-source diversity. An organic-refractory component and pure CO$_2$ and H$_2$O are required toward all four sources, indicating them as common features of the protostellar ice environments. A CO-CO$_2$ mixture and an HCOOH-H$_2$O-CH$_3$OH ternary mixture are likewise required across the sample, while acetic-acid-bearing components are identified toward all sources, collectively pointing to a common material. NH$_3$ is not required as a separate pure phase in any of the sources; instead, it is reproduced through NH$_3$-CH$_3$OH mixtures toward IRAS 1A, IRS2B, and TMC1A, and through an H$_2$O-NH$_3$-H$_2$S mixture toward IRAS 2A, indicating that NH$_3$ is consistently associated with methanol- or water-rich ice environments. The NH$_3$ column densities are anchored by the 9.01\,$\mu$m umbrella mode, which is blended with the silicate and CH$_3$OH bands in most sources; the H$_2$O:NH$_3$:H$_2$S mixture used toward IRAS 2A is mainly sensitive to NH$_4^+$. \textcolor{red}{CH$_4$ is represented by an H$_2$O-CH$_4$ mixture toward the two Class~0 sources, IRS2B and IRAS 2A, by a pure component toward IRAS 1A, and is not required toward TMC1A,} whereas CH$_3$CH$_2$OH occurs in water-rich mixtures toward IRAS 1A, IRS2B, and IRAS 2A but is represented by a pure component toward TMC1A. The ionic components also show substantial diversity: NH$_4^+$ requires different spectral analogues from HNCO-, and H$_2$S-related components, while the OCN$^-$ contribution toward TMC1A is grouped with the NH$_4^+$ components. Some unique components are restricted to individual sources, like pure CH$_3$NH$_2$ \textcolor{red}{(tentative)} toward IRS2B, CH$_3$OCHO toward IRAS 2A. Together, these results suggest that the sources share a broadly similar underlying ice chemistry dominated by H$_2$O-, CO$_2$-, and organic-bearing mixed ices together with an organic refractory component, while differences in the detailed molecular environments likely reflect variations in the thermal, chemical, and structural histories of the individual protostellar envelopes.

\subsection{Ice Composition Across Evolutionary Stage}
\label{subsec:ice_evolution}
\begin{deluxetable*}{lccccccccccc}
\tabletypesize{\small}
\tablewidth{0pt}
\tablecolumns{12}
\setlength{\tabcolsep}{4.5pt}
\renewcommand{\arraystretch}{1.3}
\tablecaption{Ice abundances (percentages relative to H$_2$O) predicted by the
four PEGASIS models M1--M4 (refer to Table \ref{tab:pegasis_models}) at the best-fitting TMC-1 (CP) epoch, compared with
values observed toward the four embedded protostellar sources with
JWST/MIRI-MRS and decomposed with \textsc{indra} 2.0, and with observed
abundance ranges toward massive young stellar objects (MYSOs), low-mass young
stellar objects (LYSOs), and cometary bodies. Sources are ordered by
increasing $T_{\rm bol}$: IRS2B (43 K), IRAS 2A (69 K), IRAS 1A (103 K), TMC1A
(189 K). PEGASIS values and best-fitting times
of 4 Myr for M1 and M3, and 9.64 Myr for M2 and M4 are adopted from \citet{maitrey2025}.
MYSO/LYSO ranges from \citet{boogert2015} (CH$_3$CHO and CH$_3$CH$_2$OH upper
limits from \citet{scheltinga2018}; HCOOCH$_3$ from \citet{terwisscha2021});
cometary abundances from \citet{mumma2011} and \citet{rubin2019}. Dashes
(\ldots) indicate non-detection, no model prediction, or no reported
observational range. 
\label{tab:model_obs_comparison_full}}
\tablehead{
\colhead{} & \multicolumn{4}{c}{PEGASIS ($X_{\rm H_2O}$, \%)}
 & \multicolumn{4}{c}{This work ($X_{\rm H_2O}$, \%)}
 & \multicolumn{3}{c}{Observed ranges ($X_{\rm H_2O}$, \%)} \\
\cline{2-5}\cline{6-9}\cline{10-12}
\colhead{Species} & \colhead{M1} & \colhead{M2} & \colhead{M3} & \colhead{M4}
 & \colhead{IRS2B} & \colhead{IRAS 2A} & \colhead{IRAS 1A} & \colhead{TMC1A}
 & \colhead{MYSOs} & \colhead{LYSOs} & \colhead{Comets}
}
\startdata
H$_2$O\tablenotemark{a} & \multicolumn{4}{c}{(total $X_{\rm H_2O}$ relative to $n_{\rm H}$)} & 100 & 100 & 100 & 100 & 100 & 100 & 100 \\
\hline
\multicolumn{12}{l}{\textit{Simple ices}} \\
\hline
CO$_2$          & 2.84   & 0.76          & 16.96         & 37.63        & 15.14 & 13.43 & 18.46 & 17.31 & 11--27      & 12--50   & 4--30     \\ 
CO\tablenotemark{c} & 91.84 & 134.92 & 18.68 & 87.17 & 20.40 & 20.06 & 26.78 & 50.55 & 3--26 & $<$3--85 & 0.4--30 \\
CH$_4$          & 12.70  & 6.36          & 32.53         & 7.12         & 0.17  & 1.40  & 0.01  & \textcolor{darkgreen}{$<$0.27} & 1--3        & 1--11    & 0.4--1.6  \\   
NH$_3$          & 0.86   & 3.37          & 1.38          & 3.35         & 7.10 & 5.00 & 1.02 & 1.08 & $\sim$7     & 3--10    & 0.2--1.4  \\   
H$_2$CO         & 15.88  & 5.31          & 7.04          & 8.64         & 0.13 & 4.66 & 1.72 & 0.26 & $\sim$2--7  & $\sim$6  & 0.11--1.0 \\
SO$_2$          & $3{\times}10^{-5}$ & $6{\times}10^{-10}$ & $6{\times}10^{-4}$ & $5{\times}10^{-3}$ & \textcolor{darkgreen}{$<$0.006} & 0.19  & \textcolor{darkgreen}{$<$0.007} & \textcolor{darkgreen}{$<$0.033} & $<$0.9--1.4 & 0.08--0.76 & 0.2     \\
\hline
\multicolumn{12}{l}{\textit{Complex organic molecules (COMs)}} \\
\hline
CH$_3$OH        & 2.93   & 0.45          & 3.98          & 1.59         & 0.12 & 4.28 & 0.96 & 0.53 & $<$3--31    & $<$1--25 & 0.2--7    \\
HCOOH           & 0.005  & 0.003         & 4.24          & 13.69        & 1.58 & 1.23 & 2.18 & 0.44 & $<$0.5--6   & $<$0.5--4& 0.06--0.14\\   
CH$_3$CHO       & 0.001  & 0.0001        & 0.02          & 1.03         & 0.18  & 0.60  & 0.31  & 0.004 & $<$2.3      & \ldots   & 0.047     \\
CH$_3$CH$_2$OH  & 0.0004 & 0.0002        & 0.31          & 0.13         & 0.06 & 1.76 & 0.53 & 0.16 & $<$1.9      & \ldots   & 0.039     \\
CH$_3$OCHO\tablenotemark{d}      & 0.06   & 0.02          & 2.98          & 2.14         & \textcolor{darkgreen}{$<$0.05}& 0.10  & \textcolor{darkgreen}{$<$0.07}& \textcolor{darkgreen}{$<$0.30}& \ldots      & $<$2.3   & 0.003     \\
CH$_3$NH$_2$\tablenotemark{b} & 0.01 & 0.001 & 0.08 & 0.19 & \textcolor{darkgreen}{$<$0.12} & \ldots & \textcolor{darkgreen}{$<$0.07} & \textcolor{darkgreen}{$<$0.37} & $<$3.4 & $<$16 & \ldots \\
\enddata
\tablenotetext{a}{Absolute H$_2$O column densities ($10^{17}$ cm$^{-2}$):
IRS2B 274.54, IRAS 2A 324.0, IRAS 1A 104.56, TMC1A 23.74.
PEGASIS reports the total water ice abundance relative to gas-phase H.}
\tablenotetext{b}{\textcolor{darkgreen}{CH$_3$NH$_2$ is tentatively identified toward IRS2B only
($N_{\rm ice} = 0.26^{+0.18}_{-0.18}\times10^{17}$ cm$^{-2}$, 0.09\,\% of H$_2$O).
This is below the $3\sigma$ detection threshold at its strongest band
(11.06\,$\mu$m, NH$_2$ wag), so the tabulated values are $3\sigma$ upper limits.
The limits toward IRAS~1A and TMC1A assume the same laboratory component
(amorphous CH$_3$NH$_2$ at 15\,K) as fitted for IRS2B.}}
\tablenotetext{c}{CO column densities toward the four sources are adopted from \citet{brunken2024b}. MYSO and LYSO ranges and the cometary range are from \citet{boogert2015}, the latter following \citet{mumma2011}; for comet 67P, CO/H$_2$O $=3.1\pm0.9\%$ \citep{rubin2019}.}
\tablenotetext{d}{\textcolor{darkgreen}{CH$_3$OCHO is fitted only toward IRAS~2A. The upper limits toward the other three sources are $3\sigma$ values from the 8.25~$\mu$m band; adopting the local residual rms instead of the noise gives $<0.27$, $<0.49$ and $<0.74$\,\% for IRS2B, IRAS~1A and TMC1A, respectively, above the IRAS~2A value.}}
\end{deluxetable*}

The inferred ice column densities reveal substantial variations both between sources and across evolutionary stages. The Class 0 sources show H$_2$O, CO and CO$_2$ column densities a factor of $\sim$3--5 higher, and NH$_3$, NH$_4^+$ and CH$_3$OH more than an order of magnitude higher, and CH$_3$CH$_2$OH and H$_2$CO nearly so, than the Class I sources (Table~\ref{tab:ice_cd_compare} and Figure~\ref{fig:common_abscd}), with H$_2$O and CO$_2$ dominating the ice inventories in all four objects. Several minor species and COMs also show pronounced source-to-source variations, with IRAS 2A has the richest and most abundant inventory, including comparatively large abundances of CH$_4$, CH$_3$OH, H$_2$CO, and several COMs. In contrast, IRS2B shows similarly large H$_2$O and CO$_2$ columns but lower abundances of several COM species (for CH$_3$OH the 9.7\,$\mu$m band is at the noise level of the IRS2B spectrum, so its abundance is only weakly constrained, see below), suggesting that the overall ice composition does not evolve uniformly with the total ice column. The Class I sources show systematically lower absolute column densities, \textcolor{red}{discussed further in Section \ref{subsec:trendsinabundance}.}

\begin{figure}[tbh]
    \centering
    \includegraphics[width=\linewidth]{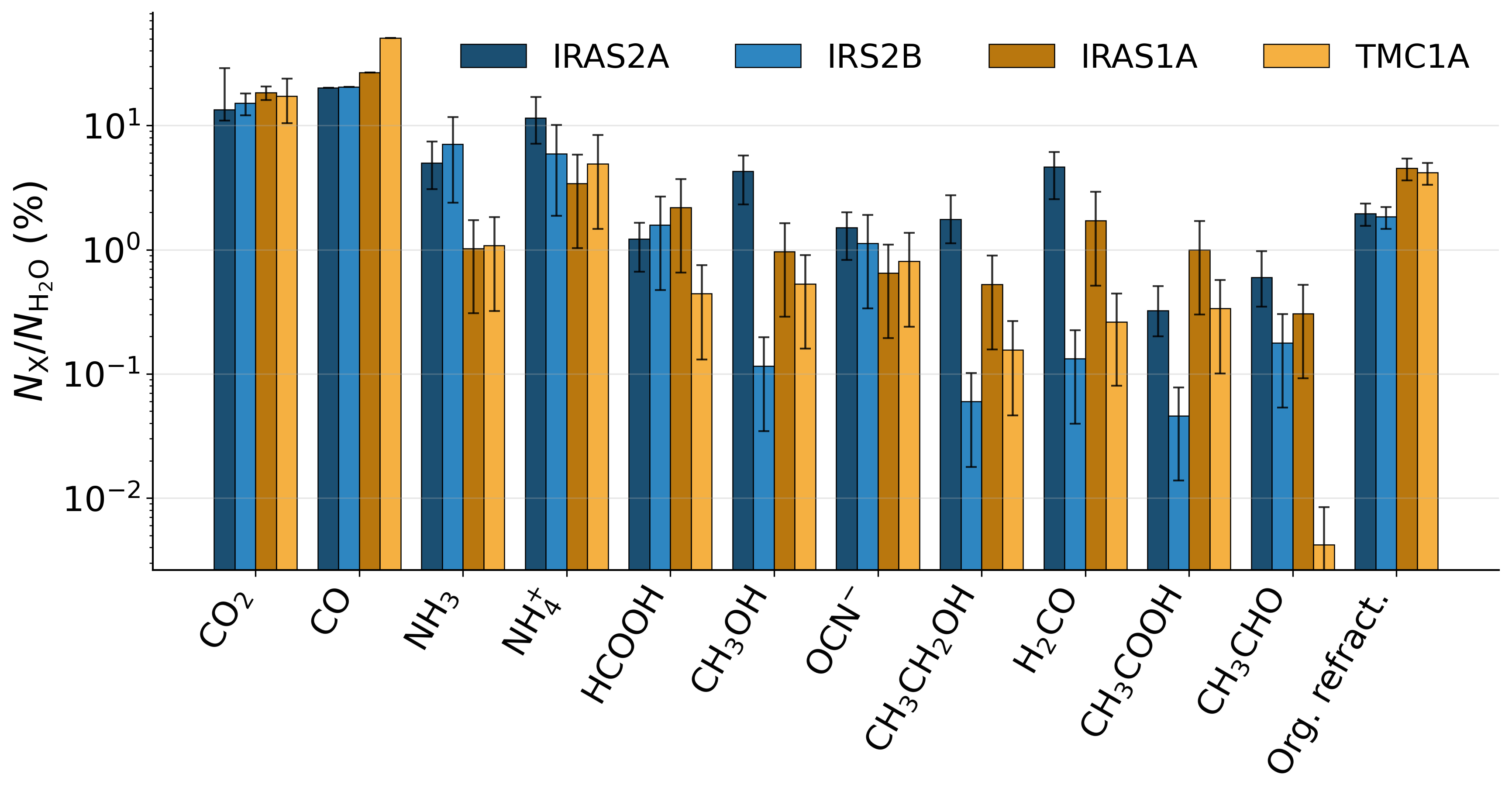}
    \caption{Abundances relative to H$_2$O (13 $\mu$m) of the species detected toward IRAS 2A, IRS2B, IRAS 1A and TMC1A, including CO and the organic refractory component (Org. refract.). Each bar is one source; error bars are the fit uncertainties scaled to the H$_2$O column density (none are available for CO, adopted from \citet{brunken2024b}). H$_2$O itself is not shown. Normalizing to H$_2$O reduces the effect of the differing total ice columns. }
    \label{fig:h2o_normalized}
\end{figure}

Water ice dominates the inventory in all sources, while its absolute column density decreases by a factor of $\sim$14, from $324\times10^{17}$ cm$^{-2}$ in IRAS 2A to $23.74\times10^{17}$ cm$^{-2}$ in TMC1A (see Table \ref{tab:ice_cd_compare} and Figure \ref{fig:common_abscd}). 
CO and CO$_2$ are the most abundant secondary ices, with CO/H$_2$O ratios of $20$--$51\%$ and CO$_2$/H$_2$O ratios of $13$--$18\%$ in all sources (see Table \ref{tab:model_obs_comparison_full} and Figure \ref{fig:h2o_normalized}). The relatively constant ratio suggests that CO$_2$ is mainly present in an H$_2$O-rich phase, consistent with the polar component of the $15~\mu$m bending mode \citep{pontoppidan2008,boogert2015}. These values are somewhat below the median CO$_2$/H$_2$O ratio of $\approx0.29$ reported for low-mass protostars in the \textit{Spitzer} c2d survey \citep{oberg2011}, possibly because of the deep, globally fitted H$_2$O columns derived here. The CO/H$_2$O ratios lie within the range observed toward LYSOs ($<3$--85\%) for all four sources, and within that of MYSOs (3--26\%) for IRS2B and IRAS 2A, marginally above it for IRAS 1A ($27\%$), and well above it for TMC1A \citep{boogert2015}. In contrast to CH$_4$ and the neutral organics, CO/H$_2$O does not decrease toward the Class I sources: it rises from $\sim20\%$ in IRS2B and IRAS 2A to $27\%$ in IRAS 1A and $51\%$ in TMC1A, because the H$_2$O column decreases by a factor of $\sim$14 from IRAS 2A to TMC1A whereas the CO column decreases by only a factor of $\sim$5. CO is therefore not preferentially removed from the ice along these sightlines, so its retention does not follow the thermal-desorption trend of CH$_4$.

The strongest differences across the sample are seen in volatile species and complex organic ices. Methane is $1.4\%$ of H$_2$O in IRAS 2A, $0.17\%$ in IRS2B and $0.01\%$ in IRAS 1A, and is not detected in TMC1A. The decline from IRAS 2A toward the higher-$T_{\rm bol}$ Class I sources (Figure \ref{fig:cdvsindicators}) is consistent with thermal desorption of the weakly bound CH$_4$ ice \citep{oberg2011,boogert2015}, whereas the low CH$_4$ abundance toward the coldest source IRS2B is not (Section~\ref{subsec:correlations}). Methanol and formaldehyde decline together across the sample (Figures \ref{fig:common_abscd}, \ref{fig:h2o_normalized}), consistent with their shared origin in the grain-surface CO-hydrogenation network,

$$
\mathrm{CO \rightarrow HCO \rightarrow H_2CO \rightarrow CH_3O \rightarrow CH_3OH},
$$

as demonstrated experimentally and supported by theoretical studies of CO hydrogenation on icy grain surfaces \citep{watanabe2002,fuchs2009}. Ethanol and acetaldehyde show a similar, though not strictly monotonic, decline from IRAS 2A onward (Figures \ref{fig:common_abscd}, \ref{fig:h2o_normalized}), although these species are generally thought to form through radical--radical recombination \citep{laura2022} during the warm-up phase rather than through the sequential H-atom addition pathway. For example, acetaldehyde can form through

$$
\mathrm{CH_3 + HCO \rightarrow CH_3CHO},
$$

while ethanol may form through reactions involving \(\mathrm{C_2H_5}\) and \(\mathrm{OH}\) radicals. This decline is unlikely to be caused simply by thermal desorption. Laboratory ice experiments show that acetaldehyde desorbs at approximately \(90\)--\(130 \mathrm{K}\) \citep{abplanalp2016} , whereas ethanol desorbs predominantly at \(140\)--\(170 \mathrm{K}\) \citep{chuang2020}. These temperatures are well above those expected for the bulk of the ices in the embedded envelopes considered here. The parallel decrease of all four species therefore reflects reduced formation and/or retention efficiency in the ice rather than thermal desorption; the declines are not strictly monotonic (IRS2B is lowest for CH$_3$CH$_2$OH, and IRAS 1A is higher than IRS2B for CH$_3$CHO).

\subsection{Evolutionary Trends in Ice Abundances}
\label{subsec:trendsinabundance}

\begin{figure}[tbh]
    \centering
    \includegraphics[width=\linewidth]{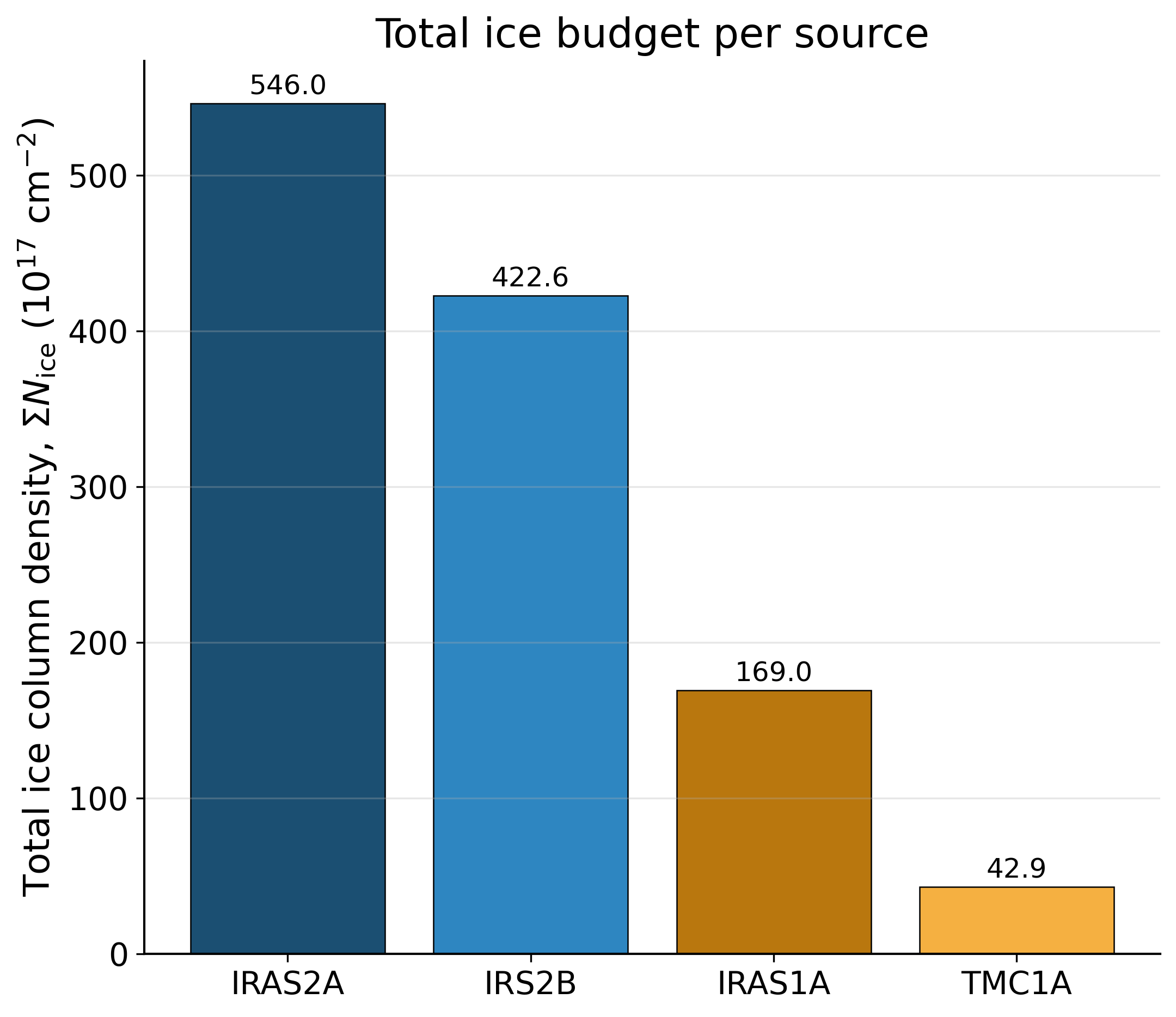}
    \caption{Total ice column density measured toward each protostellar source, obtained by summing the column densities of all identified ice species, CO (adopted from \citet{brunken2024b}) and the organic refractory component. The Class 0 sources (IRAS 2A and IRS2B) show substantially larger total ice columns than the Class I sources (IRAS 1A and TMC1A). }
    \label{fig:icebudget}
\end{figure}

\begin{figure*}[tbh]
    \centering
    \includegraphics[width=\linewidth]{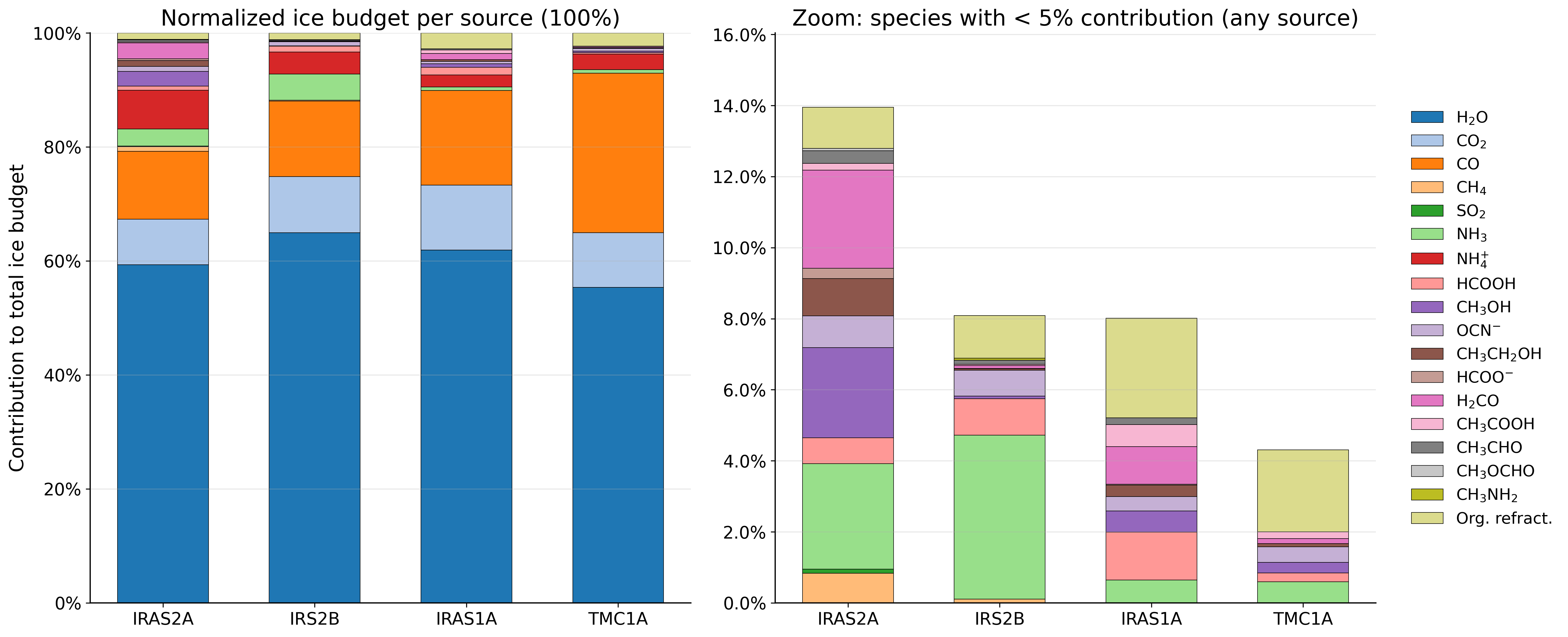}
    \caption{Normalized ice composition for the four protostellar sources in the sample. Each stacked bar shows the fractional contribution of individual ice species to the total measured ice column density, normalized to 100\%. The total percentage is shown on the left, while the species contributing less than 5\% in every source are shown on the right on an expanded vertical scale. CO and the organic refractory component are included. }
    \label{fig:normalizedabundances}
\end{figure*}
\begin{figure*}[tbh]
    \centering    \includegraphics[width=\linewidth]{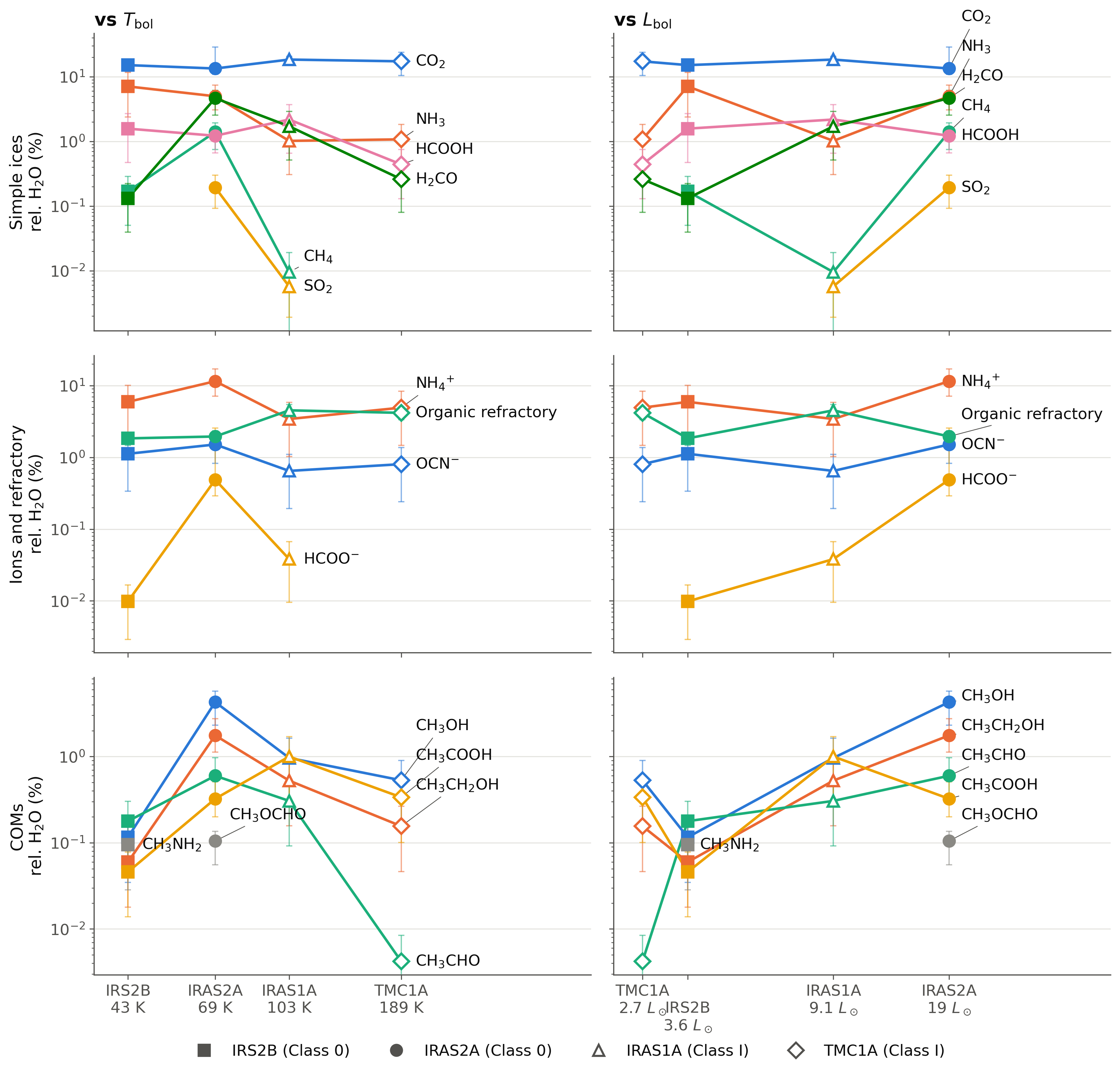}
    \caption{Ice abundances relative to H$_2$O as a function of bolometric temperature ($T_{\rm bol}$, left) and bolometric luminosity ($L_{\rm bol}$, right) for the four protostellar sources. Species are grouped into simple ices (top), ions and the organic refractory component (middle), and COMs (bottom); colors identify species. Marker shapes identify sources: IRS2B (squares), IRAS 2A (circles), IRAS 1A (triangles) and TMC1A (diamonds); filled symbols are Class 0 and open symbols are Class I. Error bars show the fit uncertainties scaled by H$_2$O; CO is adopted from \citet{brunken2024b} and has none. Lines connect the sources in order of the abscissa and only guide the eye. HCOOH and H$_2$CO are plotted with the simple ices, and the HCOO$^-$ value toward IRS2B ($1.6\sigma$) is an upper limit. }
    \label{fig:cdvsindicators}
\end{figure*}

Figure \ref{fig:icebudget} shows the total ice column density obtained by summing all detected ice species, CO and the organic refractory component. A clear evolutionary trend is evident: the Class 0 sources IRAS 2A and IRS2B have substantially larger ice reservoirs, with total ice column densities of approximately $5.46\times10^{19}$ and $4.23\times10^{19}$ cm$^{-2}$, respectively. In comparison, the Class I sources IRAS 1A and TMC1A have total ice columns of approximately $1.69\times10^{19}$ and $4.3\times10^{18}$ cm$^{-2}$. Thus, the total measured ice column decreases by a factor of $\sim13$ from IRAS 2A to TMC1A ($\sim16$ if CO is excluded). This trend is consistent with the progressive dispersal and warming of the protostellar envelopes, which reduces the amount of cold, ice-bearing material along the line of sight as the sources evolve from Class 0 to Class I. Thermal desorption and UV-driven photodesorption may also contribute to the reduction of the ice reservoir, particularly for more volatile species. 

Despite the strong decrease in the total ice reservoir, the relative abundances of several abundant ice constituents remain comparatively stable. Figure \ref{fig:h2o_normalized} shows the ice column densities normalized to H$_2$O. CO$_2$, NH$_4^+$, and OCN$^-$ show relatively similar abundances among the four sources when the uncertainties are taken into account. CO$_2$ remains as the most stable of the major secondary ice species at \textcolor{red}{(Section \ref{subsec:ice_evolution}),} while NH$_4^+$ and OCN$^-$ vary by factors of $\sim$3 and $\sim$2 across the sample, comparable to their uncertainties. In particular, the persistence of these species from the Class 0 to the Class I sources indicates that the decrease in the total ice column does not correspond to the complete removal or bulk chemical processing of the ice reservoir. Instead, a substantial fraction of the molecular bulk inventory appears to retain the chemical characteristics established during the earlier prestellar and protostellar stages. This behavior is consistent with an inheritance scenario in which a significant fraction of the ice is carried from prestellar material into the protostellar envelope and survives subsequent evolution. Chemo-dynamical models similarly show that substantial amounts of ice can survive transport from prestellar cores into protostellar envelopes and disks, while stronger chemical processing occurs along trajectories exposed to elevated temperatures or enhanced UV radiation \citep{visser2011,furuya2017}. The relatively stable abundances of CO$_2$, NH$_4^+$, and OCN$^-$ therefore provide evidence that at least part of the ice reservoir preserves its earlier chemical composition, even as the total amount of ice-bearing material decreases.

In contrast, NH$_3$ shows a more consistent decrease. Its abundance relative to H$_2$O falls from $\sim5$--$7\%$ in the Class 0 sources to $\sim1\%$ in the Class I sources, although the difference between individual sources is only $\sim$1.5--2$\sigma$ given the column-density uncertainties. This decrease may indicate selective processing or loss of NH$_3$ from the ice reservoir as the protostellar envelope evolves. NH$_3$ is expected to form early during the collapse of dense clouds and is typically observed at an abundance of approximately $5\%$ relative to H$_2$O in dense-cloud and protostellar ices \citep{boogert2015,martindomenech2018}. Laboratory experiments demonstrate that NH$_3$ ice can undergo UV-induced photochemistry and photodesorption, providing a mechanism for removing NH$_3$ from the solid phase even at temperatures where thermal desorption is inefficient \citep{martindomenech2018}. Its thermal desorption is also strongly affected by the surrounding ice matrix, with H$_2$O-rich ices capable of trapping NH$_3$ to higher temperatures than those expected for pure NH$_3$ ice \citep{collings2004}. The observed decrease in NH$_3$/H$_2$O may therefore reflect a combination of thermal and non-thermal processing as the envelope evolves.

The complex organic species show substantially larger source-to-source variations than others. CH$_3$OH, H$_2$CO, and CH$_3$CH$_2$OH are particularly variable across the sample, with their H$_2$O-normalized abundances differing by more than an order of magnitude between some sources (the difference between IRAS 2A and IRS2B is significant at $\gtrsim3\sigma$, whereas those between IRAS 2A and the Class I sources are $\sim$1--3$\sigma$). Several of the weaker components that define these species are individually constrained at only $<3\sigma$ once the fit misfit is taken into account (Section~\ref{subsec:icefitting}), so these comparisons refer to central values. These variations may arise from two complementary effects. \textcolor{red}{First, the evolution of the protostellar envelope that reduces the solid-phase inventory through thermal desorption and non-thermal processes such as photodesorption, selectively removing volatile species from the ice, although thermal desorption alone cannot explain the decline of CH$_3$CH$_2$OH and CH$_3$CHO (see Section \ref{subsec:ice_evolution})}. Laboratory experiments demonstrate that UV irradiation can both process methanol-rich ices and produce or release a range of organic species, while the thermal desorption behavior of molecular species depends strongly on the composition and structure of the surrounding ice matrix \citep{chuang2020,burke2015}. Second, the efficiency of organic chemistry may depend on the composition of the ice itself. In particular, changes in the relative abundance of H$_2$O and other major ice constituents can alter the mobility, trapping, and reaction pathways of molecular precursors during thermal and photochemical processing \citep{burke2015}. The lower abundances of several organic species in some sources (including IRS2B, which has a large H$_2$O column) may therefore reflect not only the loss of material from the ice, but also differences in the efficiency of their formation and retention within the ice matrix (see Section \ref{subsec:correlations}). 
The observed variations may reflect a combination of thermal processing, selective loss or redistribution of volatile-rich ice components, photochemical processing, and differences in the physical structure and line-of-sight material of the individual sources \citep{collings2004,rocha2017,visser2009}. 

To further examine evolutionary changes independent of the total ice reservoir, Figure \ref{fig:normalizedabundances} compares the fractional contribution of individual species to the total measured ice budget in each source. The ice budget is dominated by H$_2$O ($55$--$65\%$ of the total), CO ($12$--$28\%$) and CO$_2$ ($8$--$11\%$), with NH$_4^+$ and NH$_3$ providing the next largest contributions. H$_2$O is the dominant ice component in all four sources \citep{boogert2015}. 
\textcolor{red}{The major ices (H$_2$O, CO, CO$_2$, NH$_4^+$ and NH$_3$) together account for $89$--$97\%$ of the total in every source. The shares of H$_2$O and CO$_2$ are similar between the Class 0 and Class I sources, whereas CO rises from $\sim$12--13\% in the Class 0 sources to $\sim$28\% in TMC1A and NH$_3$ and NH$_4^+$ fall; the persistence of the bulk H$_2$O--CO$_2$--CO inventory is consistent with the inheritance scenario discussed above. Together, these results support the idea that chemically rich interstellar ices can survive into later stages of star formation and may be incorporated into circumstellar disks and the material that forms planetary systems \citep{cleeves2014,drozdovskaya2019}.}


\subsection{Ice Column Density Correlations with Source Luminosity, Temperature}
\label{subsec:correlations}

Figure \ref{fig:cdvsindicators} compares the ice column densities and
their abundances relative to H$_2$O with $T_{\rm bol}$ and $L_{\rm bol}$.
The four sources span $T_{\rm bol}$=43--189 K and
$L_{\rm bol}$=2.7--19 $L_\odot$. The two indicators order the sources differently: $T_{\rm bol}$ increases from IRS2B to TMC1A, whereas $L_{\rm bol}$ is highest for IRAS 2A and lowest for TMC1A. Using $T_{\rm bol}$ is consistent with its usual use as an empirical indicator of the evolutionary state of embedded protostars \citep{myers1993,dunham2014}. However, $T_{\rm bol}$ is not a direct measure of age and can also be affected by source geometry, inclination, and the accretion history. We therefore use it here only as an approximate ordering of the sources rather than as a
strict evolutionary indicator.

The most evident dependence on $T_{\rm bol}$ is seen in the overall ice column (Figure \ref{fig:icebudget}). The absolute column densities of the major ices decrease toward the
high-$T_{\rm bol}$ sources \textcolor{red}{(Section \ref{subsec:trendsinabundance}).} 
\textcolor{red}{However, the decline is not uniform across all species. Several organic species reach their largest column densities toward IRAS 2A rather than IRS2B, indicating substantial source-to-source variations in the ice inventory. As $T_{\rm bol}$ and $L_{\rm bol}$ were measured 10--12 yr before the JWST observations, we checked for a recent accretion burst by comparing the archival Spitzer and WISE photometry of
\citet{tobin2016} with the MIRI spectra. Neither IRS2B nor IRAS 2A is brighter in the JWST epoch: the spectra match or lie below the archival fluxes, and the
\textit{Spitzer}/MIPS 24~$\mu$m point of IRS2B agrees with the spectrum. We therefore find no evidence that a recent burst in IRS2B explains its different $T_{\rm bol}$ or its lower abundances of volatile ices, although the sparse sampling cannot exclude earlier variability.}

The comparison with the H$_2$O-normalized abundances provides a useful distinction. Some of the decrease seen in the absolute column densities is reduced after normalization to H$_2$O, whereas several species retain substantial source-to-source differences. Relative to H$_2$O, the volatile and organic species do not decrease monotonically with $T_{\rm bol}$: they are lowest in IRS2B, peak in IRAS 2A, and decline again toward IRAS 1A and TMC1A. For CH$_3$OH, the IRS2B value reflects the limited sensitivity of the MIRI spectrum at 9.7\,$\mu$m, where the band reaches the noise level, and does not imply that CH$_3$OH is absent; the 3.4\,$\mu$m band would be required to constrain it. In contrast, NH$_3$ decreases from $\sim$7\% (IRS2B) and $\sim$5\% (IRAS 2A) to $\sim$1\% (Class I), CO$_2$ stays at 13--18\%, CO increases from $\sim$20\% (IRS2B, IRAS 2A) to 27\% (IRAS 1A) and 51\% (TMC1A), the organic refractory component increases toward the Class I sources, and CH$_3$COOH increases from IRS2B to a maximum in IRAS 1A.

\textcolor{darkgreen}{A key question is whether these lower COM 
abundances toward the Class~I sources reflect 
genuine chemical depletion or simply reduced 
sensitivity from a lower total ice column. 
IRS2B provides a direct test: despite having 
the second-largest total ice column in the 
sample ($422.6 \times 10^{17}$\,cm$^{-2}$, 
Figure~\ref{fig:icebudget}), its COM/H$_2$O 
abundances are among the lowest in the sample 
(Table~\ref{tab:model_obs_comparison_full}). 
Column density sensitivity therefore cannot 
explain the COM variations. Among the four 
sources, IRAS~2A shows the highest COM/H$_2$O 
abundances and both Class~I sources show 
substantially lower values: CH$_3$OH decreases 
from 4.28\% to 0.96\% and 0.53\%, CH$_3$CH$_2$OH from 1.76\% to 0.53\% and 
0.16\%, and CH$_3$CHO from 0.60\% to 0.31\% 
and 0.004\%, relative to H$_2$O, toward 
IRAS~1A and TMC1A respectively, corresponding 
to decreases of factors 2 to 150. 
The H$_2$O-normalized depletion of volatile 
organics is therefore real and not an artifact 
of the reduced total ice column, consistent 
with \citet{chen2026}.}

The behavior with $L_{\rm bol}$ differs from that with $T_{\rm bol}$. The four sources have
$L_{\rm bol}=3.6$, $19$, $9.1$, and $2.7 L_\odot$ for IRS2B, IRAS 2A,
IRAS 1A, and TMC1A, respectively. Thus, the luminosity reaches its
largest value in IRAS 2A and decreases toward the two Class I sources, rather than following the ordering defined by $T_{\rm bol}$. Ordered by $L_{\rm bol}$, the abundances of CH$_3$OH, H$_2$CO, CH$_3$CH$_2$OH and CH$_4$ decrease from IRAS 2A to IRAS 1A, and are low in both IRS2B and TMC1A. This is a closer-to-monotonic ordering than seen with $T_{\rm bol}$, where IRS2B breaks the sequence. NH$_3$, CO$_2$, NH$_4^+$ and OCN$^-$ do not follow $L_{\rm bol}$, whereas CO decreases with $L_{\rm bol}$ (from 51\% in TMC1A to 20\% in IRAS 2A). Because the highest abundances coincide with the single most luminous source (IRAS 2A), and IRS2B and TMC1A differ in class but have similar $L_{\rm bol}$ and low abundances, we do not interpret this as a causal dependence.

This difference between the two indicators is also consistent with the broader observational picture. Although luminosity and bolometric
temperature are both commonly used to characterize embedded protostars,
the luminosity of an individual protostar can depend on its accretion
history and can show substantial dispersion at a given evolutionary
stage \citep[e.g.][]{dunham2014}. We therefore regard $L_{\rm bol}$ primarily as a measured
property of the individual sources and avoid interpreting it as an
evolutionary coordinate in the present sample. IRS2B and IRAS 2A have $T_{\rm bol}=43$ and $69$ K, respectively, yet their individual ice abundances are not identical. Conversely, the two Class I sources also do not have identical molecular inventories.
The source-to-source scatter at similar evolutionary classifications
therefore indicates that the detailed ice composition is not determined by evolutionary stage alone. Variations in the initial ice composition and in the physical conditions experienced by the ice can contribute to this scatter. \textcolor{red}{Taken together, the amount of ice-bearing material decreases toward higher $T_{\rm bol}$, whereas the abundances of volatile and complex organic species are non-monotonic in $T_{\rm bol}$ (peaking in IRAS 2A) and are ordered about as well by $L_{\rm bol}$ as by $T_{\rm bol}$. With only four sources, of which one (IRAS 2A) dominates these trends, the comparisons identify broad tendencies in the central values rather than statistical correlations: the smallest possible two-sided $p$-value of a rank correlation of four points is 0.08, and the differences between IRAS 2A and the Class I sources are only $\sim$1--3$\sigma$ given the column-density uncertainties.}
\subsection{Thermal Processing and Chemical Differentiation}
\label{sec:thermal_processing}
\subsubsection{CO$_2$ Ice Profiles as Tracers of Thermal Processing}
\label{subsec:co_co2_profile}
\begin{figure*}[tbh]
    \centering
    \includegraphics[width=\textwidth]{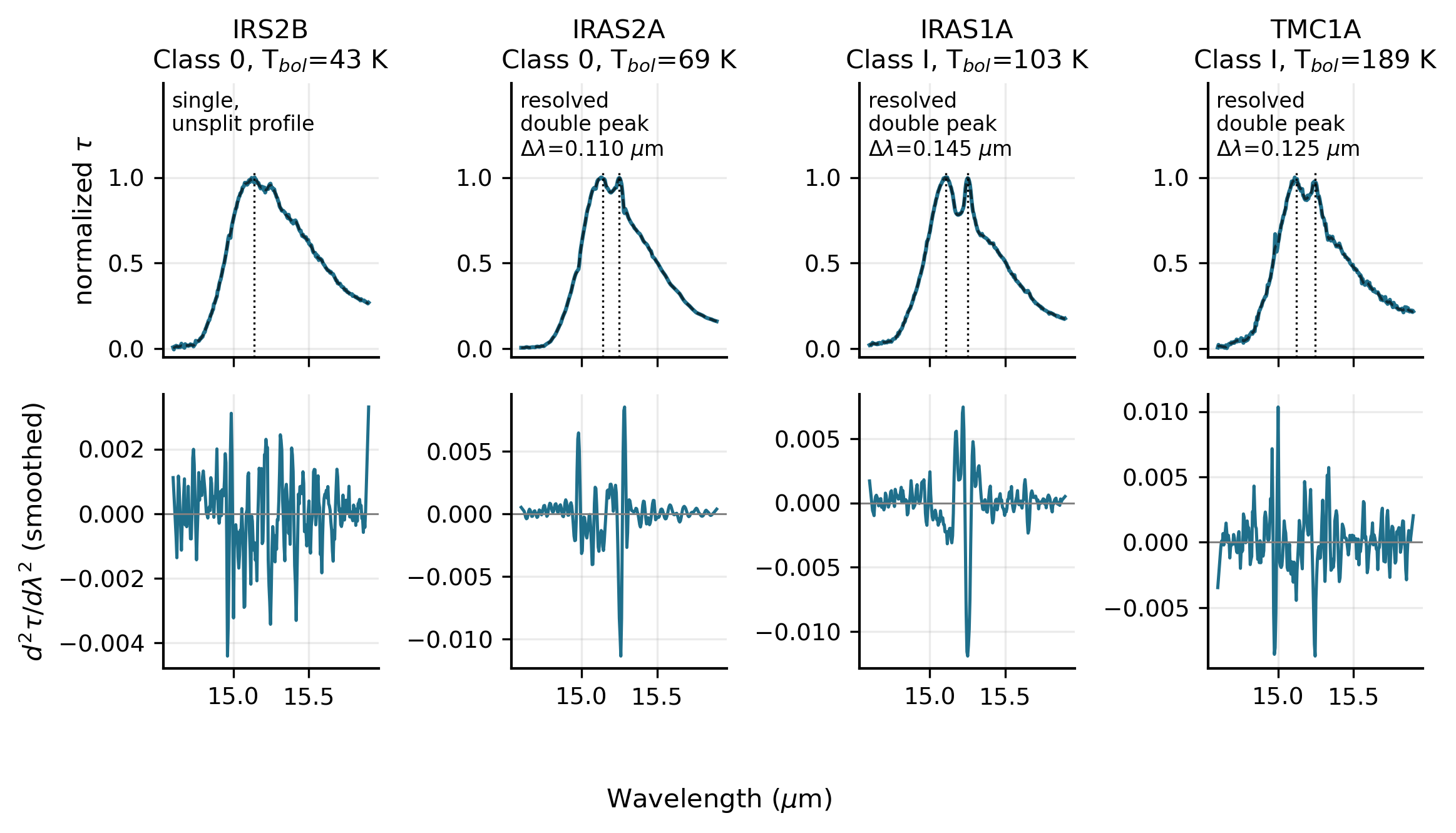}
    \caption{Curvature analysis of the continuum-subtracted CO$_2$ 15.2~$\mu$m bending-mode absorption profiles for the four protostellar sources ordered by increasing bolometric temperature ($T_{\mathrm{bol}}$). The upper panels show the normalized optical depth profiles, while the lower panels present the corresponding smoothed second derivatives, $d^2\tau/d\lambda^2$, used to identify and quantify the degree of peak splitting. } 
    \label{fig:co2_curvature}
\end{figure*}

The CO$_2$ ice absorption profile is a useful tracer of the thermal history of protostellar ice mantles because its shape changes with warming, segregation, and mixing with other ice species \citep{gerakines1999, pontoppidan2008,boogert2015}. In IRAS 2A, the CO$_2$ bending mode at 15 $\mu$m shows a double-peaked profile. The blue peak is well reproduced by pure CO$_2$ ice and is linked to CO$_2$ segregation or distillation \citep{pontoppidan2008, rocha2025}. \textcolor{red}{The red wing is reproduced by the H$_2$O:CO$_2$ (1:0.14) ice mixture at 10 K, tracing CO$_2$ in an H$_2$O-rich matrix}. Similar CO$_2$ band splitting is seen in the other sources, although with different strengths. To compare the profile shapes independent of column density, the continuum-subtracted CO$_2$ profiles were normalized to their peak optical depth as shown in the Figure \ref{fig:co2_curvature}.

The normalized profiles show clear differences in their substructure. The curvature analysis in Figure \ref{fig:co2_curvature} shows that IRS2B has a smooth peak with no statistically significant splitting. IRS2B is also the coldest source, with $T_{\rm bol}$ = 43 K, and is therefore expected to have experienced the least thermal processing. This is consistent with the low NH$_4^+$/NH$_3$ ratio found for IRS2B. In contrast, IRAS 2A, IRAS 1A, and TMC1A show resolved double peaks, indicating that part of the CO$_2$ ice has undergone segregation or crystallization. These profiles are consistent with CO$_2$ moving out of the H$_2$O-rich matrix during heating and forming more ordered CO$_2$-rich regions, which produce the observed splitting \citep{gerakines1999, ehrenfreund1999}.
The peak separations provide a measure of the degree of structural processing. IRAS 2A has a separation of about 0.11 $\mu$m, IRAS 1A has the largest separation of about 0.145 $\mu$m, and TMC1A has a separation of about 0.125 $\mu$m. \textcolor{red}{Although the double-peaked profile is characteristic of segregated, relatively pure CO$_2$ ice, variations in peak separation should not be interpreted as a direct measure of the degree of thermal processing. Instead, they may reflect differences in the physical conditions and thermal histories of the ice, including sustained protostellar heating or episodic heating events, as well as variations in the contributions of ice along the line of sight \citep{pontoppidan2008,boogert2015}; once segregation occurs, the structure can persist after the ice cools \citep{kim2012,boogert2015}}.


Overall, the CO$_2$ profiles indicate moderate thermal processing from the Class 0 to Class I stage rather than complete restructuring of the ice mantle. The broad red wings and similar normalized profiles show that a large fraction of CO$_2$ remains in H$_2$O-rich ice. The double-peaked substructure therefore likely traces localized processing of part of the ice reservoir rather than complete crystallization.



\subsubsection{Comparing Class 0 vs. Class I: Evidence for Thermal Processing}
\label{subsec:class0_vs_class1}
\begin{table*}
\centering
\caption{Ice column densities of NH$_4^+$, NH$_3$ and OCN$^-$, and the derived
NH$_4^+$/NH$_3$ and NH$_4^+$/OCN$^-$ ratios for the target sources, compared
with dense-cloud and Class~0 measurements from the literature.}
\label{tab:nh4_ratios}
\setlength{\tabcolsep}{5pt}
\renewcommand{\arraystretch}{1.25}
\begin{tabular}{l c c c c c c c c}
\toprule
Source & $T_{\mathrm{bol}}$ & Class$^{a}$ &
$N(\mathrm{NH_4^+})$ & $N(\mathrm{NH_3})$ & $N(\mathrm{OCN^-})$ &
NH$_4^+$/NH$_3$ & NH$_4^+$/OCN$^-$ & Ref. \\
 & (K) & & \multicolumn{3}{c}{($10^{17}$~cm$^{-2}$)} & & & \\
\midrule
\multicolumn{9}{l}{\textit{Target sources}} \\
IRS2B   & 43  & 0 & $16.29^{+11.42}_{-11.14}$ & $19.49^{+12.68}_{-12.92}$ & $3.08^{+2.16}_{-2.16}$ & $0.84^{+0.81}_{-0.79}$ & $5.29^{+5.24}_{-5.18}$ & 1 \\   
IRAS 2A  & 69  & 0 & $37.3^{+17.9}_{-14.2}$    & $16.2^{+7.8}_{-6.2}$      & $4.9^{+1.6}_{-2.22}$   & $2.30^{+1.41}_{-1.41}$ & $7.61^{+5.02}_{-3.82}$ & 1 \\
IRAS 1A  & 103 & I & $3.58^{+2.51}_{-2.51}$    & $1.07^{+0.75}_{-0.75}$    & $0.68^{+0.47}_{-0.47}$ & $3.35^{+3.32}_{-3.32}$ & $5.26^{+5.18}_{-5.18}$ & 1 \\
TMC1A   & 189 & I & $1.17^{+0.82}_{-0.82}$    & $0.26^{+0.18}_{-0.18}$    & $0.19^{+0.13}_{-0.13}$ & $4.50^{+4.43}_{-4.43}$ & $6.16^{+6.03}_{-6.03}$ & 1 \\
\midrule
\multicolumn{9}{l}{\textit{Dense clouds (background stars, Cha~I)}} \\
NIR38   & \ldots & \ldots & 5.7$^{b}$ & $3.0^{+6.7}_{-0.9}$$^{c}$ & 0.2$^{b}$ & $1.90^{+0.81}_{-1.31}$$^{c}$ & 28.5 & 2 \\
J110621 & \ldots & \ldots & 7.8$^{b}$ & $6.6^{+4.5}_{-1.8}$$^{c}$ & 0.3$^{b}$ & $1.18^{+0.44}_{-0.48}$$^{c}$ & 26.0 & 2 \\
\midrule
\multicolumn{9}{l}{\textit{Class~0 protostars (Orion~A)}} \\
HOPS-56  & 48.1 & 0 & $26.7 \pm 1.8$ & \ldots$^{d}$ & $3.19 \pm 0.31$ & \ldots & $8.37 \pm 0.99$  & 3 \\
HOPS-60  & 54.1 & 0 & $20.3 \pm 1.7$ & \ldots$^{d}$ & $2.76 \pm 0.39$ & \ldots & $7.36 \pm 1.21$  & 3 \\
HOPS-91  & 41.7 & 0 & $23.3 \pm 2.3$ & \ldots$^{d}$ & $1.25 \pm 0.17$ & \ldots & $18.64 \pm 3.13$ & 3 \\
HOPS-96  & 35.6 & 0 & $41.1 \pm 3.9$ & \ldots$^{d}$ & $3.25 \pm 0.45$ & \ldots & $12.65 \pm 2.12$ & 3 \\
HOPS-108 & 38.2 & 0 & $33.9 \pm 1.9$ & \ldots$^{d}$ & $3.11 \pm 0.37$ & \ldots & $10.90 \pm 1.43$ & 3 \\
\bottomrule
\end{tabular}

\vspace{4pt}
\begin{minipage}{0.95\textwidth}
\footnotesize
\textbf{Notes.}
$^{a}$~Class~0 for $T_{\mathrm{bol}} < 70$~K, Class~I for $70 \le T_{\mathrm{bol}} < 650$~K \citep{chen1995}.
$^{b}$~Local fits; no uncertainty tabulated.
$^{c}$~NH$_3$ from the 9.01~$\mu$m umbrella mode (global fit); uncertainties are 3$\sigma$ confidence intervals, and the ratio uncertainty reflects NH$_3$ only.
$^{d}$~NH$_3$ not measured (6.3~$\mu$m band contaminated by PAH emission).
NH$_4^+$ from ref.~3 (Table~5) converted from $10^{18}$ to $10^{17}$~cm$^{-2}$; HOPS-73 omitted as no NH$_4^+$ column density was derived.
Ratio uncertainties are propagated from the asymmetric column-density errors.\\
\textbf{References.} (1) This work; (2) \citet{mcclure2023}; (3) \citet{petrashkevich2026}.
\end{minipage}
\end{table*}

Figure \ref{fig:cdvsindicators} compares the abundances of individual ice species relative to H$_2$O as a function of $T_{\rm bol}$ and $L_{\rm bol}$, allowing us to trace changes in the ice composition independent of the total ice column density. The largest variations are seen among several of the neutral organic species, whereas CO$_2$, NH$_4^+$, OCN$^-$, and the summed refractory organic component show substantially
smaller source-to-source changes (Figure \ref{fig:cdvsindicators}). \textcolor{red}{The neutral organic species vary most strongly (Section \ref{subsec:ice_evolution}), whereas CO$_2$, NH$_4^+$, and OCN$^-$ vary by smaller factors.} The relatively small variation of these components indicates that their abundances are more closely tied to the bulk H$_2$O-rich ice than are the more strongly varying neutral organic species. This behavior by itself does not establish that these species are unaffected by thermal
processing, but it does show that their relative abundances change less strongly across the $T_{\rm bol}$ range sampled here. \textcolor{red}{The chemistry behind the ionic species is discussed in Section \ref{subsec:acid-base}}. The comparison with CO$_2$ segregation provides a related constraint on
the thermal history. Laboratory experiments show that CO$_2$--H$_2$O
ices undergo measurable segregation during warming, with substantial
changes beginning at temperatures of order $60$ K for the mixtures studied by \citet{pontoppidan2008}. However, the presence of NH$_4^+$ and OCN$^-$ does not require strong CO$_2$ segregation in the observed sample. We therefore interpret the ionic abundances and CO$_2$ segregation as complementary indicators of ice processing but not a direct measure of thermal environment. 
\subsubsection{Salt Formation via Acid--Base Chemistry}
\label{subsec:acid-base}
\begin{figure*}[tbh]
    \centering
    \includegraphics[width=\linewidth]{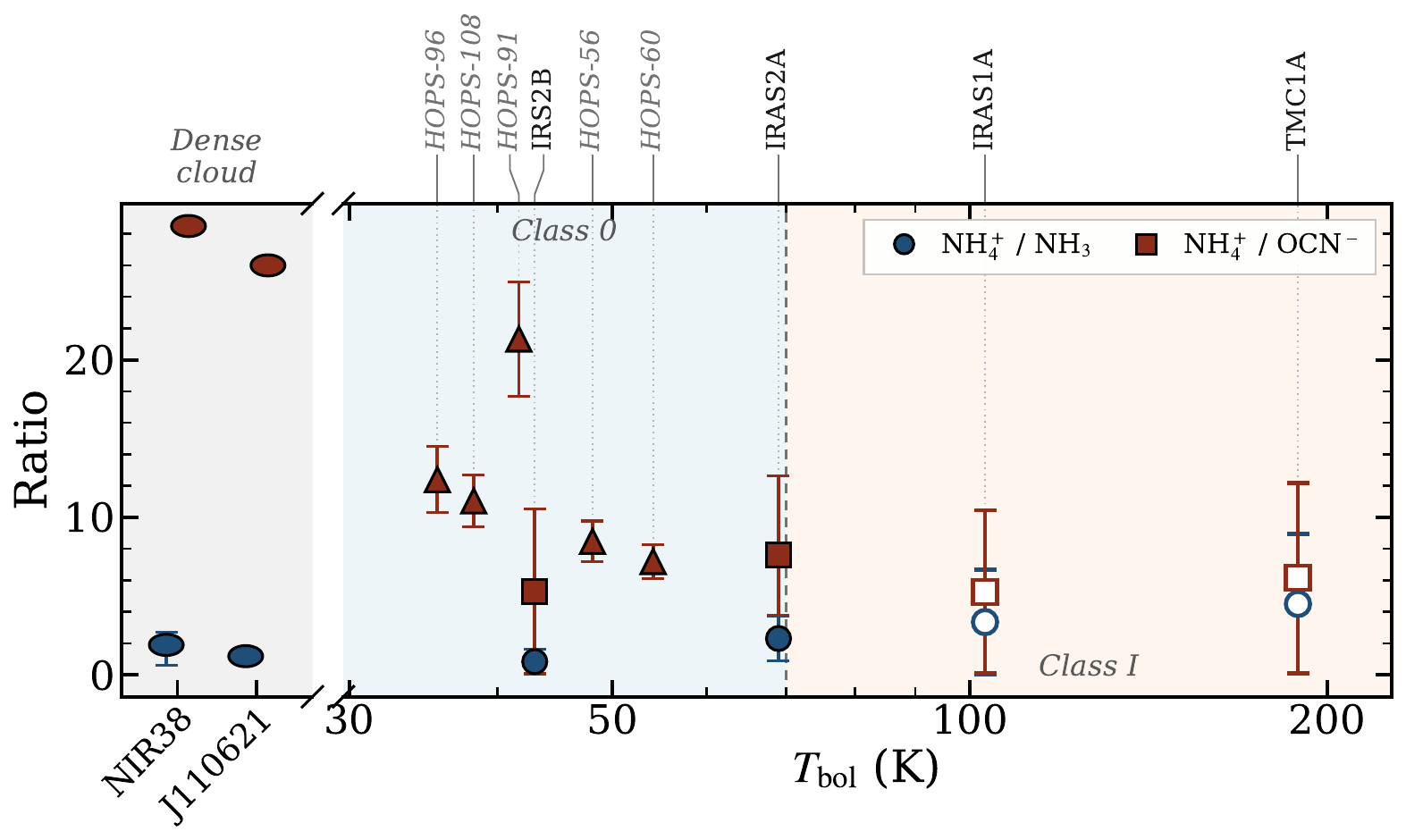}
\caption{Column-density ratios NH$_4^+$/NH$_3$ (blue circles) and 
NH$_4^+$/OCN$^-$ (brown squares) toward IRS2B, IRAS~2A, 
IRAS~1A, and TMC1A (this work), together with dense-cloud 
sightlines (NIR38, J110621; \citealt{mcclure2023}) and Class~0 
protostars in Orion~A (HOPS sources; \citealt{petrashkevich2026}) 
from Table~\ref{tab:nh4_ratios}. The ratios are plotted as a 
function of bolometric temperature ($T_{\rm bol}$), indicated 
below each source name. Circles and squares are the four target sources (filled: Class~0, open: Class~I), triangles are the Orion~A Class~0 protostars, and the points at the left are the dense-cloud sightlines. The vertical dashed line marks the Class~0/Class~I boundary ($T_{\rm bol}=70$~K). 
Error bars represent the propagated uncertainties in the 
corresponding column-density ratios.}
    \label{fig:ionicratios}
\end{figure*}
Figure~\ref{fig:ionicratios} compares the relative abundances of the three nitrogen-bearing ice components NH$_3$, NH$_4^+$, and OCN$^-$ through the ratios ${\rm NH_4^+}/{\rm NH_3}$ and
${\rm NH_4^+}/{\rm OCN^-}$ as a function of $T_{\rm bol}$.
The two ratios exhibit different behavior. Within our four target
sources, the central value of ${\rm NH_4^+}/{\rm NH_3}$ increases from $0.8\pm0.8$ in IRS2B to $4.5\pm4.4$ in TMC1A, suggesting an increasing relative contribution of NH$_4^+$ compared with the neutral NH$_3$ reservoir toward the higher-$T_{\rm bol}$ sources, although the uncertainties overlap ($\sim1\sigma$). In contrast,
${\rm NH_4^+}/{\rm OCN^-}$ remains within $\sim5$--8, with no clear monotonic dependence on $T_{\rm bol}$. The comparison with other environments provides additional context. The two dense-cloud sightlines NIR38 and J110621 reported by \citet{mcclure2023} have
${\rm NH_4^+}/{\rm OCN^-}$ ratios of $\sim28.5$ and $\sim26$,
respectively, whereas the five independent Class~0 sources reported
by \citet{petrashkevich2026} span $\sim7$--19. Our protostellar measurements ($5.3$--$7.6$) therefore lie at or below the lower end of the Class~0 range and below the dense-cloud values, although the uncertainties ($\pm4$--5) are comparable to the differences. This suggests a possible decrease in
${\rm NH_4^+}/{\rm OCN^-}$ from the cold-cloud to protostellar stages,
although the scatter and differences among the datasets preclude
interpreting this as a well-defined evolutionary sequence. For the sources in common with \citet{nazari2026}, our OCN$^-$ column density toward IRAS~1A (Per-emb-35; $0.68\times10^{17}$ versus $1.25\times10^{17}$\,cm$^{-2}$) agrees within the uncertainties, whereas toward IRAS~2A and IRS2B (Per-emb-22) our values ($4.9$ and $3.1\times10^{17}$\,cm$^{-2}$) are higher than theirs ($1.7$ and $0.9\times10^{17}$\,cm$^{-2}$) by factors of $\sim$3.

The different behavior of the two ratios suggests that the ionic
and neutral nitrogen reservoirs do not evolve in the same manner.
Within our sample, the factor-of-five increase in the central values of ${\rm NH_4^+}/{\rm NH_3}$ (which is not significant given the uncertainties) contrasts with the comparatively restricted ${\rm NH_4^+}/{\rm OCN^-}$ range. The latter also overlaps with the
values measured toward several independent Class~0 sources,
particularly HOPS-56 and HOPS-60. Thus, while the relative partitioning
between NH$_4^+$ and NH$_3$ changes substantially across our
protostellar sample, NH$_4^+$ and OCN$^-$ remain comparatively closely
associated once the protostellar stage is reached. The higher
${\rm NH_4^+}/{\rm OCN^-}$ ratios measured toward the dense clouds
indicate that this association is not necessarily characterized by a
fixed ratio throughout the preceding molecular-cloud phase.

The close association between NH$_4^+$ and OCN$^-$ is chemically
plausible because the two ions can be produced together through
acid--base chemistry involving HNCO and NH$_3$. In particular, the
reaction
\begin{equation}
    {\rm HNCO + NH_3 \rightarrow NH_4^+ + OCN^-}
\end{equation}
has been identified in laboratory studies of astrophysical ice
analogues \citep{vanbroekhuizen2004,raunier2004}. Spontaneous formation
of NH$_4^+$OCN$^-$ was observed at 10~K in HNCO/NH$_3$/H$_2$O ices by
\citet{raunier2004}, demonstrating that this salt can form under
cold-ice conditions. Furthermore, kinetic measurements of the thermal
reaction yield an activation energy of only $0.4$~kJ~mol$^{-1}$
($\simeq48$~K) \citep{mispelaer2012}. Thus, formation of
NH$_4^+$OCN$^-$ does not require temperatures associated with
sublimation of the bulk H$_2$O ice and could occur during the cold
molecular-cloud phase.

Taken together, the observations support a picture in which
NH$_4^+$--OCN$^-$ chemistry can be established before or during the
early protostellar phase, while the relative partitioning of nitrogen
between NH$_3$ and NH$_4^+$ continues to change as the protostellar
environment evolves. The lower ${\rm NH_4^+}/{\rm OCN^-}$ ratios
toward protostellar sources compared with the dense-cloud sightlines
suggest that the relative abundances of the two ions may be modified
during this transition, through changes in formation pathways, ice
processing, or the contribution of other counterions. Consequently,
the observed ${\rm NH_4^+}/{\rm OCN^-}$ ratios are best interpreted as
evidence for chemically related ionic reservoirs rather than as a
direct measure of a fixed NH$_4^+$OCN$^-$ salt abundance.


\subsubsection{The Carbon Budget}
\label{subsec:carbonbudget}
\begin{figure}
    \centering
    \includegraphics[width=\linewidth]{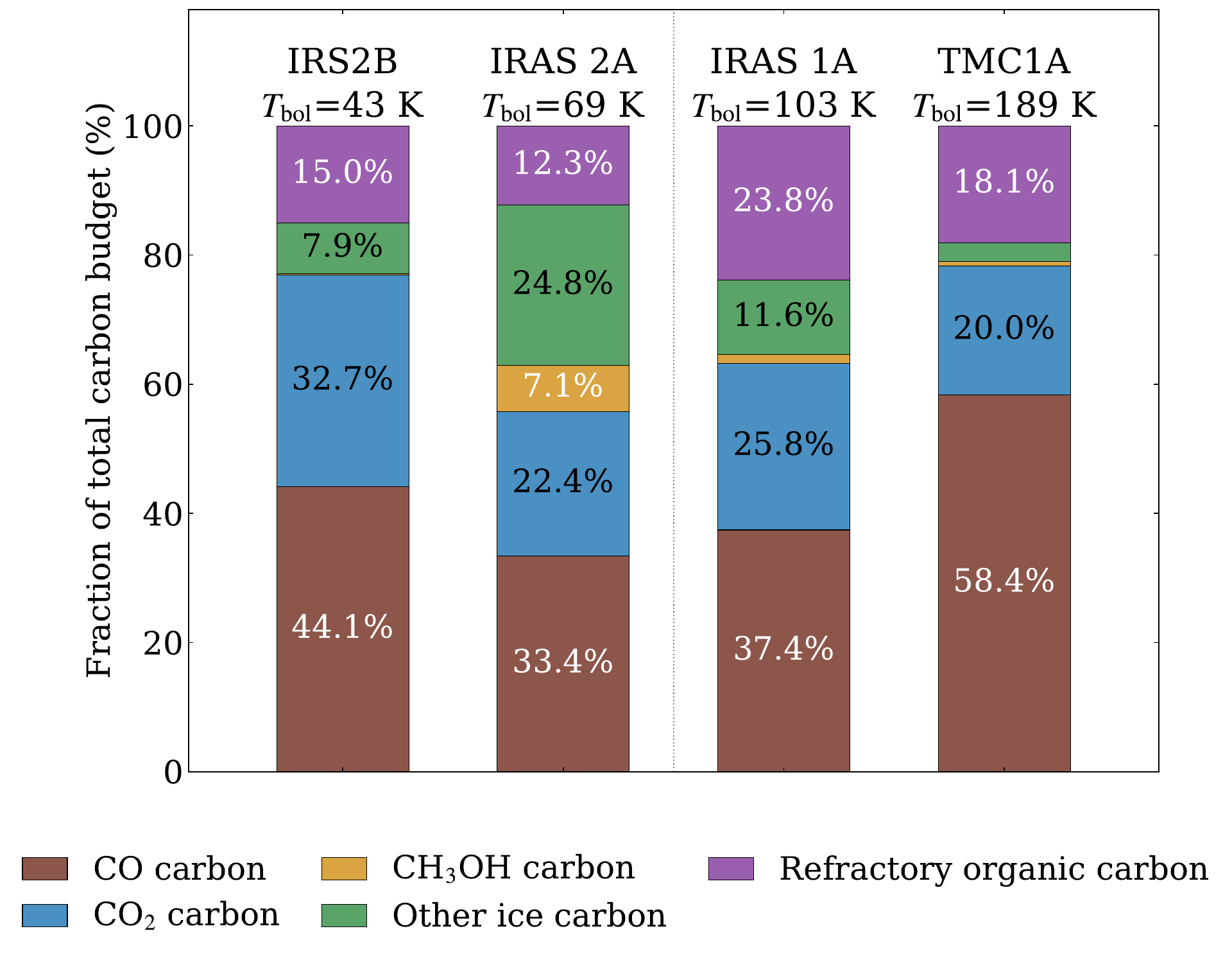}
    \caption{Carbon partitioning among the major ice reservoirs across the protostellar evolutionary sequence. The stacked bars show the fraction of total carbon retained in a given reservoir to the total carbon budget. Different reservoirs are indicated in different colors. The percentages indicate the contribution of each reservoir to the total carbon inventory. }
    \label{fig:carbonbudget}
\end{figure}

 Figure \ref{fig:cdvsindicators} shows the abundance of the refractory component relative to H$_2$O ice, while Figure \ref{fig:carbonbudget} shows the partitioning of the ice-phase carbon
budget among CO, CO$_2$, CH$_3$OH, other ice carbon, and refractory organic
carbon across the Class 0--Class I sources. The carbon inventory is dominated
by CO and CO$_2$ together with organic material, but the relative contributions
of these reservoirs differ substantially among the sources. In the two
Class 0 sources, CO accounts for $\sim$33--44\% of the total carbon budget,
whereas CO$_2$ contributes $\sim$22--33\%. Thus, approximately one-half to
three-quarters of the carbon is associated with these two simple ice
reservoirs. At the same time, refractory organic carbon already represents
$\sim$12--15\% of the total carbon budget. This indicates that a significant
fraction of the carbon is already associated with a relatively non-volatile
organic component during the Class 0 stage.

The Class I sources show a different distribution of the organic carbon
reservoirs. In IRAS 1A, refractory organic carbon contributes
$\sim$24\% of the total carbon budget, whereas other ice carbon contributes
$\sim$12\% and CH$_3$OH is only a minor component. In TMC1A, CO is the
dominant carbon reservoir, accounting for $\sim$58\% of the total carbon
budget, while CO$_2$ and refractory organic carbon contribute $\sim$20\%
and $\sim$18\%, respectively. The contribution from other ice carbon is
only a few percent in this source. The carbon budget therefore does not show a simple progression in which volatile carbon is monotonically converted into refractory organic material. Instead, the observations
indicate that several carbon reservoirs coexist and that their relative
importance changes across the evolutionary stages represented by the sample.

\textcolor{red}{The large CO contribution deserves particular consideration because CO is substantially more volatile than CO$_2$ and the refractory organic component, and its retention in the solid phase is sensitive to the thermal history and physical conditions of the ice. The large CO fraction observed in TMC1A therefore does not, by itself, imply chemical production of CO during the evolution from Class 0 to Class I. Rather, it demonstrates that a substantial fraction of the carbon inventory can remain in a simple, highly volatile form even in a more evolved protostellar source. This has implications for the subsequent chemical evolution of the circumstellar disk, where the partitioning of carbon and oxygen between gas and solids regulates the gas-phase C/O ratio and, consequently, the chemical composition of the planet-forming environment. Observations of protoplanetary disks with ALMA have shown that the gas-phase elemental abundances and C/O ratios can depart significantly from interstellar values owing to the sequestration of volatile species in icy grains, radial transport, and chemical processing \citep{oberg2011b, bergin2016, miotello2019}. Complementary JWST observations of the inner disk gas have revealed carbon-rich molecular emission in some systems, indicating that the gas-phase C/O ratio can also be shaped by the redistribution of volatile material and the preferential depletion of oxygen-bearing species \citep{tabone2023}. In this context, the CO-rich ice inventory of TMC1A highlights the importance of considering both volatile and refractory carbon reservoirs when tracing the chemical inheritance of forming planetary systems.}

The organic reservoirs show a somewhat different behavior. CH$_3$OH
contributes $\sim$7\% of the total carbon budget in IRAS 2A but becomes only a minor component in the Class I sources. Similarly, the contribution from other ice carbon decreases from $\sim$25\% in IRAS 2A to only a few percent in TMC1A. In contrast, the refractory organic component contributes
$\sim$12--15\% in the Class 0 sources and $\sim$18--24\% in the Class I sources. The decrease in the more volatile organic reservoirs together with the persistence of a substantial refractory component is consistent
with progressive chemical and physical processing of the ice mantles. Nevertheless, the two Class I sources have relatively less carbon in the identified volatile organic components compared with the refractory component than does IRAS 2A. This behavior is consistent with a change in the balance between volatile and refractory organic carbon during the embedded stages.
Laboratory experiments provide a plausible chemical context for this interpretation. UV irradiation and thermal processing of methanol-bearing ice mixtures can produce increasingly complex organic products and,
after removal of the more volatile components, leave behind a refractory
organic residue \citep{bernstein1995,munozcaro2003,vinogradoff2011}. The residues produced in laboratory experiments contain chemically diverse species, including HMT, amides, carbonyl-containing compounds, POM-like material, and other complex organic products
\citep{bernstein1995,munozcaro2003}. More generally, laboratory studies show that irradiation and thermal processing of simple
H$_2$O--CH$_3$OH--NH$_3$ ice mixtures can generate a chemically diverse organic residue containing both soluble and less volatile material \citep{vinogradoff2011}. These experiments therefore provide a plausible
chemical basis for the presence of a refractory organic reservoir in processed protostellar ices, but they do not establish that the refractory material observed here formed exclusively from CH$_3$OH or that the decrease in the volatile organic reservoir quantitatively accounts for the refractory component.

\textcolor{red}{The presence of a substantial refractory organic carbon component in protostellar ices is potentially relevant to the carbon inventory of primitive Solar-System bodies. Comet 67P/Churyumov--Gerasimenko contains a carbon-rich refractory dust component \citep{fray2016}, while Rosetta/COSIMA measurements indicate that its cometary dust contains substantial organic matter, with the refractory organic material showing isotopic and elemental properties consistent with a relatively primitive component of the Solar-System inventory \citep{fray2016,altwegg2019}. Laboratory processing of astrophysical ice analogs likewise produces refractory organic residues with chemical characteristics relevant to organic material found in primitive Solar-System bodies \citep{bernstein1995,munozcaro2003,vinogradoff2011}. In this context, the detection of a percent-level refractory carbon component already in Class 0 sources demonstrates that a relatively non-volatile organic carbon reservoir can exist before the completion of disk and planetesimal formation, providing a potential starting reservoir for carbon-rich solids that may subsequently be incorporated into primitive planetesimals and comets. This result does not, however, demonstrate that the refractory material in these protostellar sources is directly inherited by cometary objects, since cometary material can be modified during disk evolution, accretion, and subsequent thermal and radiative processing. Nevertheless, the presence of refractory organic carbon at such an early stage is relevant to the broader carbon budget: both protostellar ice mantles and primitive cometary material contain carbon distributed between volatile species and a less volatile organic component.} 

The partitioning shown in Figure \ref{fig:carbonbudget} is also relevant
to the long-standing carbon deficit of the terrestrial planets. The carbon abundance of primitive Solar-System material and the interstellar medium is substantially higher than that found in the terrestrial
planets, indicating that carbon must be redistributed or lost during the
evolution from molecular clouds to planetary bodies. The different physical properties of the carbon reservoirs identified here provide a natural way for this redistribution to occur. \textcolor{red}{As noted above, CO is more volatile than CO$_2$ and the refractory organic component, so these
reservoirs respond differently to warming.
The carbon deficit of terrestrial planets therefore need not result from a single chemical process; it can reflect the subsequent evolution of carbon reservoirs that were already differentiated during the protostellar stage.}

\subsection{Chemical Links from Molecular Clouds to Protostellar Ices and Comets}

\textcolor{red}{\subsubsection{Comparison with Cometary Observations}}

\begin{figure}
    \centering
    \includegraphics[width=\linewidth]{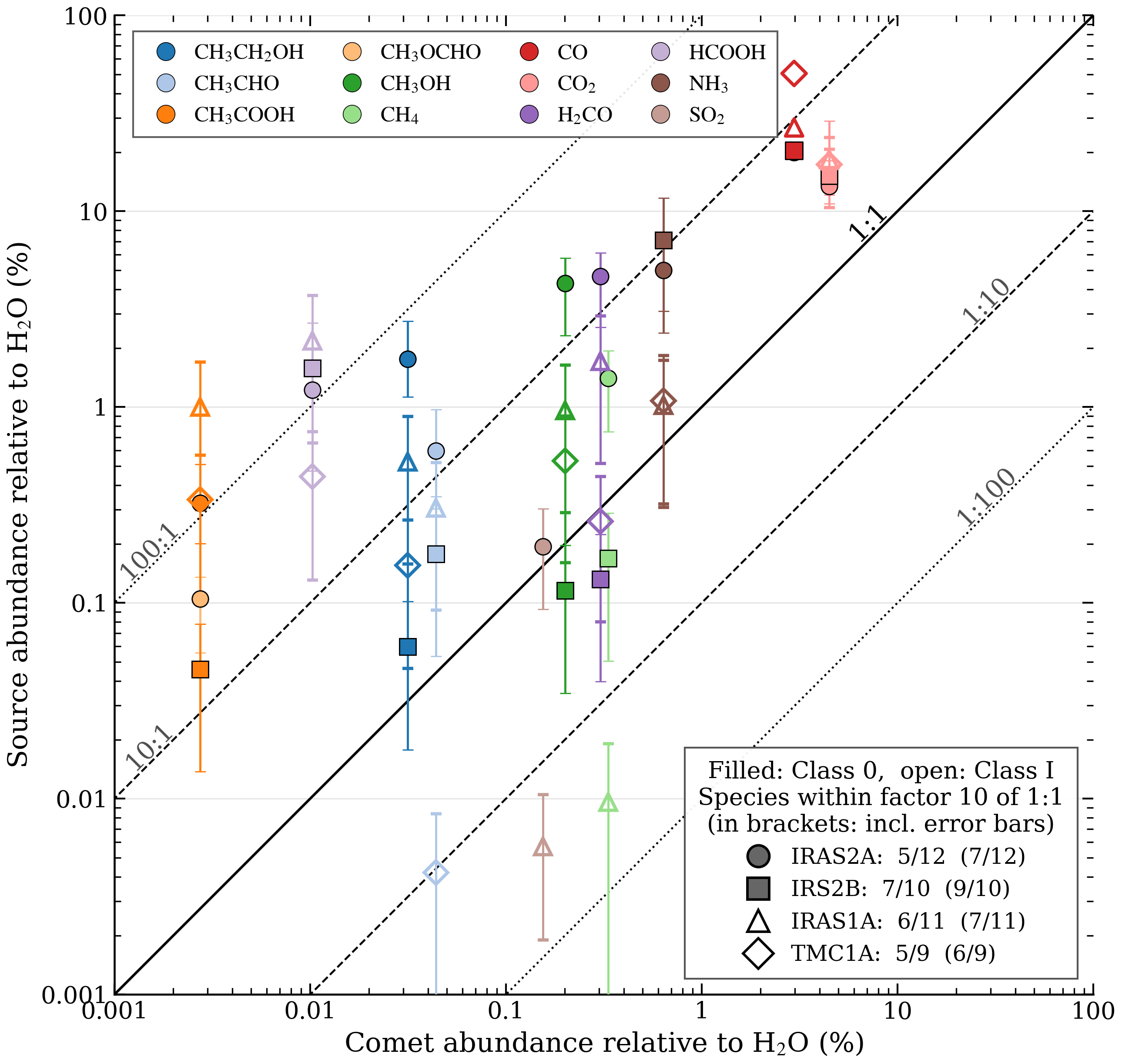}
    \caption{Comparison of ice abundances relative to H$_2$O in four protostellar sources and comet 67P/Churyumov–Gerasimenko with the number of ice abundances to the total number per source appearing within 10$^{-1}$-10$^{1}$ compared to the comet are indicated at the bottom of the Figure. Filled symbols represent Class 0 sources (IRAS 2A and IRS2B), while open symbols correspond to Class I sources (IRAS 1A and TMC1A). Different colors denote individual molecular species. The solid line indicates equal abundances between the protostellar sources and comet 67P, while the dashed and dotted lines correspond to deviations by factors of 10 and 100, respectively. The 67P abundances are from \citet{rubin2019}. The legend gives, for each source, the number of species within a factor of 10 of the cometary value, and in brackets the number when the error bars are included. CH$_3$COOH and CH$_3$OCHO share the same cometary value because the C$_2$H$_4$O$_2$ isomers are blended in the 67P data. CO has no error bars. }
    \label{fig:CometSourcesCorr}
\end{figure}
Figure \ref{fig:CometSourcesCorr} compares the H$_2$O-normalized abundances measured toward the four protostellar sources with those reported for cometary material. \textcolor{red}{Following earlier studies \citep[e.g.,][]{rocha2024,rayalacheruvu2025}, we adopt a factor-of-ten range as a broad order-of-magnitude criterion for consistency rather than as a measure of observational uncertainty. Such a criterion is appropriate given the substantial uncertainties associated with the determination of ice abundances, laboratory band strengths, continuum and silicate decomposition, and the different physical and chemical histories of protostellar and cometary material. }As shown in the Figure \ref{fig:CometSourcesCorr}, 5/12, 7/10, 6/11, and 5/9 of the measured species (including CO and CH$_3$COOH) toward IRAS 2A, IRS2B, IRAS 1A, and TMC1A, respectively, fall within \textcolor{red}{this factor}. Thus, approximately half of the species with available measurements are reproduced to within an order of magnitude in each
source. Although the present analysis does not establish a direct evolutionary connection between protostellar evolutionary stages and comets, the fractions are the same for the two classes (12/22 for Class 0 and 11/20 for Class I, i.e.\ 55\% in both).

The agreement is also strongly dependent on the molecular species. CO$_2$ provides the clearest correspondence: all four sources lie
within the factor-of-ten range of the cometary abundance. Several other relatively simple or O-bearing ice species also show
comparatively good correspondence in at least several of the sources. CH$_3$OH and H$_2$CO, for example, fall within the factor-of-ten range in most of the sources, while NH$_3$ is within the factor-of-ten range in three of the four sources (IRS2B lies $\sim$11 times above the cometary value). In contrast, the agreement is poorer for several of the other organic species. CH$_3$OCHO (measured only toward IRAS 2A) lies outside the factor-of-ten range, CH$_3$CHO lies within it toward IRS2B and IRAS 1A but outside it toward IRAS 2A and TMC1A, and HCOOH is systematically more abundant in the protostellar
lines of sight than in the cometary comparison. CH$_3$CH$_2$OH lies within the factor-of-ten range toward IRS2B and TMC1A but above it toward IRAS 2A and IRAS 1A. CH$_3$COOH, like HCOOH, lies well above the cometary value in all four sources ($\sim$17--360 times the 67P value, which blends the C$_2$H$_4$O$_2$ isomers; IRS2B is within a factor of ten only when the error bars are included). The behavior of CH$_4$ and SO$_2$ is source-dependent and does not provide evidence for a uniform protostellar--cometary correspondence. CO, whose abundance relative to H$_2$O toward the four sources ($20$--$51\%$, adopted from \citet{brunken2024b}) is $\sim$7--17 times the bulk value of $3.1\pm0.9\%$ measured in comet 67P \citep{rubin2019}, is within the factor-of-ten criterion for IRS2B, IRAS 2A and IRAS 1A (7, 7 and 9 times) but not for TMC1A (17 times); the values toward the first three lie inside the cometary range of 0.4--30\% (Table~\ref{tab:model_obs_comparison_full}), while that of TMC1A lies above it. 

Such a partial correspondence is consistent with the broader picture from Rosetta that cometary nuclei contain a mixture of H$_2$O,
CO$_2$, CO, CH$_4$, CH$_3$OH, H$_2$CO, and other volatile and organic species, with substantial source and measurement-dependent variations \citep{altwegg2019}. In particular, the measured
abundances in comet 67P vary with location on the nucleus, heliocentric distance, and the conditions under which material is released into the coma, so the cometary values should not be regarded as a unique reference composition for the primordial ice reservoir. The agreement of CO$_2$, CH$_3$OH, H$_2$CO, and NH$_3$ with cometary abundances therefore shows that abundances of several important ice constituents observed during the protostellar stage are already comparable to those found in cometary material. At the same time, the systematic offsets for some COMs show that the correspondence is not universal. 

The Figure \ref{fig:CometSourcesCorr} therefore provides evidence for chemical continuity at the level of selected ice constituents, rather than requiring the entire molecular inventory of the protostellar ice mantle to be inherited unchanged into comet-forming material.

\begin{table}[t]
\centering
\caption{Main settings of the \texttt{PEGASIS} models M1--M4
\citep{maitrey2025}.}
\label{tab:pegasis_models}
\setlength{\tabcolsep}{6pt}
\begin{tabular}{lcccc}
\hline
 & M1 & M2 & M3 & M4 \\
\hline
Surface chemistry & Diff. & Diff. & Non-diff. & Non-diff. \\
Three-phase scheme$^{a}$ & R16 & HH93 & R16 & HH93 \\
Best-fit epoch (Myr)$^{b}$ & 4 & 9.64 & 4 & 9.64 \\
\hline
\end{tabular}

\vspace{3pt}
\parbox{\columnwidth}{\footnotesize
\textit{Notes.} Diff. = diffusive; Non-diff. = non-diffusive grain-surface
chemistry.
$^{a}$~R16: three-phase treatment of \citet{ruaud16};
HH93: treatment of \citet{HH93}.
$^{b}$~Best-fitting epoch for TMC-1 (CP).
All models adopt $n_{\rm H}=3\times10^{4}$~cm$^{-3}$,
$T_{\rm gas}=T_{\rm grain}=10$~K, $A_V=15$~mag and
$\zeta_{\rm H_2}=1.3\times10^{-17}$~s$^{-1}$.}
\end{table}

\subsubsection{Comparison with \texttt{PEGASIS} Cold-Cloud 
Models: Diffusive versus Non-Diffusive Chemistry}

The comparison with the published \texttt{PEGASIS} cold,
dense-cloud models \citep{maitrey2025} provides an additional
constraint on how much of the observed protostellar ice
inventory could have been established during the preceding
prestellar or molecular-cloud phase. The models of
\citet{maitrey2025} explore both diffusive and non-diffusive
grain-surface chemistry within two three-phase prescriptions.
In the prescription following \citet{ruaud16}, loss of a
molecule from the surface is accompanied by transfer of a
molecule from the mantle to the surface, whereas in the
\citet{HH93} prescription the vacated surface site remains
empty until it is subsequently populated through accretion
or another surface process. Models M1 and M2 employ the
diffusive treatment with the \citet{ruaud16} and \citet{HH93}
prescriptions, respectively, while M3 and M4 adopt the
corresponding non-diffusive treatments. All four models
assume physical conditions representative of a cold, dense
TMC-1-like cloud, with $n_{\rm H}=3\times10^{4}~{\rm cm}^{-3}$,
$T_{\rm gas}=T_{\rm grain}=10~{\rm K}$, $A_V=15~{\rm mag}$,
and $\zeta_{\rm H_2}=1.3\times10^{-17}~{\rm s}^{-1}$
\citep{maitrey2025}. Abundances are taken at the best-fitting
TMC-1 (CP) epochs of \citet{maitrey2025} given in
Table~\ref{tab:pegasis_models}.

\begin{figure*}[ht]
    \centering
    \includegraphics[scale=0.47]{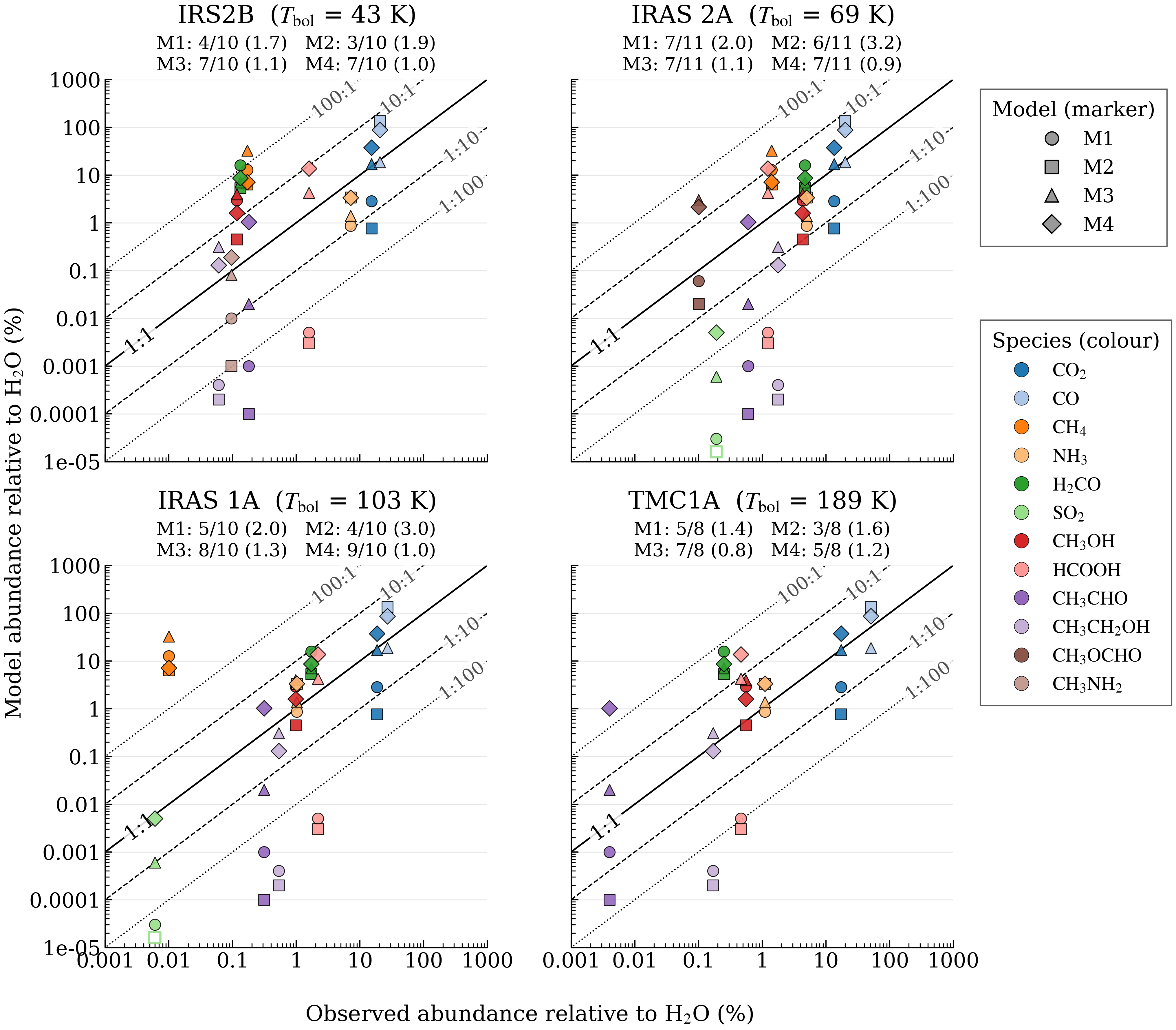}
\caption{Comparison of observed and modelled ice abundances
relative to H$_2$O for IRS2B ($T_{\rm bol}=43$~K),
IRAS~2A (69~K), IRAS~1A (103~K), and TMC1A (189~K).
Marker shapes distinguish models M1--M4 and colours
identify molecular species. The solid diagonal is
one-to-one agreement; dashed and dotted diagonals indicate
factors of 10 and 100, respectively. Only species with a
measured abundance in a given source are shown (ten for
IRS2B and IRAS~1A, eleven for IRAS~2A, and eight for
TMC1A). CH$_3$NH$_2$ appears only for IRS2B and
CH$_3$OCHO only for IRAS~2A; CH$_4$ is absent for TMC1A
where it is not detected. Panel annotations give, for each
model, the number of species whose predicted abundance lies
within a factor of 10 of the observed value out of all
species with an observed abundance in that source\textcolor{darkgreen}{; 
the number in parentheses is the rms deviation between 
model and observation, defined as the root-mean-square 
of $\log_{10}(X_{\rm model}/X_{\rm obs})$ over the same 
species, i.e.\ in dex.} Open symbols mark predictions
below the plotted range.}
\label{fig:abundance_correlation}

\end{figure*}

Comparison with the JWST measurements shows that the
non-diffusive models, M3 and M4, generally provide a closer
representation of the observed ice inventory than the
corresponding diffusive models, although the agreement
remains strongly species-dependent. This is particularly
evident for CO$_2$, for which M3 predicts a CO$_2$/H$_2$O
abundance of 17\%, close to the observed range of 13--18\%,
whereas M1 and M2 predict only 2.8\% and 0.8\%,
respectively. CO is also closest in M3 (19\% versus the
observed 20--51\%), whereas M1, M2 and M4 (87--135\%)
overpredict it by factors of $\sim$2--7; all four models
are nevertheless within a factor of 10 of the observed
CO/H$_2$O in every source. NH$_3$ is reproduced to within
a factor of a few by several models, while H$_2$CO shows a
mixed behavior, with the models generally overpredicting the
abundances measured toward IRS2B and TMC1A but approaching
those toward IRAS~2A and IRAS~1A. \textcolor{darkgreen}{CH$_4$
is overproduced by all four models, by factors of
$\sim$40--190 toward IRS2B and $\sim$600--3000 toward
IRAS~1A.} Thus, the agreement between the cold-cloud models
and the observed simple-ice inventory is not uniform across
species. M3 reproduces 64--88\% of the detected species
within a factor of 10 in every source, and M4 reproduces
63--90\%, compared with 40--64\% for M1 and 30--55\% for
M2. The rms deviations (in dex, of the logarithm of the
model-to-observed ratio) are also smaller for M3 and M4
(0.8--1.3 and 0.9--1.2) than for M1 and M2 (1.4--2.0 and
1.6--3.2). This preference for the non-diffusive models is
not driven by one source, but it is weaker in the counts
than in the rms deviations: in IRAS~2A, for example, M1,
M3 and M4 all reproduce 7/11 species, and M1 and M4 both
reproduce 5/8 toward TMC1A, and the models differ mainly
in how far the remaining species are off. \textcolor{darkgreen}{No
monotonic trend of agreement with $T_{\rm bol}$ is seen,
as the same static cold-cloud abundances are compared with
every source and none of the source-specific protostellar
processing is included in the models; the comparison is
therefore a species-by-species consistency test rather than
a fit.}

The differences between the diffusive and non-diffusive
treatments become more pronounced for several organic
species. For HCOOH, the diffusive models predict only
$0.003$--$0.005\%$ relative to H$_2$O, compared with the
observed $0.4$--$2.2\%$, whereas the non-diffusive models
predict 4--14\%. CH$_3$CHO and CH$_3$CH$_2$OH show similar
increases of several orders of magnitude between the
diffusive and non-diffusive models
(Table~\ref{tab:model_obs_comparison_full}), which bring the
predictions into or close to the observed ranges of
0.004--0.60\% and 0.06--1.8\%, respectively. These
differences demonstrate the strong sensitivity of several
COM abundances to the adopted grain-surface reaction
treatment. CH$_3$OH is less discriminating, with both model
classes producing abundances comparable to at least part of
the observed range, whereas CH$_3$OCHO is substantially
overproduced by the non-diffusive models relative to its
detection toward IRAS~2A.

Taken together, the comparison indicates that at least
part of the molecular inventory observed in protostellar
ices can plausibly be established during the preceding
cold-cloud phase. The closer agreement obtained for several
species with the non-diffusive models suggests that
non-diffusive grain-surface processes can provide an
effective pathway for producing molecular complexity under
cold-cloud conditions, although the species-dependent
discrepancies do not establish the non-diffusive treatment
as uniquely preferred. This interpretation is broadly
consistent with the JWST-era model comparison of
\citet{jimenezserra2025}, which demonstrated substantial
differences among astrochemical codes in their ability to
reproduce observed ice abundances and emphasized the
sensitivity of the results to the adopted chemical networks
and physical and chemical assumptions. It is also consistent
with the conclusions of \citet{garrod2022}, whose models
show that non-diffusive grain-surface and ice-mantle
chemistry can initiate the formation of several COMs at
relatively early times and low temperatures, while
subsequent warm-up chemistry further modifies the molecular
inventory. The present comparison should therefore be
regarded as an inheritance test rather than a complete
evolutionary model of the individual protostellar sources.
The four sources span $T_{\rm bol}=43$--189~K and have
undergone source-dependent collapse, heating, irradiation,
ice restructuring, radical diffusion, and desorption, none
of which is represented by the static TMC-1-like models.

\section{Conclusions}
\label{sec:conclusion}

In this work, we used \texttt{INDRA} to characterize and compare the
JWST/MIRI ice inventories of four embedded protostars spanning the
Class~0--Class~I stages. The main conclusions of this study are summarized
below:

\begin{itemize}

\item The total measured ice column density decreases substantially across
the sample toward increasing $T_{\rm bol}$, while the CO$_2$/H$_2$O ratio
remains comparatively uniform at $\sim$13--18\%. This behavior is consistent
with a progressive reduction of the cold, ice-bearing material along the
line of sight, rather than a corresponding large change in the bulk
CO$_2$/H$_2$O composition.

\item H$_2$O, CO, CO$_2$, NH$_4^+$, and NH$_3$ constitute the dominant
ice reservoirs, together accounting for 89-97\% of the measured
ice inventory in all four sources. Despite the substantial decrease in the
total ice column, the persistence of these major reservoirs indicates that
the bulk ice composition is more robust than many of the minor molecular
components.

\item Several \textcolor{red}{minor} volatile and complex-organic ice species are most abundant toward IRAS 2A and decrease toward the Class I sources, whereas CO$_2$, ionic species, and the organic refractory component show more moderate changes in their abundances relative to H$_2$O. These abundances are non-monotonic in $T_{\rm bol}$ and are not ordered more clearly by $T_{\rm bol}$ than by $L_{\rm bol}$ in this four-source sample. The source-to-source scatter therefore shows that neither indicator alone determines the observed ice composition, which is also sensitive to geometry and to local physical and chemical conditions.

\item The 15~$\mu$m CO$_2$ absorption profiles provide independent evidence
for ice processing. IRAS~2A, IRAS~1A, and TMC1A show signatures consistent
with CO$_2$ segregation and/or crystallization, whereas IRS2B retains a
smoother profile characteristic of a less thermally processed,
H$_2$O-rich ice environment. The CO$_2$ band morphology therefore traces
changes in the thermal history that are not captured by abundance ratios
alone.

\item The nitrogen-bearing ice inventory points to an important role for
acid--base chemistry during the embedded stages. The NH$_4^+$/OCN$^-$
ratio varies comparatively little across the sample, while the central value of NH$_4^+$/NH$_3$ increases toward higher $T_{\rm bol}$ (within the uncertainties). Together with the
persistence of NH$_4^+$ as more volatile species decline, these trends are
consistent with the conversion and retention of a fraction of the nitrogen
inventory in ammonium-bearing salts. The increasing contribution of
NH$_4^+$ associated with the refractory organic component toward the more
evolved sources further suggests continued chemical and thermal processing
of the ice.

\item The partitioning of carbon changes across the sample. Refractory
organic carbon already represents a significant reservoir in the Class~0
sources, contributing $\sim$12--15\% of the total carbon budget, and its
relative contribution increases to $\sim$18--24\% in the Class~I sources.
At the same time, CH$_3$OH and several other volatile organic carbon
carriers generally decrease, while a substantial fraction of the carbon
remains stored in CO and CO$_2$. These trends are consistent with selective
processing of the organic ice reservoir rather than uniform depletion of
all carbon-bearing species.

\item Comparison with cometary abundances shows that $5/12$, $7/10$, $6/11$, and $5/9$ of the compared species toward IRAS~2A, IRS2B, IRAS~1A, and TMC1A, respectively, agree with cometary values within a factor of ten. The overall fractions are the same for the two classes ($12/22$ and $11/20$), and the small sample and the abundance scatter do not establish a direct evolutionary connection between protostellar and cometary material. Instead, the comparison demonstrates that several components of
the protostellar volatile inventory already occupy abundance ranges
comparable to those measured in comets.

\item Comparison with  with cold, dense-cloud \texttt{PEGASIS} models shows that several 
components of the observed protostellar ice inventory can
already be produced under cold-cloud conditions. The non-diffusive models
generally provide closer agreement with the observations than the diffusive
models, including substantial improvements for several organic species,
although the level of agreement remains strongly species-dependent.
The strong sensitivity of the predicted COM abundances to the adopted
grain-surface chemistry, together with the remaining discrepancies between
the models and observations, indicates that both the chemistry established
during the cold-cloud phase and subsequent protostellar processing are
important. The comparison is therefore consistent with a picture in which
part of the ice inventory is inherited from cloud-phase chemistry and is
subsequently selectively preserved or reprocessed during protostellar
evolution, rather than being either completely inherited unchanged or
chemically reset.

\end{itemize}

\textcolor{darkgreen}{This study provides a chemical baseline 
for ice evolution across the Class~0--Class~I 
transition, identifying signatures of selective 
volatile depletion, refractory organic carbon 
enrichment, and nitrogen processing. Observations 
of larger, more diverse protostellar samples, 
now enabled by JWST/MIRI-MRS, are needed to 
statistically disentangle the effects of 
evolutionary stage, luminosity, and envelope 
mass on ice composition and to establish whether 
the trends identified here are universal across 
star-forming environments.}

\section*{Acknowledgments}
L.M. acknowledges funding support from the DAE through the
NISER project RNI 4011. \textcolor{red}{A.C.G. acknowledges support from the project ``Space Observations of Proto-planetary Accretion Disc Evolution (SPADE)” in the framework of the ``PROgramma di RIcerca Spaziale di base (PRORIS)", financed by the Italian Ministry of University and Research (Ministero dell’Universit\`a e della Ricerca; MUR) and from the Large Grant INAF-2024 “Spectral Key fea-tures of Young stellar objects: Wind-Accretion LinKs Explored in the infraRed (SKYWALKER)”.} \textcolor{red}{ V.J.M.L.G. acknowledges support by the Spanish program Unidad de Excelencia María de Maeztu CEX2020-001058-M, financed by MCIN/AEI/10.13039/501100011033, and by the MaX-CSIC Excellence Award MaX4-SOMMA-ICE. V.J.M.L.G. acknowledges support by the European Research Council (ERC) under the European Union’s Horizon 2020 research and innovation program (grant agreement No. 101098309 - PEBBLES). Part of this research was carried out at the Jet Propulsion Laboratory, California Institute of Technology, under a contract with the National Aeronautics and Space Administration (80NM0018D0004). The Open Access Fees for this article was fully funded by the One Nation One Subscription (ONOS) Initiative of Govt. of India (https://ror.org/036h6g940).}

\facilities{JWST}
\software{INDRA \citep{rayalacheruvu2025}}
\clearpage
\appendix
\onecolumngrid
    
\section{List of laboratory data}\label{appendix:labdata}
\begin{table*}[h]
\caption{\label{tab_list} Laboratory data used in this work.}
\renewcommand{\arraystretch}{1.0}
\centering 
\begin{tabular}{lcccccc}
    \hline
    Component & Absorption Features$^{\ddagger}$ & Ratio & T (K) & Database & References \\
    \hline
    pure H$_2$O $^\maltese$ & H$_2$O & – & 15–160 & LIDA & \cite{Oberg2007} \\
    pure H$_2$O UV irr. & H$_2$O & – & 10-10.2 & LIDA & \cite{gerakines1996ultraviolet} \\
    H$_2$O:CH$_4$ & CH$_4$ & 10:1 & 15–16 & UNIVAP & \cite{rocha2017} \\
    H$_2$O:CH$_4$ & CH$_4$ & 10:0.6 & 16 & UNIVAP & \cite{rocha2017}\\
    NH$_3$:CH$_3$OH & NH$_3$, CH$_3$OH & 1:1 & 15 & UNIVAP & \cite{Rocha2020}  \\
    H$_2$O:CH$_3$CHO & H$_2$O, CH$_3$CHO & 20:1 & 15–120 & LIDA & \cite{scheltinga2018} \\
    pure CH$_3$CHO & CH$_3$CHO & – & 15–120 & LIDA & \cite{scheltinga2018} \\
    pure HCOOCH$_3$ & HCOOCH$_3$ & – & 15-120 & LIDA & \cite{Scheltinga2021} \\
    CH$_3$CH$_2$OH:H$_2$O & CH$_3$CH$_2$OH, H$_2$O & 1:20 & 15–160 & LIDA & \cite{scheltinga2018} \\
    CH$_3$CN & CH$_3$CN & – & 15–150 & LIDA & \cite{rachid2022} \\
    H$_2$O:CO$_2$ & CO$_2$ & 1:0.14 & 10-40 & LIDA & \cite{Ehrenfreund1997} \\
    H$_2$O:CO$_2$ & CO$_2$ & 10:1 & 10-170 & LIDA & LIDA$^{\star \star}$ \\
    CO:CO$_2$ & CO$_2$ & 2:1 & 15-130 & LIDA & \cite{schutte1999} \\
    pure CO$_2$$^\maltese$ & CO$_2$ & – & – &  & \cite{pontoppidan2008}  \\
    H$_2$O:NH$_3$:HCOOH & HCOO$^{-}$ & 100:2.6:2 & 14 & LIDA & \cite{Galvez2010} \\
    H$_2$O:CH$_3$COOH & H$_2$O, CH$_3$COOH & 10:1 & 16 & NASA & NASA Cosmic Ice Laboratory$^{\dagger}$ \\
    H$_2$O:CH$_3$OH:NH$_3$:CO:CO$_2$ 
      & Org. res.$^{\star}$
      & 2:1:1:1:1 & 12 & - & \cite{munozcaro2003}  \\
    HCOOH:H$_2$O:CH$_3$OH & HCOOH, CH$_3$OH & 6:68:26 & 15 & LIDA & \cite{bisschop2007}\\
    HNCO:NH$_3$ & OCN$^-$ & 1:1 & 80 & LIDA & \cite{Novozamsky2001} \\
    pure CH$_4$ & CH$_4$ & – & 12.0 & OCdb & \cite{Hudgins1993} \\
    CH$_3$COCH$_3$:H$_2$O & CH$_3$COCH$_3$ & 1:20 & 15 & LIDA & \cite{Rachid2020} \\
    CH$_3$COCH$_3$:H$_2$CO & CH$_3$COCH$_3$, H$_2$CO & 1:20 & 15–150 & LIDA & \cite{Scheltinga2021}\\
    pure SO$_2$ & SO$_2$ & – & 10.0 & LIDA & \cite{Boogert1997} \\
    SO$_2$:CH$_3$OH & SO$_2$ & 1:1 & 10 & LIDA & \cite{Boogert1997} \\
    H$_{2}$O:NH$_{3}$:H$_{2}$S & H$_{2}$O, NH$_{4}^+$, NH$_{3}$  & 10:2:1 & 135 & LIDA & \cite{slavicinska2025} \\
    pure NH$_3$ & NH$_3$ & - & 10-27 & LIDA & \cite{taban2003} \\
    pure CH$_3$OH & CH$_3$OH & - & 15 & LIDA & 
    \cite{scheltinga2018} \\
    pure CH$_3$CH$_2$OH & CH$_3$CH$_2$OH & - & 15-100 & LIDA & 
    \cite{scheltinga2018} \\
    pure HCOOH & HCOOH & - & 30-160 & LIDA & 
    \cite{bisschop2007} \\
    pure H$_2$CO & H$_2$CO & - & 10-50 & LIDA & 
    \cite{gerakins1995} \\
    pure CH$_4$ & CH$_4$ & - & 15-50 & LIDA & 
    LIDA$^{\dagger \dagger}$  \\
    HCOOH:CO$_2$ & HCOOH, CO$_2$  & 9:91 & 130 & LIDA & 
    \cite{bisschop2007} \\ 
        pure CH$_3$NH$_2$ & CH$_3$NH$_2$ & - & 15 & LIDA & \cite{rachid2021} \\
    \hline
\end{tabular}
\label{tab:ice_mixtures}
\tablecomments{ $^{\dagger}$\href{https://science.gsfc.nasa.gov/691/cosmicice/spectra/refspec/Acids/CH3COOH/ACETIC-W.txt}{NASA Cosmic Ice Laboratory reference spectrum for CH$_3$COOH};
$^{\star \star}$\href{https://icedb.strw.leidenuniv.nl/data/26}{LIDA Ice Spectrum for CO$_2$}; $^{\dagger \dagger}$ \href{https://icedb.strw.leidenuniv.nl/data/55}{LIDA Ice Spectrum for CH$_4$}
$^{\star}$ Organic residue consists of species with diverse functional groups including carbonyl (-C=O), carboxylate (-COO$^{-}$), amine (-NH$_{2}$), and -CN containing species. They also consist of carboxylic acid salts, hexamethylenetetramine (HMT), polyoxymethylene (POM); $^{\ddagger}$ Only the absorption features of the ice components for the listed species are included in the database; $^\maltese$ Grain shape corrected ices.\\ Abbreviations: irr. = irradiated ice. }
\end{table*}
\clearpage

\clearpage
\bibliographystyle{figures/aasjournal} 
\bibliography{bibliography} 

@ARTICLE{turner2026,
       author = {{Turner}, Andrew M. and {Yang}, Yao-Lun and {Gross}, Rachel and {Sakai}, Nami and {Kaiser}, Ralf I.},
        title = "{A Chemistry-first Centered Icy Chemical Inventory of Protostellar Sources with JWST}",
      journal = {\apj},
         year = 2026,
        month = mar,
       volume = {1000},
       number = {1},
          eid = {17},
        pages = {17},
          doi = {10.3847/1538-4357/ae3743},
archivePrefix = {arXiv},
       eprint = {2602.05383},
 primaryClass = {astro-ph.GA},
       adsurl = {https://scixplorer.org/abs/2026ApJ..1000...17T}
}

@ARTICLE{nazari2026,
       author = {{Nazari}, P. and {Brunken}, N. and {Chen}, Y. and {Slavicinska}, K. and {van Dishoeck}, E.~F. and {Rocha}, W.~R.~M. and {Boogert}, A.~C.~A. and {Navarro}, M.~G. and {Le Gouellec}, V.~J.~M. and {Francis}, L. and et al.},
        title = "{JOYS+: Analyses of OCN$^{-}$, N$_{2}$O, NO, and complex cyanides in ices: Thermal processing results in a modest increase of OCN$^{{\ensuremath{-}}}$ ice}",
      journal = {\aap},
         year = 2026,
        month = jul,
       volume = {711},
          eid = {A240},
        pages = {A240},
          doi = {10.1051/0004-6361/202557830},
archivePrefix = {arXiv},
       eprint = {2604.25915},
 primaryClass = {astro-ph.GA},
       adsurl = {https://ui.adsabs.harvard.edu/abs/2026A&A...711A.240N}
}

@ARTICLE{bretherton1999,
       author = {{Bretherton}, Christopher S. and {Widmann}, Martin and {Dymnikov}, Valentin P. and {Wallace}, John M. and {Blad{\'e}}, Ileana},
        title = "{The Effective Number of Spatial Degrees of Freedom of a Time-Varying Field.}",
      journal = {Journal of Climate},
         year = 1999,
        month = jul,
       volume = {12},
       number = {7},
        pages = {1990-2009},
          doi = {10.1175/1520-0442(1999)012<1990:TENOSD>2.0.CO;2},
       adsurl = {https://ui.adsabs.harvard.edu/abs/1999JCli...12.1990B}
}

@article{efron1979,
author = {B. Efron},
title = {{Bootstrap Methods: Another Look at the Jackknife}},
volume = {7},
journal = {The Annals of Statistics},
number = {1},
publisher = {Institute of Mathematical Statistics},
pages = {1 -- 26},
year = {1979},
doi = {10.1214/aos/1176344552},
URL = {https://doi.org/10.1214/aos/1176344552}
}

@INPROCEEDINGS{stoehr2008,
       author = {{Stoehr}, F. and {White}, R. and {Smith}, M. and {Kamp}, I. and {Thompson}, R. and {Durand}, D. and {Freudling}, W. and {Fraquelli}, D. and {Haase}, J. and {Hook}, R. and {Kimball}, T. and {K{\"u}mmel}, M. and {Levay}, K. and {Lombardi}, M. and {Micol}, A. and {Rogers}, T.},
        title = "{DER\_SNR: A Simple \& General Spectroscopic Signal-to-Noise Measurement Algorithm}",
    booktitle = {Astronomical Data Analysis Software and Systems XVII},
         year = 2008,
       editor = {{Argyle}, R.~W. and {Bunclark}, P.~S. and {Lewis}, J.~R.},
       series = {Astronomical Society of the Pacific Conference Series},
       volume = {394},
        month = aug,
        pages = {505},
       adsurl = {https://ui.adsabs.harvard.edu/abs/2008ASPC..394..505S}
}

@ARTICLE{tabone2023,
       author = {{Tabone}, B. and {Bettoni}, G. and {van Dishoeck}, E.~F. and {Arabhavi}, A.~M. and {Grant}, S. and {Gasman}, D. and {Henning}, Th. and {Kamp}, I. and {G{\"u}del}, M. and {Lagage}, P.~O. and {Ray}, T. and {Vandenbussche}, B. and {Abergel}, A. and {Absil}, O. and {Argyriou}, I. and {Barrado}, D. and {Boccaletti}, A. and {Bouwman}, J. and {Caratti o Garatti}, A. and {Geers}, V. and {Glauser}, A.~M. and {Justannont}, K. and {Lahuis}, F. and {Mueller}, M. and {Nehm{\'e}}, C. and {Olofsson}, G. and {Pantin}, E. and {Scheithauer}, S. and {Waelkens}, C. and {Waters}, L.~B.~F.~M. and {Black}, J.~H. and {Christiaens}, V. and {Guadarrama}, R. and {Morales-Calder{\'o}n}, M. and {Jang}, H. and {Kanwar}, J. and {Pawellek}, N. and {Perotti}, G. and {Perrin}, A. and {Rodgers-Lee}, D. and {Samland}, M. and {Schreiber}, J. and {Schwarz}, K. and {Colina}, L. and {{\"O}stlin}, G. and {Wright}, G.},
        title = "{A rich hydrocarbon chemistry and high C to O ratio in the inner disk around a very low-mass star}",
      journal = {Nature Astronomy},
         year = 2023,
        month = jul,
       volume = {7},
        pages = {805-814},
          doi = {10.1038/s41550-023-01965-3},
archivePrefix = {arXiv},
       eprint = {2304.05954},
 primaryClass = {astro-ph.EP},
       adsurl = {https://ui.adsabs.harvard.edu/abs/2023NatAs...7..805T}
}

@INPROCEEDINGS{miotello2019,
       author = {{Miotello}, Anna},
        title = "{The puzzle of protoplanetary disk masses}",
    booktitle = {ALMA2019: Science Results and Cross-Facility Synergies},
         year = 2019,
        month = dec,
          eid = {19},
        pages = {19},
          doi = {10.5281/zenodo.3585204},
       adsurl = {https://ui.adsabs.harvard.edu/abs/2019asrc.confE..19M}
}

@ARTICLE{bergin2016,
       author = {{Bergin}, Edwin A. and {Du}, Fujun and {Cleeves}, L. Ilsedore and {Blake}, G.~A. and {Schwarz}, K. and {Visser}, R. and {Zhang}, K.},
        title = "{Hydrocarbon Emission Rings in Protoplanetary Disks Induced by Dust Evolution}",
      journal = {\apj},
         year = 2016,
        month = nov,
       volume = {831},
       number = {1},
          eid = {101},
        pages = {101},
          doi = {10.3847/0004-637X/831/1/101},
archivePrefix = {arXiv},
       eprint = {1609.06337},
 primaryClass = {astro-ph.EP},
       adsurl = {https://ui.adsabs.harvard.edu/abs/2016ApJ...831..101B}
}

@ARTICLE{chen2026,
       author = {{Chen}, Yuan and {van Dishoeck}, Ewine F. and {Slavicinska}, Katerina and {Tychoniec}, {\L}ukasz and {van Gelder}, Martijn L. and {Francis}, Logan and {Boogert}, A.~C. Adwin and {Narang}, Mayank and {Schravendijk}, Charlotte A.~F. and {Beuther}, Henrik and {Caratti o Garatti}, Alessio and {Eenhorst}, Eyze K.~H. and {Gieser}, Caroline and {Henning}, Thomas and {G{\"u}del}, Manuel and {Le Gouellec}, Valentin J.~M. and {McClure}, Melissa K. and {Nazari}, Pooneh and {Reyes}, Simon D. and {Tolman}, Mees and {Yang}, Yao-Lun},
        title = "{Probing the Ubiquity of Complex Ices in Protostars with JWST: The First Systematic Quantification of Weak Ice Bands between 6.8 and 7.9 {\ensuremath{\mu}}m}",
      journal = {\apjl},
         year = 2026,
        month = jul,
       volume = {1005},
       number = {1},
          eid = {L30},
        pages = {L30},
          doi = {10.3847/2041-8213/ae7a70},
archivePrefix = {arXiv},
       eprint = {2606.25500},
 primaryClass = {astro-ph.GA},
       adsurl = {https://ui.adsabs.harvard.edu/abs/2026ApJ..1005L..30C}
}

@ARTICLE{crapsi2008,
       author = {{Crapsi}, A. and {van Dishoeck}, E.~F. and {Hogerheijde}, M.~R. and {Pontoppidan}, K.~M. and {Dullemond}, C.~P.},
        title = "{Characterizing the nature of embedded young stellar objects through silicate, ice and millimeter observations}",
      journal = {\aap},
         year = 2008,
        month = jul,
       volume = {486},
       number = {1},
        pages = {245-254},
          doi = {10.1051/0004-6361:20078589},
archivePrefix = {arXiv},
       eprint = {0801.4139},
 primaryClass = {astro-ph},
       adsurl = {https://ui.adsabs.harvard.edu/abs/2008A&A...486..245C}
}

@ARTICLE{petrashkevich2026,
       author = {{Petrashkevich}, Igor and {Pavlyuchenkov}, Yaroslav and {Punanova}, Anna and {Ozhiganov}, Maksim and {Nakibov}, Ruslan and {Karteyeva}, Varvara and {Salii}, Svetlana and {Sobolev}, Andrej and {Medvedev}, Mikhail and {Vasyunin}, Anton},
        title = "{Mapping Interstellar Ice Inventory toward Class 0 Protostars in Star-forming Region Orion A with JWST Data}",
      journal = {\apj},
         year = 2026,
        month = jul,
       volume = {1006},
       number = {1},
          eid = {46},
        pages = {46},
          doi = {10.3847/1538-4357/ae7b20},
archivePrefix = {arXiv},
       eprint = {2606.09776},
 primaryClass = {astro-ph.GA},
       adsurl = {https://ui.adsabs.harvard.edu/abs/2026ApJ..1006...46P}
}

@ARTICLE{jimenezserra2025,
       author = {{Jim{\'e}nez-Serra}, Izaskun and {Meg{\'\i}as}, Andr{\'e}s and {Salaris}, Joseph and {Cuppen}, Herma and {Taillard}, Ang{\`e}le and {Jin}, Miwha and {Wakelam}, Valentine and {Vasyunin}, Anton I. and {Caselli}, Paola and {Pendleton}, Yvonne J. and {Dartois}, Emmanuel and {Noble}, Jennifer A. and {Viti}, Serena and {Borshcheva}, Katerina and {Garrod}, Robin T. and {Lamberts}, Thanja and {Fraser}, Helen and {Melnick}, Gary and {McClure}, Melissa and {Rocha}, Will and {Drozdovskaya}, Maria N. and {Lis}, Dariusz C.},
        title = "{Modelling methanol and hydride formation in the JWST Ice Age era}",
      journal = {\aap},
         year = 2025,
        month = mar,
       volume = {695},
          eid = {A247},
        pages = {A247},
          doi = {10.1051/0004-6361/202452389},
archivePrefix = {arXiv},
       eprint = {2502.10123},
 primaryClass = {astro-ph.GA},
       adsurl = {https://ui.adsabs.harvard.edu/abs/2025A&A...695A.247J}
}

@ARTICLE{gieser2026,
       author = {{Gieser}, C. and {Rocha}, W.~R.~M. and {Chen}, Y. and {Slavicinska}, K. and {van Dishoeck}, E.~F. and {Nazari}, P. and {Brunken}, N.~G.~C. and {Francis}, L. and {Beuther}, H. and {Reyes-Reyes}, S. and {Caratti o Garatti}, A. and {Klaassen}, P.~D. and {Vorster}, J.~M. and {Navarro}, M.~G.},
        title = "{JOYS: Linking the molecular ice and gas phase composition toward the high-mass hot core IRAS 18089─1732}",
      journal = {\aap},
         year = 2026,
        month = may,
       volume = {709},
          eid = {A235},
        pages = {A235},
          doi = {10.1051/0004-6361/202558615},
archivePrefix = {arXiv},
       eprint = {2603.22007},
 primaryClass = {astro-ph.GA},
       adsurl = {https://ui.adsabs.harvard.edu/abs/2026A&A...709A.235G}
}

@ARTICLE{thompson2026,
       author = {{Thompson}, Will E. and {Bergner}, Jennifer B. and {Evans}, II, Neal J. and {Yang}, Yao-Lun and {Kreft}, Vincent and {Anderson}, Lenore and {Pontoppidan}, Klaus M. and {Cleeves}, L. Ilsedore and {van Dishoeck}, Ewine F. and {Gross}, Rachel E. and {Lee}, Jeong-Eun and {McClure}, Melissa K. and {Sakai}, Nami and {Slavicinska}, Katerina},
        title = "{CORINOS. V. Radiative Transfer Effects in Protostellar Ice Observations}",
      journal = {\apj},
         year = 2026,
        month = jun,
       volume = {1004},
       number = {1},
          eid = {44},
        pages = {44},
          doi = {10.3847/1538-4357/ae66e7},
archivePrefix = {arXiv},
       eprint = {2604.27133},
 primaryClass = {astro-ph.SR},
       adsurl = {https://ui.adsabs.harvard.edu/abs/2026ApJ..1004...44T}
}

@ARTICLE{kim2012,
       author = {{Kim}, Hyo Jeong and {Evans}, II, Neal J. and {Dunham}, Michael M. and {Lee}, Jeong-Eun and {Pontoppidan}, Klaus M.},
        title = "{CO$_{2}$ Ice Toward Low-luminosity Embedded Protostars: Evidence for Episodic Mass Accretion via Chemical History}",
      journal = {\apj},
         year = 2012,
        month = oct,
       volume = {758},
       number = {1},
          eid = {38},
        pages = {38},
          doi = {10.1088/0004-637X/758/1/38},
archivePrefix = {arXiv},
       eprint = {1208.5797},
 primaryClass = {astro-ph.SR},
       adsurl = {https://ui.adsabs.harvard.edu/abs/2012ApJ...758...38K}
}

@ARTICLE{jensen2019,
       author = {{Jensen}, S.~S. and {J{\o}rgensen}, J.~K. and {Kristensen}, L.~E. and {Furuya}, K. and {Coutens}, A. and {van Dishoeck}, E.~F. and {Harsono}, D. and {Persson}, M.~V.},
        title = "{ALMA observations of water deuteration: a physical diagnostic of the formation of protostars}",
      journal = {\aap},
         year = 2019,
        month = nov,
       volume = {631},
          eid = {A25},
        pages = {A25},
          doi = {10.1051/0004-6361/201936012},
archivePrefix = {arXiv},
       eprint = {1909.10533},
 primaryClass = {astro-ph.SR},
       adsurl = {https://ui.adsabs.harvard.edu/abs/2019A&A...631A..25J}
}

@ARTICLE{brunken2025,
       author = {{Brunken}, N.~G.~C. and {Boogert}, A.~C.~A. and {van Dishoeck}, E.~F. and {Evans}, N.~J. and {Poteet}, C.~A. and {Slavicinska}, K. and {Tychoniec}, L. and {Nazari}, P. and {Looney}, L.~W. and {Tyagi}, H. and {Narang}, M. and {Klaassen}, P. and {Yang}, Y. and {Kavanagh}, P.~J. and {Megeath}, S.~T. and {Ressler}, M.~E.},
        title = "{JWST observations of segregated (12) CO\_2 and (13) CO\_2 ices in protostellar envelopes}",
      journal = {ACS Earth and Space Chemistry},
         year = 2025,
        month = jul,
       volume = {9},
       number = {8},
        pages = {1992-2003},
          doi = {10.1021/acsearthspacechem.5c00037},
archivePrefix = {arXiv},
       eprint = {2505.14769},
 primaryClass = {astro-ph.SR},
       adsurl = {https://ui.adsabs.harvard.edu/abs/2025ESC.....9.1992B}
}

@ARTICLE{raunier2004,
       author = {{Raunier}, S{\'e}bastien and {Chiavassa}, Thierry and {Marinelli}, Francis and {Aycard}, Jean-Pierre},
        title = "{Experimental and theoretical study on the spontaneous formation of OCN $^{-}$ ion: reactivity between HNCO and NH $_{3}$/H $_{2}$O environment at low temperature}",
      journal = {Chemical Physics},
         year = 2004,
        month = jul,
       volume = {302},
       number = {1},
        pages = {259-264},
          doi = {10.1016/j.chemphys.2004.04.013},
       adsurl = {https://ui.adsabs.harvard.edu/abs/2004CP....302..259R}
}

@ARTICLE{ruaud16,
       author = {{Ruaud}, Maxime and {Wakelam}, Valentine and {Hersant}, Franck},
        title = "{Gas and grain chemical composition in cold cores as predicted by the Nautilus three-phase model}",
      journal = {\mnras},
         year = 2016,
        month = jul,
       volume = {459},
       number = {4},
        pages = {3756-3767},
          doi = {10.1093/mnras/stw887},
archivePrefix = {arXiv},
       eprint = {1604.05216},
 primaryClass = {astro-ph.GA},
       adsurl = {https://ui.adsabs.harvard.edu/abs/2016MNRAS.459.3756R}
}

@ARTICLE{HH93,
       author = {{Hasegawa}, T.~I. and {Herbst}, E.},
        title = "{Three-Phase Chemical Models of Dense Interstellar Clouds - Gas Dust Particle Mantles and Dust Particle Surfaces}",
      journal = {\mnras},
         year = 1993,
        month = aug,
       volume = {263},
        pages = {589},
          doi = {10.1093/mnras/263.3.589},
       adsurl = {https://ui.adsabs.harvard.edu/abs/1993MNRAS.263..589H}
}

@ARTICLE{brunken2024b,
       author = {{Brunken}, N.~G.~C. and {van Dishoeck}, E.~F. and {Slavicinska}, K. and {le Gouellec}, V.~J.~M. and {Rocha}, W.~R.~M. and {Francis}, L. and {Tychoniec}, L. and {van Gelder}, M.~L. and {Navarro}, M.~G. and {Boogert}, A.~C.~A. and {Kavanagh}, P.~J. and {Nazari}, P. and {Greene}, T. and {Ressler}, M.~E. and {Majumdar}, L.},
        title = "{JOYS+ study of solid-state $^{12}$C/$^{13}$C isotope ratios in protostellar envelopes: Observations of CO and CO$_{2}$ ice with the James Webb Space Telescope}",
      journal = {\aap},
         year = 2024,
        month = dec,
       volume = {692},
          eid = {A163},
        pages = {A163},
          doi = {10.1051/0004-6361/202451794},
archivePrefix = {arXiv},
       eprint = {2409.17237},
 primaryClass = {astro-ph.SR},
       adsurl = {https://ui.adsabs.harvard.edu/abs/2024A&A...692A.163B}
}

@ARTICLE{taban2003,
       author = {{Taban}, I.~M. and {Schutte}, W.~A. and {Pontoppidan}, K.~M. and {van Dishoeck}, E.~F.},
        title = "{Stringent upper limits to the solid NH$_{3}$ abundance towards W 33A from near-IR spectroscopy with the Very Large Telescope}",
      journal = {\aap},
         year = 2003,
        month = feb,
       volume = {399},
        pages = {169-175},
          doi = {10.1051/0004-6361:20021798},
       adsurl = {https://ui.adsabs.harvard.edu/abs/2003A&A...399..169T}
}

@ARTICLE{laura2022,
       author = {{Tenelanda-Osorio}, Laura I. and {Bouquet}, Alexis and {Javelle}, Thomas and {Mousis}, Olivier and {Duvernay}, Fabrice and {Danger}, Gr{\'e}goire},
        title = "{Effect of the UV dose on the formation of complex organic molecules in astrophysical ices: irradiation of methanol ices at 20 K and 80 K}",
      journal = {\mnras},
         year = 2022,
        month = oct,
       volume = {515},
       number = {4},
        pages = {5009-5017},
          doi = {10.1093/mnras/stac1932},
       adsurl = {https://ui.adsabs.harvard.edu/abs/2022MNRAS.515.5009T}
}

@ARTICLE{burke2015,
       author = {{Burke}, Daren J. and {Brown}, Wendy A.},
        title = "{The effects of methanol on the trapping of volatile ice components}",
      journal = {\mnras},
         year = 2015,
        month = apr,
       volume = {448},
       number = {2},
        pages = {1807-1815},
          doi = {10.1093/mnras/stv109},
       adsurl = {https://ui.adsabs.harvard.edu/abs/2015MNRAS.448.1807B}
}

@ARTICLE{martindomenech2018,
       author = {{Mart{\'\i}n-Dom{\'e}nech}, R. and {Cruz-D{\'\i}az}, G.~A. and {Mu{\~n}oz Caro}, G.~M.},
        title = "{UV photoprocessing of NH$_{3}$ ice: photon-induced desorption mechanisms}",
      journal = {\mnras},
         year = 2018,
        month = jan,
       volume = {473},
       number = {2},
        pages = {2575-2582},
          doi = {10.1093/mnras/stx2510},
archivePrefix = {arXiv},
       eprint = {1710.06467},
 primaryClass = {astro-ph.GA},
       adsurl = {https://ui.adsabs.harvard.edu/abs/2018MNRAS.473.2575M}
}

@INPROCEEDINGS{andre2000,
       author = {{Andre}, P. and {Ward-Thompson}, D. and {Barsony}, M.},
        title = "{From Prestellar Cores to Protostars: the Initial Conditions of Star Formation}",
    booktitle = {Protostars and Planets IV},
         year = 2000,
       editor = {{Mannings}, V. and {Boss}, A.~P. and {Russell}, S.~S.},
        month = may,
        pages = {59},
          doi = {10.48550/arXiv.astro-ph/9903284},
archivePrefix = {arXiv},
       eprint = {astro-ph/9903284},
 primaryClass = {astro-ph},
       adsurl = {https://ui.adsabs.harvard.edu/abs/2000prpl.conf...59A}
}

@ARTICLE{vanthoff2023,
       author = {{van't Hoff}, Merel L.~R. and {Tobin}, John J. and {Li}, Zhi-Yun and {Ohashi}, Nagayoshi and {J{\o}rgensen}, Jes K. and {Lin}, Zhe-Yu Daniel and {Aikawa}, Yuri and {Aso}, Yusuke and {de Gregorio-Monsalvo}, Itziar and {Gavino}, Sacha and {Han}, Ilseung and {Koch}, Patrick M. and {Kwon}, Woojin and {Lee}, Chang Won and {Lee}, Jeong-Eun and {Looney}, Leslie W. and {Narayanan}, Suchitra and {Plunkett}, Adele and {Sai}, Jinshi (Insa Choi) and {Santamar{\'\i}a-Miranda}, Alejandro and {Sharma}, Rajeeb and {Sheehan}, Patrick D. and {Takakuwa}, Shigehisa and {Thieme}, Travis J. and {Williams}, Jonathan P. and {Lai}, Shih-Ping and {Phuong}, Nguyen Thi and {Yen}, Hsi-Wei},
        title = "{Early Planet Formation in Embedded Disks (eDisk). III. A First High-resolution View of Submillimeter Continuum and Molecular Line Emission toward the Class 0 Protostar L1527 IRS}",
      journal = {\apj},
         year = 2023,
        month = jul,
       volume = {951},
       number = {1},
          eid = {10},
        pages = {10},
          doi = {10.3847/1538-4357/accf87},
archivePrefix = {arXiv},
       eprint = {2306.15407},
 primaryClass = {astro-ph.EP},
       adsurl = {https://ui.adsabs.harvard.edu/abs/2023ApJ...951...10V}
}

@INCOLLECTION{bergin2024,
       author = {{Bergin}, Edwin and {Alexander}, Conel and {Drozdovskaya}, Maria and {Gounelle}, Matthieu and {Pfalzner}, Susanne},
        title = "{Interstellar Heritage and the Birth Environment of the Solar System}",
    booktitle = {Comets III},
         year = 2024,
       editor = {{Meech}, Karen. J. and {Combi}, Michael. R. and {Bockel{\'e}e-Morvan}, Dominique and {Raymond}, Sean. N. and {Zolensky}, Michael. E.},
        pages = {3-32},
          doi = {10.2458/azu_uapress_9780816553631-ch001},
       adsurl = {https://ui.adsabs.harvard.edu/abs/2024come.book....3B}
}

@ARTICLE{slavicinska2024,
       author = {{Slavicinska}, Katerina and {van Dishoeck}, Ewine F. and {Tychoniec}, {\L}ukasz and {Nazari}, Pooneh and {Rubinstein}, Adam E. and {Gutermuth}, Robert and {Tyagi}, Himanshu and {Chen}, Yuan and {Brunken}, Nashanty G.~C. and {Rocha}, Will R.~M. and {Manoj}, P. and {Narang}, Mayank and {Megeath}, S. Thomas and {Yang}, Yao-Lun and {Looney}, Leslie W. and {Tobin}, John J. and {Beuther}, Henrik and {Bourke}, Tyler L. and {Linnartz}, Harold and {Federman}, Samuel and {Watson}, Dan M. and {Linz}, Hendrik},
        title = "{JWST detections of amorphous and crystalline HDO ice toward massive protostars}",
      journal = {\aap},
         year = 2024,
        month = aug,
       volume = {688},
          eid = {A29},
        pages = {A29},
          doi = {10.1051/0004-6361/202449785},
archivePrefix = {arXiv},
       eprint = {2404.15399},
 primaryClass = {astro-ph.SR},
       adsurl = {https://ui.adsabs.harvard.edu/abs/2024A&A...688A..29S}
}

@ARTICLE{nazari2024,
       author = {{Nazari}, P. and {Rocha}, W.~R.~M. and {Rubinstein}, A.~E. and {Slavicinska}, K. and {Rachid}, M.~G. and {van Dishoeck}, E.~F. and {Megeath}, S.~T. and {Gutermuth}, R. and {Tyagi}, H. and {Brunken}, N. and {Narang}, M. and {Manoj}, P. and {Watson}, D.~M. and {Evans}, N.~J. and {Federman}, S. and {Muzerolle Page}, J. and {Anglada}, G. and {Beuther}, H. and {Klaassen}, P. and {Looney}, L.~W. and {Osorio}, M. and {Stanke}, T. and {Yang}, Y.-L.},
        title = "{Hunting for complex cyanides in protostellar ices with the JWST. A tentative detection of CH$_{3}$CN and C$_{2}$H$_{5}$CN}",
      journal = {\aap},
         year = 2024,
        month = jun,
       volume = {686},
          eid = {A71},
        pages = {A71},
          doi = {10.1051/0004-6361/202348695},
archivePrefix = {arXiv},
       eprint = {2401.07901},
 primaryClass = {astro-ph.GA},
       adsurl = {https://ui.adsabs.harvard.edu/abs/2024A&A...686A..71N}
}

@ARTICLE{kim2026,
       author = {{Kim}, Jaeyeong and {Lee}, Jeong-Eun and {Kim}, Chul-Hwan and {Lee}, Seokho and {Baek}, Giseon and {Lee}, Seonjae and {Yang}, Yao-Lun and {Aikawa}, Yuri and {Herczeg}, Gregory J. and {Johnstone}, Doug and {Green}, Joel D. and {Jeong}, Woong-Seob},
        title = "{EPISODE. IV. Ice Inventory in the Envelope of EC 53}",
      journal = {\apj},
         year = 2026,
        month = may,
       volume = {1002},
       number = {2},
          eid = {202},
        pages = {202},
          doi = {10.3847/1538-4357/ae5d32},
archivePrefix = {arXiv},
       eprint = {2604.08769},
 primaryClass = {astro-ph.SR},
       adsurl = {https://ui.adsabs.harvard.edu/abs/2026ApJ..1002..202K}
}

@article{robinson2012,
  title={The water-ice librational band: radiative transfer model for AFGL 961},
  author={Robinson, G and Smith, RG and Maldoni, MM},
  journal={Monthly Notices of the Royal Astronomical Society},
  volume={424},
  number={2},
  pages={1530--1542},
  year={2012},
  publisher={Blackwell Science Ltd Oxford, UK}
}

@article{smith2011,
  title={The librational band of water ice in AFGL 961: revisited},
  author={Smith, RG and Wright, CM},
  journal={Monthly Notices of the Royal Astronomical Society},
  volume={414},
  number={4},
  pages={3764--3768},
  year={2011},
  publisher={The Royal Astronomical Society}
}

@ARTICLE{tychoniec2024,
       author = {{Tychoniec}, {\L}ukasz and {van Gelder}, Martijn L. and {van Dishoeck}, Ewine F. and {Francis}, Logan and {Rocha}, Will R.~M. and {Caratti o Garatti}, Alessio and {Beuther}, Henrik and {Gieser}, Caroline and {Justtanont}, Kay and {Linnartz}, Harold and {Le Gouellec}, Valentin J.~M. and {Perotti}, Giulia and {Devaraj}, Rangaswamy and {Tabone}, Beno{\^\i}t and {Ray}, Thomas P. and {Brunken}, Nashanty G.~C. and {Chen}, Yuan and {Kavanagh}, Patrick J. and {Klaassen}, Pamela and {Slavicinska}, Katerina and {G{\"u}del}, Manuel and {{\"O}stlin}, Goran},
        title = "{JWST Observations of Young protoStars (JOYS). Linked accretion and ejection in a Class I protobinary system}",
      journal = {\aap},
         year = 2024,
        month = jul,
       volume = {687},
          eid = {A36},
        pages = {A36},
          doi = {10.1051/0004-6361/202348889},
archivePrefix = {arXiv},
       eprint = {2402.04343},
 primaryClass = {astro-ph.SR},
       adsurl = {https://ui.adsabs.harvard.edu/abs/2024A&A...687A..36T}
}

@ARTICLE{tyagi2025,
       author = {{Tyagi}, Himanshu and {Manoj}, P. and {Narang}, Mayank and {Megeath}, S. Thomas and {Rocha}, Will R.~M. and {Brunken}, Nashanty and {Rubinstein}, Adam E. and {Gutermuth}, Robert and {Evans}, Neal J. and {Van Dishoeck}, Ewine F. and {Federman}, Samuel and {Watson}, Dan M. and {Neufeld}, David A. and {Anglada}, Guillem and {Beuther}, Henrik and {Caratti o Garatti}, Alessio and {Looney}, Leslie W. and {Nazari}, Pooneh and {Osorio}, Mayra and {Stanke}, Thomas and {Yang}, Yao-Lun and {Bourke}, Tyler L. and {Fischer}, William J. and {Furlan}, Elise and {Green}, Joel and {Habel}, Nolan and {Klaassen}, Pamela and {Karnath}, Nicole and {Linz}, Hendrik and {Muzerolle}, James and {Tobin}, John J. and {Atnagulov}, Prabhani and {Rahatgaonkar}, Rohan and {Sheehan}, Patrick and {Slavicinska}, Katerina and {Stutz}, Amelia M. and {Tychoniec}, Lukasz and {Wolk}, Scott and {Zakri}, Wafa},
        title = "{JWST-IPA: Chemical Inventory and Spatial Mapping of Ices in the Protostar HOPS 370{\textemdash}Evidence for an Opacity Hole and Thermal Processing of Ices}",
      journal = {\apj},
         year = 2025,
        month = apr,
       volume = {983},
       number = {2},
          eid = {110},
        pages = {110},
          doi = {10.3847/1538-4357/adb71f},
archivePrefix = {arXiv},
       eprint = {2410.06697},
 primaryClass = {astro-ph.SR},
       adsurl = {https://ui.adsabs.harvard.edu/abs/2025ApJ...983..110T}
}

@ARTICLE{jorgensen2005,
       author = {{J{\o}rgensen}, Jes K. and {Bourke}, Tyler L. and {Myers}, Philip C. and {Sch{\"o}ier}, Fredrik L. and {van Dishoeck}, Ewine F. and {Wilner}, David J.},
        title = "{Probing the Inner 200 AU of Low-Mass Protostars with the Submillimeter Array: Dust and Organic Molecules in NGC 1333 IRAS 2A}",
      journal = {\apj},
         year = 2005,
        month = oct,
       volume = {632},
       number = {2},
        pages = {973-981},
          doi = {10.1086/433181},
archivePrefix = {arXiv},
       eprint = {astro-ph/0506671},
 primaryClass = {astro-ph},
       adsurl = {https://ui.adsabs.harvard.edu/abs/2005ApJ...632..973J}
}

@ARTICLE{zinnecker1992,
       author = {{Zinnecker}, Hans and {Bastien}, Pierre and {Arcoragi}, Jean-Pierre and {Yorke}, Harold W.},
        title = "{Submillimeter dust continuum observations of three low luminosity protostellar IRAS sources.}",
      journal = {\aap},
         year = 1992,
        month = nov,
       volume = {265},
        pages = {726-732},
       adsurl = {https://ui.adsabs.harvard.edu/abs/1992A&A...265..726Z}
}

@article{sheehan2022b,
	title={The VLA/ALMA nascent disk and multiplicity (VANDAM) survey of orion protostars. VI. Insights from radiative transfer modeling},
	author={Sheehan, Patrick D and Tobin, John J and Looney, Leslie W and Megeath, S Thomas},
	journal={The Astrophysical Journal},
	volume={929},
	number={1},
	pages={76},
	year={2022},
	publisher={IOP Publishing}
}

@article{chen1995,
	title={Bolometric temperature and young stars in the Taurus and Ophiuchus complexes},
	author={Chen, H and Myers, PC and Ladd, EF and Wood, DOS},
	journal={The Astrophysical Journal, Part 1 (ISSN 0004-637X), vol. 445, no. 1, p. 377-392},
	volume={445},
	pages={377--392},
	year={1995}
}

@article{andre1993,
	title={Submillimeter continuum observations of Rho Ophiuchi A-The candidate protostar VLA 1623 and prestellar clumps},
	author={Andre, Philippe and Ward-Thompson, Derek and Barsony, Mary},
	journal={Astrophysical Journal, Part 1 (ISSN 0004-637X), vol. 406, no. 1, p. 122-141.},
	volume={406},
	pages={122--141},
	year={1993}
}

@INPROCEEDINGS{lada1987,
	author = {{Lada}, Charles J.},
	title = "{Star formation: from OB associations to protostars.}",
	booktitle = {Star Forming Regions},
	year = 1987,
	editor = {{Peimbert}, Manuel and {Jugaku}, Jun},
	series = {IAU Symposium},
	volume = {115},
	month = jan,
	pages = {1},
	adsurl = {https://ui.adsabs.harvard.edu/abs/1987IAUS..115....1L}
}

@ARTICLE{tobin2024,
	author = {{Tobin}, John J. and {Sheehan}, Patrick D.},
	title = "{An Observational View of Structure in Protostellar Systems}",
	journal = {\araa},
	year = 2024,
	month = sep,
	volume = {62},
	number = {1},
	pages = {203-241},
	doi = {10.1146/annurev-astro-052920-103752},
	archivePrefix = {arXiv},
	eprint = {2403.15550},
	primaryClass = {astro-ph.SR},
	adsurl = {https://ui.adsabs.harvard.edu/abs/2024ARA&A..62..203T}
}

@ARTICLE{ehrenfreund1997,
       author = {{Ehrenfreund}, P. and {Boogert}, A.~C.~A. and {Gerakines}, P.~A. and {Tielens}, A.~G.~G.~M. and {van Dishoeck}, E.~F.},
        title = "{Infrared spectroscopy of interstellar apolar ice analogs}",
      journal = {\aap},
         year = 1997,
        month = dec,
       volume = {328},
        pages = {649-669},
       adsurl = {https://ui.adsabs.harvard.edu/abs/1997A&A...328..649E}
}

@ARTICLE{slavicinska2025,
       author = {{Slavicinska}, K. and {Boogert}, A.~C.~A. and {Tychoniec}, {\L}. and {van Dishoeck}, E.~F. and {van Gelder}, M.~L. and {Navarro}, M.~G. and {Santos}, J.~C. and {Klaassen}, P.~D. and {Kavanagh}, P.~J. and {Chuang}, K. -J.},
        title = "{Ammonium hydrosulfide (NH$_{4}$SH) as a potentially significant sulfur sink in interstellar ices}",
      journal = {\aap},
         year = 2025,
        month = jan,
       volume = {693},
          eid = {A146},
        pages = {A146},
          doi = {10.1051/0004-6361/202451383},
archivePrefix = {arXiv},
       eprint = {2410.02860},
 primaryClass = {astro-ph.GA},
       adsurl = {https://ui.adsabs.harvard.edu/abs/2025A&A...693A.146S}
}

@ARTICLE{fuchs2009,
       author = {{Fuchs}, G.~W. and {Cuppen}, H.~M. and {Ioppolo}, S. and {Romanzin}, C. and {Bisschop}, S.~E. and {Andersson}, S. and {van Dishoeck}, E.~F. and {Linnartz}, H.},
        title = "{Hydrogenation reactions in interstellar CO ice analogues. A combined experimental/theoretical approach}",
      journal = {\aap},
         year = 2009,
        month = oct,
       volume = {505},
       number = {2},
        pages = {629-639},
          doi = {10.1051/0004-6361/200810784},
       adsurl = {https://ui.adsabs.harvard.edu/abs/2009A&A...505..629F}
}

@ARTICLE{watanabe2002,
       author = {{Watanabe}, Naoki and {Kouchi}, Akira},
        title = "{Efficient Formation of Formaldehyde and Methanol by the Addition of Hydrogen Atoms to CO in H$_{2}$O-CO Ice at 10 K}",
      journal = {\apjl},
         year = 2002,
        month = jun,
       volume = {571},
       number = {2},
        pages = {L173-L176},
          doi = {10.1086/341412},
       adsurl = {https://ui.adsabs.harvard.edu/abs/2002ApJ...571L.173W}
}

@ARTICLE{boogert2000,
       author = {{Boogert}, A.~C.~A. and {Tielens}, A.~G.~G.~M. and {Ceccarelli}, C. and {Boonman}, A.~M.~S. and {van Dishoeck}, E.~F. and {Keane}, J.~V. and {Whittet}, D.~C.~B. and {de Graauw}, Th.},
        title = "{Infrared observations of hot gas and cold ice toward the low mass protostar Elias 29}",
      journal = {\aap},
         year = 2000,
        month = aug,
       volume = {360},
        pages = {683-698},
archivePrefix = {arXiv},
       eprint = {astro-ph/0005030},
 primaryClass = {astro-ph},
       adsurl = {https://ui.adsabs.harvard.edu/abs/2000A&A...360..683B}
}

@ARTICLE{boogert2002,
  author = {{Boogert}, A.~C.~A. and {Hogerheijde}, M.~R. and {Ceccarelli}, C. and 
 {Tielens}, A.~G.~G.~M. and {van Dishoeck}, E.~F. and {Blake}, G.~A. and 
 {Latter}, W.~B. and {Motte}, F.},
   title = "{The Environment and Nature of the Class I Protostar Elias 29: Molecular Gas Observations and the Location of Ices}",
 journal = {\apj},
  eprint = {astro-ph/0201317},
    year = 2002,
   month = may,
  volume = 570,
   pages = {708-723},
     doi = {10.1086/339627},
  adsurl = {http://adsabs.harvard.edu/abs/2002ApJ...570..708B}
}

@ARTICLE{yang2022,
       author = {{Yang}, Yao-Lun and {Green}, Joel D. and {Pontoppidan}, Klaus M. and {Bergner}, Jennifer B. and {Cleeves}, L. Ilsedore and {Evans}, Neal J., II and {Garrod}, Robin T. and {Jin}, Mihwa and {Kim}, Chul Hwan and {Kim}, Jaeyeong and {Lee}, Jeong-Eun and {Sakai}, Nami and {Shingledecker}, Christopher N. and {Shope}, Brielle and {Tobin}, John J. and {van Dishoeck}, Ewine F.},
        title = "{CORINOS. I. JWST/MIRI Spectroscopy and Imaging of a Class 0 Protostar IRAS 15398-3359}",
      journal = {\apjl},
         year = 2022,
        month = dec,
       volume = {941},
       number = {1},
          eid = {L13},
        pages = {L13},
          doi = {10.3847/2041-8213/aca289},
archivePrefix = {arXiv},
       eprint = {2208.10673},
 primaryClass = {astro-ph.SR},
       adsurl = {https://ui.adsabs.harvard.edu/abs/2022ApJ...941L..13Y}
}

@ARTICLE{hudgins1993,
       author = {{Hudgins}, D.~M. and {Sandford}, S.~A. and {Allamandola}, L.~J. and {Tielens}, A.~G.~G.~M.},
        title = "{Mid- and Far-Infrared Spectroscopy of Ices: Optical Constants and Integrated Absorbances}",
      journal = {\apjs},
         year = 1993,
        month = jun,
       volume = {86},
        pages = {713},
          doi = {10.1086/191796},
       adsurl = {https://ui.adsabs.harvard.edu/abs/1993ApJS...86..713H}
}

@article{gerakines1996ultraviolet,
  title={Ultraviolet processing of interstellar ice analogs. I. Pure ices.},
  author={Gerakines, PA and Schutte, WA and Ehrenfreund, P},
  journal={Astronomy and Astrophysics, v. 312, p. 289-305},
  volume={312},
  pages={289--305},
  year={1996}
}

@ARTICLE{rocha2020,
       author = {{Rocha}, W.~R.~M. and {Pilling}, S. and {Domaracka}, A. and {Rothard}, H. and {Boduch}, P.},
        title = "{Infrared complex refractive index of N-containing astrophysical ices free of water processed by cosmic-ray simulated in laboratory}",
      journal = {Spectrochimica Acta Part A: Molecular Spectroscopy},
         year = 2020,
        month = mar,
       volume = {228},
          eid = {117826},
        pages = {117826},
          doi = {10.1016/j.saa.2019.117826},
       adsurl = {https://ui.adsabs.harvard.edu/abs/2020AcSpA.22817826R}
}

@ARTICLE{galvez2010,
       author = {{G{\'a}lvez}, Oscar and {Mat{\'e}}, Bel{\'e}n and {Herrero}, Victor J. and {Escribano}, Rafael},
        title = "{Ammonium and Formate Ions in Interstellar Ice Analogs}",
      journal = {\apj},
         year = 2010,
        month = nov,
       volume = {724},
       number = {1},
        pages = {539-545},
          doi = {10.1088/0004-637X/724/1/539},
       adsurl = {https://ui.adsabs.harvard.edu/abs/2010ApJ...724..539G}
}

@ARTICLE{pontoppidan2008,
       author = {{Pontoppidan}, Klaus M. and {Boogert}, A.~C.~A. and {Fraser}, Helen J. and {van Dishoeck}, Ewine F. and {Blake}, Geoffrey A. and {Lahuis}, Fred and {{\"O}berg}, Karin I. and {Evans}, Neal J., II and {Salyk}, Colette},
        title = "{The c2d Spitzer Spectroscopic Survey of Ices around Low-Mass Young Stellar Objects. II. CO$_{2}$}",
      journal = {\apj},
         year = 2008,
        month = may,
       volume = {678},
       number = {2},
        pages = {1005-1031},
          doi = {10.1086/533431},
archivePrefix = {arXiv},
       eprint = {0711.4616},
 primaryClass = {astro-ph},
       adsurl = {https://ui.adsabs.harvard.edu/abs/2008ApJ...678.1005P}
}

@ARTICLE{oberg2011,
       author = {{{\"O}berg}, Karin I. and {Boogert}, A.~C. Adwin and {Pontoppidan}, Klaus M. and {van den Broek}, Saskia and {van Dishoeck}, Ewine F. and {Bottinelli}, Sandrine and {Blake}, Geoffrey A. and {Evans}, Neal J., II},
        title = "{The Spitzer Ice Legacy: Ice Evolution from Cores to Protostars}",
      journal = {\apj},
         year = 2011,
        month = oct,
       volume = {740},
       number = {2},
          eid = {109},
        pages = {109},
          doi = {10.1088/0004-637X/740/2/109},
archivePrefix = {arXiv},
       eprint = {1107.5825},
 primaryClass = {astro-ph.GA},
       adsurl = {https://ui.adsabs.harvard.edu/abs/2011ApJ...740..109O}
}

@ARTICLE{oberg2008,
       author = {{{\"O}berg}, Karin I. and {Boogert}, A.~C. Adwin and {Pontoppidan}, Klaus M. and {Blake}, Geoffrey A. and {Evans}, Neal J. and {Lahuis}, Fred and {van Dishoeck}, Ewine F.},
        title = "{The c2d Spitzer Spectroscopic Survey of Ices around Low-Mass Young Stellar Objects. III. CH$_{4}$}",
      journal = {\apj},
         year = 2008,
        month = may,
       volume = {678},
       number = {2},
        pages = {1032-1041},
          doi = {10.1086/533432},
archivePrefix = {arXiv},
       eprint = {0801.1223},
 primaryClass = {astro-ph},
       adsurl = {https://ui.adsabs.harvard.edu/abs/2008ApJ...678.1032O}
}

@ARTICLE{rachid2021,
       author = {{Rachid}, M.~G. and {Brunken}, N. and {de Boe}, D. and {Fedoseev}, G. and {Boogert}, A.~C.~A. and {Linnartz}, H.},
        title = "{Infrared spectra of complex organic molecules in astronomically relevant ice mixtures. IV. Methylamine}",
      journal = {\aap},
         year = 2021,
        month = sep,
       volume = {653},
          eid = {A116},
        pages = {A116},
          doi = {10.1051/0004-6361/202140782},
       adsurl = {https://ui.adsabs.harvard.edu/abs/2021A&A...653A.116R}
}

@ARTICLE{rachid2020,
       author = {{Rachid}, M.~G. and {Terwisscha van Scheltinga}, J. and {Koletzki}, D. and {Linnartz}, H.},
        title = "{Infrared spectra of complex organic molecules in astronomically relevant ice mixtures. II. Acetone}",
      journal = {\aap},
         year = 2020,
        month = jul,
       volume = {639},
          eid = {A4},
        pages = {A4},
          doi = {10.1051/0004-6361/202037497},
       adsurl = {https://ui.adsabs.harvard.edu/abs/2020A&A...639A...4R}
}

@ARTICLE{scheltinga2021,
       author = {{Terwisscha van Scheltinga}, Jeroen and {Marcandalli}, Giulia and {McClure}, Melissa K. and {Hogerheijde}, Michiel R. and {Linnartz}, Harold},
        title = "{Infrared spectra of complex organic molecules in astronomically relevant ice matrices. III. Methyl formate and its tentative solid-state detection}",
      journal = {arXiv e-prints},
         year = 2021,
        month = may,
          eid = {arXiv:2105.02226},
        pages = {arXiv:2105.02226},
archivePrefix = {arXiv},
       eprint = {2105.02226},
 primaryClass = {astro-ph.SR},
       adsurl = {https://ui.adsabs.harvard.edu/abs/2021arXiv210502226T}
}

@ARTICLE{rocha2017,
       author = {{Rocha}, W.~R.~M. and {Pilling}, S. and {de Barros}, A.~L.~F. and {Andrade}, D.~P.~P. and {Rothard}, H. and {Boduch}, P.},
        title = "{Infrared complex refractive index of astrophysical ices exposed to cosmic rays simulated in the laboratory}",
      journal = {\mnras},
         year = 2017,
        month = jan,
       volume = {464},
       number = {1},
        pages = {754-767},
          doi = {10.1093/mnras/stw2398},
       adsurl = {https://ui.adsabs.harvard.edu/abs/2017MNRAS.464..754R}
}

@ARTICLE{gerakins1995,
       author = {{Gerakines}, P.~A. and {Schutte}, W.~A. and {Greenberg}, J.~M. and {van Dishoeck}, E.~F.},
        title = "{The infrared band strengths of H\_2\_O, CO and CO\_2\_ in laboratory simulations of astrophysical ice mixtures.}",
      journal = {\aap},
         year = 1995,
        month = apr,
       volume = {296},
        pages = {810},
          doi = {10.48550/arXiv.astro-ph/9409076},
archivePrefix = {arXiv},
       eprint = {astro-ph/9409076},
 primaryClass = {astro-ph},
       adsurl = {https://ui.adsabs.harvard.edu/abs/1995A&A...296..810G}
}

@ARTICLE{rocha2024,
       author = {{Rocha}, W.~R.~M. and {van Dishoeck}, E.~F. and {Ressler}, M.~E. and {van Gelder}, M.~L. and {Slavicinska}, K. and {Brunken}, N.~G.~C. and {Linnartz}, H. and {Ray}, T.~P. and {Beuther}, H. and {Caratti o Garatti}, A. and {Geers}, V. and {Kavanagh}, P.~J. and {Klaassen}, P.~D. and {Justtanont}, K. and {Chen}, Y. and {Francis}, L. and {Gieser}, C. and {Perotti}, G. and {Tychoniec}, {\L}. and {Barsony}, M. and {Majumdar}, L. and {le Gouellec}, V.~J.~M. and {Chu}, L.~E.~U. and {Lew}, B.~W.~P. and {Henning}, Th. and {Wright}, G.},
        title = "{JWST Observations of Young protoStars (JOYS+): Detecting icy complex organic molecules and ions. I. CH$_{4}$, SO$_{2}$, HCOO$^{{\ensuremath{-}}}$, OCN$^{{\ensuremath{-}}}$, H$_{2}$CO, HCOOH, CH$_{3}$CH$_{2}$OH, CH$_{3}$CHO, CH$_{3}$OCHO, and CH$_{3}$COOH}",
      journal = {\aap},
         year = 2024,
        month = mar,
       volume = {683},
          eid = {A124},
        pages = {A124},
          doi = {10.1051/0004-6361/202348427},
archivePrefix = {arXiv},
       eprint = {2312.06834},
 primaryClass = {astro-ph.SR},
       adsurl = {https://ui.adsabs.harvard.edu/abs/2024A&A...683A.124R}
}

@article{abplanalp2016,
  adsurl = {https://ui.adsabs.harvard.edu/abs/2016CPL...644...79A},
  author = {Abplanalp, Matthew J. and Förstel, Marko and Kaiser, Ralf I.},
  doi = {10.1016/j.cplett.2015.11.029},
  journal = {Chemical Physics Letters},
  month = {jan},
  pages = {79-98},
  title = {Exploiting single photon vacuum ultraviolet photoionization to unravel the synthesis of complex organic molecules in interstellar ices},
  volume = {644},
  year = {2016}
}

@article{altwegg2019,
  adsurl = {https://ui.adsabs.harvard.edu/abs/2019ARA&A..57..113A},
  archiveprefix = {arXiv},
  author = {Altwegg, Kathrin and Balsiger, Hans and Fuselier, Stephen A.},
  doi = {10.1146/annurev-astro-091918-104409},
  eprint = {1908.04046},
  journal = {\araa},
  month = {aug},
  pages = {113-155},
  primaryclass = {astro-ph.EP},
  title = {Cometary Chemistry and the Origin of Icy Solar System Bodies: The View After Rosetta},
  volume = {57},
  year = {2019}
}

@article{bernstein1995,
  adsurl = {https://ui.adsabs.harvard.edu/abs/1995ApJ...454..327B},
  author = {Bernstein, Max P. and Sandford, Scott A. and Allamandola, Louis J. and Chang, Sherwood and Scharberg, Maureen A.},
  doi = {10.1086/176485},
  journal = {\apj},
  month = {nov},
  pages = {327},
  title = {Organic Compounds Produced by Photolysis of Realistic Interstellar and Cometary Ice Analogs Containing Methanol},
  volume = {454},
  year = {1995}
}

@article{bisschop2007,
  adsurl = {https://ui.adsabs.harvard.edu/abs/2007A&A...470..749B},
  archiveprefix = {arXiv},
  author = {Bisschop, S.~E. and Fuchs, G.~W. and Boogert, A.~C.~A. and van Dishoeck, E.~F. and Linnartz, H.},
  doi = {10.1051/0004-6361:20077464},
  eprint = {0705.0002},
  journal = {åp},
  month = {aug},
  number = {2},
  pages = {749-759},
  primaryclass = {astro-ph},
  title = {Infrared spectroscopy of HCOOH in interstellar ice analogues},
  volume = {470},
  year = {2007}
}

@article{boogert1997,
  adsurl = {https://ui.adsabs.harvard.edu/abs/1997A&A...317..929B},
  author = {Boogert, A.~C.~A. and Schutte, W.~A. and Helmich, F.~P. and Tielens, A.~G.~G.~M. and Wooden, D.~H.},
  journal = {åp},
  month = {feb},
  pages = {929-941},
  title = {Infrared observations and laboratory simulations of interstellar CH_4_ and SO_2_.},
  volume = {317},
  year = {1997}
}

@article{boogert2008,
  adsurl = {https://ui.adsabs.harvard.edu/abs/2008ApJ...678..985B},
  archiveprefix = {arXiv},
  author = {Boogert, A.~C.~A. and Pontoppidan, K.~M. and Knez, C. and Lahuis, F. and Kessler-Silacci, J. and van Dishoeck, E.~F. and Blake, G.~A. and Augereau, J.-C. and Bisschop, S.~E. and Bottinelli, S. and Brooke, T.~Y. and Brown, J. and Crapsi, A. and Evans, II, N.~J. and Fraser, H.~J. and Geers, V. and Huard, T.~L. and Jørgensen, J.~K. and Öberg, K.~I. and Allen, L.~E. and Harvey, P.~M. and Koerner, D.~W. and Mundy, L.~G. and Padgett, D.~L. and Sargent, A.~I. and Stapelfeldt, K.~R.},
  doi = {10.1086/533425},
  eprint = {0801.1167},
  journal = {\apj},
  month = {may},
  number = {2},
  pages = {985-1004},
  primaryclass = {astro-ph},
  title = {The c2d Spitzer Spectroscopic Survey of Ices around Low-Mass Young Stellar Objects. I. H$_2$O and the 5-8 \ensuremathμm Bands},
  volume = {678},
  year = {2008}
}

@article{boogert2015,
  adsurl = {https://ui.adsabs.harvard.edu/abs/2015ARA&A..53..541B},
  archiveprefix = {arXiv},
  author = {Boogert, A.~C. Adwin and Gerakines, Perry A. and Whittet, Douglas C.~B.},
  doi = {10.1146/annurev-astro-082214-122348},
  eprint = {1501.05317},
  journal = {\araa},
  month = {aug},
  pages = {541-581},
  primaryclass = {astro-ph.GA},
  title = {Observations of the icy universe.},
  volume = {53},
  year = {2015}
}

@article{brunken2024,
  adsurl = {https://ui.adsabs.harvard.edu/abs/2024A&A...685A..27B},
  archiveprefix = {arXiv},
  author = {Brunken, Nashanty G.~C. and Rocha, Will R.~M. and van Dishoeck, Ewine F. and Gutermuth, Robert and Tyagi, Himanshu and Slavicinska, Katerina and Nazari, Pooneh and Megeath, S. Thomas and Evans, II, Neal J. and Narang, Mayank and Manoj, P. and Rubinstein, Adam E. and Watson, Dan M. and Looney, Leslie W. and Linnartz, Harold and Caratti o Garatti, Alessio and Beuther, Henrik and Linz, Hendrik and Klaassen, Pamela and Poteet, Charles A. and Federman, Samuel and Anglada, Guillem and Atnagulov, Prabhani and Bourke, Tyler L. and Fischer, William J. and Furlan, Elise and Green, Joel and Habel, Nolan and Hartmann, Lee and Karnath, Nicole and Osorio, Mayra and Muzerolle Page, James and Pokhrel, Riwaj and Rahatgaonkar, Rohan and Sheehan, Patrick and Stanke, Thomas and Stutz, Amelia M. and Tobin, John J. and Tychoniec, Lukasz and Wolk, Scott and Yang, Yao-Lun},
  doi = {10.1051/0004-6361/202348718},
  eid = {A27},
  eprint = {2402.04314},
  journal = {\aap},
  month = {may},
  pages = {A27},
  primaryclass = {astro-ph.GA},
  title = {JWST observations of $^13$CO$_2$ ice. Tracing the chemical environment and thermal history of ices in protostellar envelopes},
  volume = {685},
  year = {2024}
}

@article{chen2024,
  adsurl = {https://ui.adsabs.harvard.edu/abs/2024A&A...690A.205C},
  archiveprefix = {arXiv},
  author = {Chen, Y. and Rocha, W.~R.~M. and van Dishoeck, E.~F. and van Gelder, M.~L. and Nazari, P. and Slavicinska, K. and Francis, L. and Tabone, B. and Ressler, M.~E. and Klaassen, P.~D. and Beuther, H. and Boogert, A.~C.~A. and Gieser, C. and Kavanagh, P.~J. and Perotti, G. and Le Gouellec, V.~J.~M. and Majumdar, L. and Güdel, M. and Henning, Th.},
  doi = {10.1051/0004-6361/202450706},
  eid = {A205},
  eprint = {2407.20066},
  journal = {\aap},
  month = {oct},
  pages = {A205},
  primaryclass = {astro-ph.GA},
  title = {JOYS+: The link between the ice and gas of complex organic molecules: Comparing JWST and ALMA data of two low-mass protostars},
  volume = {690},
  year = {2024}
}

@article{chuang2020,
  adsurl = {https://ui.adsabs.harvard.edu/abs/2020A&A...635A.199C},
  archiveprefix = {arXiv},
  author = {Chuang, K.-J. and Fedoseev, G. and Qasim, D. and Ioppolo, S. and Jäger, C. and Henning, Th. and Palumbo, M.~E. and van Dishoeck, E.~F. and Linnartz, H.},
  doi = {10.1051/0004-6361/201937302},
  eid = {A199},
  eprint = {2002.06971},
  journal = {\aap},
  month = {mar},
  pages = {A199},
  primaryclass = {astro-ph.SR},
  title = {Formation of complex molecules in translucent clouds: acetaldehyde, vinyl alcohol, ketene, and ethanol via ``nonenergetic'' processing of C$_2$H$_2$ ice},
  volume = {635},
  year = {2020}
}

@article{cleeves2014,
  adsurl = {https://ui.adsabs.harvard.edu/abs/2014Sci...345.1590C},
  archiveprefix = {arXiv},
  author = {Cleeves, L. Ilsedore and Bergin, Edwin A. and Alexander, Conel M.~O. 'D. and Du, Fujun and Graninger, Dawn and Öberg, Karin I. and Harries, Tim J.},
  doi = {10.1126/science.1258055},
  eprint = {1409.7398},
  journal = {Science},
  month = {sep},
  number = {6204},
  pages = {1590-1593},
  primaryclass = {astro-ph.SR},
  title = {The ancient heritage of water ice in the solar system},
  volume = {345},
  year = {2014}
}

@article{collings2004,
  adsurl = {https://ui.adsabs.harvard.edu/abs/2004MNRAS.354.1133C},
  author = {Collings, Mark P. and Anderson, Mark A. and Chen, Rui and Dever, John W. and Viti, Serena and Williams, David A. and McCoustra, Martin R.~S.},
  doi = {10.1111/j.1365-2966.2004.08272.x},
  journal = {\mnras},
  month = {nov},
  number = {4},
  pages = {1133-1140},
  title = {A laboratory survey of the thermal desorption of astrophysically relevant molecules},
  volume = {354},
  year = {2004}
}

@article{drozdovskaya2016,
  adsurl = {https://ui.adsabs.harvard.edu/abs/2016MNRAS.462..977D},
  archiveprefix = {arXiv},
  author = {Drozdovskaya, Maria N. and Walsh, Catherine and van Dishoeck, Ewine F. and Furuya, Kenji and Marboeuf, Ulysse and Thiabaud, Amaury and Harsono, Daniel and Visser, Ruud},
  doi = {10.1093/mnras/stw1632},
  eprint = {1607.07861},
  journal = {\mnras},
  month = {oct},
  number = {1},
  pages = {977-993},
  primaryclass = {astro-ph.EP},
  title = {Cometary ices in forming protoplanetary disc midplanes},
  volume = {462},
  year = {2016}
}

@article{drozdovskaya2019,
  adsurl = {https://ui.adsabs.harvard.edu/abs/2019MNRAS.490...50D},
  archiveprefix = {arXiv},
  author = {Drozdovskaya, Maria N. and van Dishoeck, Ewine F. and Rubin, Martin and Jørgensen, Jes K. and Altwegg, Kathrin},
  doi = {10.1093/mnras/stz2430},
  eprint = {1908.11290},
  journal = {\mnras},
  month = {nov},
  number = {1},
  pages = {50-79},
  primaryclass = {astro-ph.SR},
  title = {Ingredients for solar-like systems: protostar IRAS 16293-2422 B versus comet 67P/Churyumov-Gerasimenko},
  volume = {490},
  year = {2019}
}

@inproceedings{dunham2014,
  adsurl = {https://ui.adsabs.harvard.edu/abs/2014prpl.conf..195D},
  archiveprefix = {arXiv},
  author = {Dunham, M.~M. and Stutz, A.~M. and Allen, L.~E. and Evans, II, N.~J. and Fischer, W.~J. and Megeath, S.~T. and Myers, P.~C. and Offner, S.~S.~R. and Poteet, C.~A. and Tobin, J.~J. and Vorobyov, E.~I.},
  booktitle = {Protostars and Planets VI},
  doi = {10.2458/azu_uapress_9780816531240-ch009},
  editor = {Beuther, Henrik and Klessen, Ralf S. and Dullemond, Cornelis P. and Henning, Thomas},
  eprint = {1401.1809},
  month = {jan},
  pages = {195-218},
  primaryclass = {astro-ph.GA},
  title = {The Evolution of Protostars: Insights from Ten Years of Infrared Surveys with Spitzer and Herschel},
  year = {2014}
}

@article{ehrenfreund1999,
  adsurl = {https://ui.adsabs.harvard.edu/abs/1999A&A...350..240E},
  author = {Ehrenfreund, P. and Kerkhof, O. and Schutte, W.~A. and Boogert, A.~C.~A. and Gerakines, P.~A. and Dartois, E. and D'Hendecourt, L. and Tielens, A.~G.~G.~M. and van Dishoeck, E.~F. and Whittet, D.~C.~B.},
  journal = {\aap},
  month = {oct},
  pages = {240-253},
  title = {Laboratory studies of thermally processed H_2O-CH_3OH-CO_2 ice mixtures and their astrophysical implications},
  volume = {350},
  year = {1999}
}

@article{fray2016,
  adsurl = {https://ui.adsabs.harvard.edu/abs/2016Natur.538...72F},
  author = {Fray, Nicolas and Bardyn, Anaı̈s and Cottin, Hervé and Altwegg, Kathrin and Baklouti, Donia and Briois, Christelle and Colangeli, Luigi and Engrand, Cécile and Fischer, Henning and Glasmachers, Albrecht and Grün, Eberhard and Haerendel, Gerhard and Henkel, Hartmut and Höfner, Herwig and Hornung, Klaus and Jessberger, Elmar K. and Koch, Andreas and Krüger, Harald and Langevin, Yves and Lehto, Harry and Lehto, Kirsi and Le Roy, Léna and Merouane, Sihane and Modica, Paola and Orthous-Daunay, François-Régis and Paquette, John and Raulin, François and Rynö, Jouni and Schulz, Rita and Silén, Johan and Siljeström, Sandra and Steiger, Wolfgang and Stenzel, Oliver and Stephan, Thomas and Thirkell, Laurent and Thomas, Roger and Torkar, Klaus and Varmuza, Kurt and Wanczek, Karl-Peter and Zaprudin, Boris and Kissel, Jochen and Hilchenbach, Martin},
  doi = {10.1038/nature19320},
  journal = {\nat},
  month = {oct},
  number = {7623},
  pages = {72-74},
  title = {High-molecular-weight organic matter in the particles of comet 67P/Churyumov-Gerasimenko},
  volume = {538},
  year = {2016}
}

@article{furuya2017,
  adsurl = {https://ui.adsabs.harvard.edu/abs/2017A&A...599A..40F},
  archiveprefix = {arXiv},
  author = {Furuya, K. and Drozdovskaya, M.~N. and Visser, R. and van Dishoeck, E.~F. and Walsh, C. and Harsono, D. and Hincelin, U. and Taquet, V.},
  doi = {10.1051/0004-6361/201629269},
  eid = {A40},
  eprint = {1610.07286},
  journal = {\aap},
  month = {mar},
  pages = {A40},
  primaryclass = {astro-ph.GA},
  title = {Water delivery from cores to disks: Deuteration as a probe of the prestellar inheritance of H$_2$O},
  volume = {599},
  year = {2017}
}

@article{garrod2022,
  adsurl = {https://ui.adsabs.harvard.edu/abs/2022ApJS..259....1G},
  archiveprefix = {arXiv},
  author = {Garrod, Robin T. and Jin, Miwha and Matis, Kayla A. and Jones, Dylan and Willis, Eric R. and Herbst, Eric},
  doi = {10.3847/1538-4365/ac3131},
  eid = {1},
  eprint = {2110.09743},
  journal = {\apjs},
  month = {mar},
  number = {1},
  pages = {1},
  primaryclass = {astro-ph.GA},
  title = {Formation of Complex Organic Molecules in Hot Molecular Cores through Nondiffusive Grain-surface and Ice-mantle Chemistry},
  volume = {259},
  year = {2022}
}

@article{gerakines1999,
  adsurl = {https://ui.adsabs.harvard.edu/abs/1999ApJ...522..357G},
  author = {Gerakines, P.~A. and Whittet, D.~C.~B. and Ehrenfreund, P. and Boogert, A.~C.~A. and Tielens, A.~G.~G.~M. and Schutte, W.~A. and Chiar, J.~E. and van Dishoeck, E.~F. and Prusti, T. and Helmich, F.~P. and de Graauw, Th.},
  doi = {10.1086/307611},
  journal = {\apj},
  month = {sep},
  number = {1},
  pages = {357-377},
  title = {Observations of Solid Carbon Dioxide in Molecular Clouds with the Infrared Space Observatory},
  volume = {522},
  year = {1999}
}

@article{maitrey2025,
  adsurl = {https://ui.adsabs.harvard.edu/abs/2025A&A...699A.332M},
  archiveprefix = {arXiv},
  author = {Maitrey, S. and Majumdar, L. and Manilal, V. and Srivastava, B. and Rayalacheruvu, P. and Willacy, K. and Herbst, E.},
  doi = {10.1051/0004-6361/202554717},
  eid = {A332},
  eprint = {2504.18138},
  journal = {åp},
  month = {jul},
  pages = {A332},
  primaryclass = {astro-ph.GA},
  title = {Role of diffusive and nondiffusive grain-surface processes in cold cores: Insights from the PEGASIS three-phase astrochemical model},
  volume = {699},
  year = {2025}
}

@article{mcclure2023,
  adsurl = {https://ui.adsabs.harvard.edu/abs/2023NatAs...7..431M},
  archiveprefix = {arXiv},
  author = {McClure, M.~K. and Rocha, W.~R.~M. and Pontoppidan, K.~M. and Crouzet, N. and Chu, L.~E.~U. and Dartois, E. and Lamberts, T. and Noble, J.~A. and Pendleton, Y.~J. and Perotti, G. and Qasim, D. and Rachid, M.~G. and Smith, Z.~L. and Sun, Fengwu and Beck, Tracy L. and Boogert, A.~C.~A. and Brown, W.~A. and Caselli, P. and Charnley, S.~B. and Cuppen, Herma M. and Dickinson, H. and Drozdovskaya, M.~N. and Egami, E. and Erkal, J. and Fraser, H. and Garrod, R.~T. and Harsono, D. and Ioppolo, S. and Jiménez-Serra, I. and Jin, M. and Jørgensen, J.~K. and Kristensen, L.~E. and Lis, D.~C. and McCoustra, M.~R.~S. and McGuire, Brett A. and Melnick, G.~J. and Öberg, Karin I. and Palumbo, M.~E. and Shimonishi, T. and Sturm, J.~A. and van Dishoeck, E.~F. and Linnartz, H.},
  doi = {10.1038/s41550-022-01875-w},
  eprint = {2301.09140},
  journal = {Nature Astronomy},
  month = {apr},
  pages = {431-443},
  primaryclass = {astro-ph.GA},
  title = {An Ice Age JWST inventory of dense molecular cloud ices},
  volume = {7},
  year = {2023}
}

@article{mispelaer2012,
  adsurl = {https://ui.adsabs.harvard.edu/abs/2012A&A...540A..40M},
  author = {Mispelaer, F. and Theule, P. and Duvernay, F. and Roubin, P. and Chiavassa, T.},
  doi = {10.1051/0004-6361/201117128},
  eid = {A40},
  journal = {\aap},
  month = {apr},
  pages = {A40},
  title = {Kinetics of OCN$^-$ formation from the HNCO + NH$_3$ solid-state thermal reaction},
  volume = {540},
  year = {2012}
}

@article{mumma2011,
  adsurl = {https://ui.adsabs.harvard.edu/abs/2011ARA&A..49..471M},
  author = {Mumma, Michael J. and Charnley, Steven B.},
  doi = {10.1146/annurev-astro-081309-130811},
  journal = {\araa},
  month = {sep},
  number = {1},
  pages = {471-524},
  title = {The Chemical Composition of Comets—Emerging Taxonomies and Natal Heritage},
  volume = {49},
  year = {2011}
}

@article{munozcaro2003,
  adsurl = {https://ui.adsabs.harvard.edu/abs/2003A&A...412..121M},
  author = {Muñoz Caro, G.~M. and Schutte, W.~A.},
  doi = {10.1051/0004-6361:20031408},
  journal = {\aap},
  month = {dec},
  pages = {121-132},
  title = {UV-photoprocessing of interstellar ice analogs: New infrared spectroscopic results},
  volume = {412},
  year = {2003}
}

@article{myers1993,
  adsurl = {https://ui.adsabs.harvard.edu/abs/1993ApJ...413L..47M},
  author = {Myers, P.~C. and Ladd, E.~F.},
  doi = {10.1086/186956},
  journal = {\apjl},
  month = {aug},
  pages = {L47},
  title = {Bolometric Temperatures of Young Stellar Objects},
  volume = {413},
  year = {1993}
}

@article{novozamsky2001,
  adsurl = {https://ui.adsabs.harvard.edu/abs/2001A&A...379..588N},
  author = {Novozamsky, J.~H. and Schutte, W.~A. and Keane, J.~V.},
  doi = {10.1051/0004-6361:20011332},
  journal = {\aap},
  month = {nov},
  pages = {588-591},
  title = {Further evidence for the assignment of the XCN band in astrophysical ice analogs to OCN$^-$. Spectroscopy and deuterium shift},
  volume = {379},
  year = {2001}
}

@article{oberg2007,
  adsurl = {https://ui.adsabs.harvard.edu/abs/2007ApJ...662L..23O},
  author = {Öberg, Karin I. and Fuchs, Guido W. and Awad, Zainab and Fraser, Helen J. and Schlemmer, Stephan and van Dishoeck, Ewine F. and Linnartz, Harold},
  doi = {10.1086/519281},
  journal = {\apjl},
  month = {jun},
  number = {1},
  pages = {L23-L26},
  title = {Photodesorption of CO Ice},
  volume = {662},
  year = {2007}
}

@ARTICLE{oberg2011b,
       author = {{{\"O}berg}, Karin I. and {Murray-Clay}, Ruth and {Bergin}, Edwin A.},
        title = "{The Effects of Snowlines on C/O in Planetary Atmospheres}",
      journal = {\apjl},
         year = 2011,
        month = dec,
       volume = {743},
       number = {1},
          eid = {L16},
        pages = {L16},
          doi = {10.1088/2041-8205/743/1/L16},
archivePrefix = {arXiv},
       eprint = {1110.5567},
 primaryClass = {astro-ph.GA},
       adsurl = {https://ui.adsabs.harvard.edu/abs/2011ApJ...743L..16O}
}

@article{oberg2021,
  adsurl = {https://ui.adsabs.harvard.edu/abs/2021ApJS..257....1O},
  archiveprefix = {arXiv},
  author = {Öberg, Karin I. and Guzmán, Viviana V. and Walsh, Catherine and Aikawa, Yuri and Bergin, Edwin A. and Law, Charles J. and Loomis, Ryan A. and Alarcón, Felipe and Andrews, Sean M. and Bae, Jaehan and Bergner, Jennifer B. and Boehler, Yann and Booth, Alice S. and Bosman, Arthur D. and Calahan, Jenny K. and Cataldi, Gianni and Cleeves, L. Ilsedore and Czekala, Ian and Furuya, Kenji and Huang, Jane and Ilee, John D. and Kurtovic, Nicolas T. and Le Gal, Romane and Liu, Yao and Long, Feng and Ménard, François and Nomura, Hideko and Pérez, Laura M. and Qi, Chunhua and Schwarz, Kamber R. and Sierra, Anibal and Teague, Richard and Tsukagoshi, Takashi and Yamato, Yoshihide and van't Hoff, Merel L.~R. and Waggoner, Abygail R. and Wilner, David J. and Zhang, Ke},
  doi = {10.3847/1538-4365/ac1432},
  eid = {1},
  eprint = {2109.06268},
  journal = {\apjs},
  month = {nov},
  number = {1},
  pages = {1},
  primaryclass = {astro-ph.EP},
  title = {Molecules with ALMA at Planet-forming Scales (MAPS). I. Program Overview and Highlights},
  volume = {257},
  year = {2021}
}

@article{rachid2022,
  adsurl = {https://ui.adsabs.harvard.edu/abs/2022A&A...665A..89R},
  archiveprefix = {arXiv},
  author = {Rachid, M.~G. and Rocha, W.~R.~M. and Linnartz, H.},
  doi = {10.1051/0004-6361/202243417},
  eid = {A89},
  eprint = {2207.12502},
  journal = {åp},
  month = {sep},
  pages = {A89},
  primaryclass = {astro-ph.GA},
  title = {Infrared spectra of complex organic molecules in astronomically relevant ice mixtures. V. Methyl cyanide (acetonitrile)},
  volume = {665},
  year = {2022}
}

@article{rayalacheruvu2025,
  adsurl = {https://ui.adsabs.harvard.edu/abs/2025ApJS..281...51R},
  archiveprefix = {arXiv},
  author = {Rayalacheruvu, Prathap and Majumdar, Liton and Rocha, W.~R.~M. and Ressler, Michael E. and Giri, Pabitra Ranjan and Maitrey, S. and Willacy, Karen and Lis, D.~C. and Chen, Yuan and Klaassen, P.~D.},
  doi = {10.3847/1538-4365/ae112f},
  eid = {51},
  eprint = {2506.15358},
  journal = {\apjs},
  month = {dec},
  number = {2},
  pages = {51},
  primaryclass = {astro-ph.GA},
  title = {Expanding the Ice Inventory of NGC 1333 IRAS 2A with INDRA Using JWST Observations: Tracing Organic Refractories and Beyond},
  volume = {281},
  year = {2025}
}

@article{rocha2025,
  adsurl = {https://ui.adsabs.harvard.edu/abs/2025A&A...693A.288R},
  archiveprefix = {arXiv},
  author = {Rocha, W.~R.~M. and McClure, M.~K. and Sturm, J.~A. and Beck, T.~L. and Smith, Z.~L. and Dickinson, H. and Sun, F. and Egami, E. and Boogert, A.~C.~A. and Fraser, H.~J. and Dartois, E. and Jimenez-Serra, I. and Noble, J.~A. and Bergner, J. and Caselli, P. and Charnley, S.~B. and Chiar, J. and Chu, L. and Cooke, I. and Crouzet, N. and van Dishoeck, E.~F. and Drozdovskaya, M.~N. and Garrod, R. and Harsono, D. and Ioppolo, S. and Jin, M. and Jørgensen, J.~K. and Lamberts, T. and Lis, D.~C. and Melnick, G.~J. and McGuire, B.~A. and Öberg, K.~I. and Palumbo, M.~E. and Pendleton, Y.~J. and Perotti, G. and Qasim, D. and Shope, B. and Urso, R.~G. and Viti, S. and Linnartz, H.},
  doi = {10.1051/0004-6361/202451505},
  eid = {A288},
  eprint = {2411.19651},
  journal = {åp},
  month = {jan},
  pages = {A288},
  primaryclass = {astro-ph.SR},
  title = {Ice inventory towards the protostar Ced 110 IRS4 observed with the James Webb Space Telescope: Results from the Early Release Science Ice Age program},
  volume = {693},
  year = {2025}
}

@article{rubin2019,
  adsurl = {https://ui.adsabs.harvard.edu/abs/2019MNRAS.489..594R},
  archiveprefix = {arXiv},
  author = {Rubin, Martin and Altwegg, Kathrin and Balsiger, Hans and Berthelier, Jean-Jacques and Combi, Michael R. and De Keyser, Johan and Drozdovskaya, Maria and Fiethe, Björn and Fuselier, Stephen A. and Gasc, Sébastien and Gombosi, Tamas I. and Hänni, Nora and Hansen, Kenneth C. and Mall, Urs and Rème, Henri and Schroeder, Isaac R.~H.~G. and Schuhmann, Markus and Sémon, Thierry and Waite, Jack H. and Wampfler, Susanne F. and Wurz, Peter},
  doi = {10.1093/mnras/stz2086},
  eprint = {1907.11044},
  journal = {\mnras},
  month = {oct},
  number = {1},
  pages = {594-607},
  primaryclass = {astro-ph.EP},
  title = {Elemental and molecular abundances in comet 67P/Churyumov-Gerasimenko},
  volume = {489},
  year = {2019}
}

@article{schutte1999,
  adsurl = {https://ui.adsabs.harvard.edu/abs/2003A&A...398.1049S},
  archiveprefix = {arXiv},
  author = {Schutte, W.~A. and Khanna, R.~K.},
  doi = {10.1051/0004-6361:20021705},
  eprint = {astro-ph/0212230},
  journal = {\aap},
  month = {feb},
  pages = {1049-1062},
  primaryclass = {astro-ph},
  title = {Origin of the 6.85 \ensuremathμm band near young stellar objects:  The ammonium ion (NH$_4$$^+$) revisited},
  volume = {398},
  year = {2003}
}

@article{slavicinska2023,
  adsurl = {https://ui.adsabs.harvard.edu/abs/2023A&A...677A..13S},
  archiveprefix = {arXiv},
  author = {Slavicinska, K. and Rachid, M.~G. and Rocha, W.~R.~M. and Chuang, K.-J. and van Dishoeck, E.~F. and Linnartz, H.},
  doi = {10.1051/0004-6361/202346996},
  eid = {A13},
  eprint = {2307.04790},
  journal = {\aap},
  month = {sep},
  pages = {A13},
  primaryclass = {astro-ph.GA},
  title = {The hunt for formamide in interstellar ices. A toolkit of laboratory infrared spectra in astronomically relevant ice mixtures and comparisons to ISO, Spitzer, and JWST observations},
  volume = {677},
  year = {2023}
}

@article{slavicinska2025b,
  adsurl = {https://ui.adsabs.harvard.edu/abs/2025ApJ...986L..19S},
  archiveprefix = {arXiv},
  author = {Slavicinska, Katerina and Tychoniec, Lukasz and Navarro, Marı́a Gabriela and van Dishoeck, Ewine F. and Tobin, John J. and van Gelder, Martijn L. and Chen, Yuan and Boogert, A.~C. Adwin and Drechsler, W. Blake and Beuther, Henrik and Caratti o Garatti, Alessio and Megeath, S. Thomas and Klaassen, Pamela and Looney, Leslie W. and Kavanagh, Patrick J. and Brunken, Nashanty G.~C. and Sheehan, Patrick and Fischer, William J.},
  doi = {10.3847/2041-8213/addb45},
  eid = {L19},
  eprint = {2505.14686},
  journal = {\apjl},
  month = {jun},
  number = {2},
  pages = {L19},
  primaryclass = {astro-ph.SR},
  title = {HDO Ice Detected toward an Isolated Low-mass Protostar with JWST},
  volume = {986},
  year = {2025}
}

@article{scheltinga2018,
  adsurl = {https://ui.adsabs.harvard.edu/abs/2018A&A...611A..35T},
  archiveprefix = {arXiv},
  author = {Terwisscha van Scheltinga, J. and Ligterink, N.~F.~W. and Boogert, A.~C.~A. and van Dishoeck, E.~F. and Linnartz, H.},
  doi = {10.1051/0004-6361/201731998},
  eid = {A35},
  eprint = {1712.04796},
  journal = {\aap},
  month = {mar},
  pages = {A35},
  primaryclass = {astro-ph.SR},
  title = {Infrared spectra of complex organic molecules in astronomically relevant ice matrices. I. Acetaldehyde, ethanol, and dimethyl ether},
  volume = {611},
  year = {2018}
}

@article{terwisscha2021,
       author = {{Terwisscha van Scheltinga}, Jeroen and {Marcandalli}, Giulia and {McClure}, Melissa K. and {Hogerheijde}, Michiel R. and {Linnartz}, Harold},
        title = "{Infrared spectra of complex organic molecules in astronomically relevant ice matrices. III. Methyl formate and its tentative solid-state detection}",
      journal = {\aap},
         year = 2021,
        month = jul,
       volume = {651},
          eid = {A95},
        pages = {A95},
          doi = {10.1051/0004-6361/202140723},
archivePrefix = {arXiv},
       eprint = {2105.02226},
 primaryClass = {astro-ph.SR},
       adsurl = {https://scixplorer.org/abs/2021A&A...651A..95T}
}

@article{tobin2016,
  adsurl = {https://ui.adsabs.harvard.edu/abs/2016ApJ...818...73T},
  archiveprefix = {arXiv},
  author = {Tobin, John J. and Looney, Leslie W. and Li, Zhi-Yun and Chandler, Claire J. and Dunham, Michael M. and Segura-Cox, Dominique and Sadavoy, Sarah I. and Melis, Carl and Harris, Robert J. and Kratter, Kaitlin and Perez, Laura},
  doi = {10.3847/0004-637X/818/1/73},
  eid = {73},
  eprint = {1601.00692},
  journal = {\apj},
  month = {feb},
  number = {1},
  pages = {73},
  primaryclass = {astro-ph.SR},
  title = {The VLA Nascent Disk and Multiplicity Survey of Perseus Protostars (VANDAM). II. Multiplicity of Protostars in the Perseus Molecular Cloud},
  volume = {818},
  year = {2016}
}

@article{vanbroekhuizen2004,
  adsurl = {https://ui.adsabs.harvard.edu/abs/2004A&A...415..425V},
  archiveprefix = {arXiv},
  author = {van Broekhuizen, F.~A. and Keane, J.~V. and Schutte, W.~A.},
  doi = {10.1051/0004-6361:20034161},
  eprint = {astro-ph/0311617},
  journal = {\aap},
  month = {feb},
  pages = {425-436},
  primaryclass = {astro-ph},
  title = {A quantitative analysis of OCN$^-$ formation in interstellar ice analogs},
  volume = {415},
  year = {2004}
}

@article{vandishoeck2006,
  adsurl = {https://ui.adsabs.harvard.edu/abs/2006PNAS..10312249V},
  author = {van Dishoeck, Ewine F.},
  doi = {10.1073/pnas.0602207103},
  journal = {Proceedings of the National Academy of Science},
  month = {aug},
  number = {33},
  pages = {12249-12256},
  title = {Chemistry in low-mass protostellar and protoplanetary regions},
  volume = {103},
  year = {2006}
}

@article{vandishoeck2025,
  adsurl = {https://ui.adsabs.harvard.edu/abs/2025A&A...699A.361V},
  archiveprefix = {arXiv},
  author = {van Dishoeck, E.~F. and Tychoniec, L. and Rocha, W.~R.~M. and Slavicinska, K. and Francis, L. and van Gelder, M.~L. and Ray, T.~P. and Beuther, H. and Caratti o Garatti, A. and Brunken, N.~G.~C. and Chen, Y. and Devaraj, R. and Geers, V.~C. and Gieser, C. and Greene, T.~P. and Justtanont, K. and Le Gouellec, V.~J.~M. and Kavanagh, P.~J. and Klaassen, P.~D. and Janssen, A.~G.~M. and Navarro, M.~G. and Nazari, P. and Notsu, S. and Perotti, G. and Ressler, M.~E. and Reyes, S.~D. and Sellek, A.~D. and Tabone, B. and Tap, C. and Theijssen, N.~C.~M.~A. and Colina, L. and Güdel, M. and Henning, Th. and Lagage, P.-O. and Östlin, G. and Vandenbussche, B. and Wright, G.~S.},
  doi = {10.1051/0004-6361/202554444},
  eid = {A361},
  eprint = {2505.08002},
  journal = {\aap},
  month = {jul},
  pages = {A361},
  primaryclass = {astro-ph.GA},
  title = {JWST Observations of Young protoStars (JOYS): Overview of program and early results},
  volume = {699},
  year = {2025}
}

@article{vangelder2024,
  adsurl = {https://ui.adsabs.harvard.edu/abs/2024A&A...682A..78V},
  archiveprefix = {arXiv},
  author = {van Gelder, M.~L. and Ressler, M.~E. and van Dishoeck, E.~F. and Nazari, P. and Tabone, B. and Black, J.~H. and Tychoniec, Ł. and Francis, L. and Barsony, M. and Beuther, H. and Caratti o Garatti, A. and Chen, Y. and Gieser, C. and le Gouellec, V.~J.~M. and Kavanagh, P.~J. and Klaassen, P.~D. and Lew, B.~W.~P. and Linnartz, H. and Majumdar, L. and Perotti, G. and Rocha, W.~R.~M.},
  doi = {10.1051/0004-6361/202348118},
  eid = {A78},
  eprint = {2311.17161},
  journal = {\aap},
  month = {feb},
  pages = {A78},
  primaryclass = {astro-ph.SR},
  title = {JOYS+: Mid-infrared detection of gas-phase SO$_2$ emission in a low-mass protostar. The case of NGC 1333 IRAS 2A: Hot core or accretion shock?},
  volume = {682},
  year = {2024}
}

@article{vangelder2024a,
  adsurl = {https://ui.adsabs.harvard.edu/abs/2024A&A...692A.197V},
  archiveprefix = {arXiv},
  author = {van Gelder, M.~L. and Francis, L. and van Dishoeck, E.~F. and Tychoniec, Ł. and Ray, T.~P. and Beuther, H. and Caratti o Garatti, A. and Chen, Y. and Devaraj, R. and Gieser, C. and Justtanont, K. and Kavanagh, P.~J. and Nazari, P. and Reyes, S. and Rocha, W.~R.~M. and Slavicinska, K. and Güdel, M. and Henning, Th. and Lagage, P.-O. and Wright, G.},
  doi = {10.1051/0004-6361/202451967},
  eid = {A197},
  eprint = {2410.01636},
  journal = {\aap},
  month = {dec},
  pages = {A197},
  primaryclass = {astro-ph.SR},
  title = {JWST Observations of Young protoStars (JOYS): Overview of gaseous molecular emission and absorption in low-mass protostars},
  volume = {692},
  year = {2024}
}

@article{vinogradoff2011,
  adsurl = {https://ui.adsabs.harvard.edu/abs/2011A&A...530A.128V},
  author = {Vinogradoff, V. and Duvernay, F. and Danger, G. and Theulé, P. and Chiavassa, T.},
  doi = {10.1051/0004-6361/201116688},
  eid = {A128},
  journal = {åp},
  month = {jun},
  pages = {A128},
  title = {New insight into the formation of hexamethylenetetramine (HMT) in interstellar and cometary ice analogs},
  volume = {530},
  year = {2011}
}

@article{visser2009,
  adsurl = {https://ui.adsabs.harvard.edu/abs/2009A&A...495..881V},
  archiveprefix = {arXiv},
  author = {Visser, R. and van Dishoeck, E.~F. and Doty, S.~D. and Dullemond, C.~P.},
  doi = {10.1051/0004-6361/200810846},
  eprint = {0901.1313},
  journal = {\aap},
  month = {mar},
  number = {3},
  pages = {881-897},
  primaryclass = {astro-ph.SR},
  title = {The chemical history of molecules in circumstellar disks. I. Ices},
  volume = {495},
  year = {2009}
}

@article{visser2011,
  adsurl = {https://ui.adsabs.harvard.edu/abs/2011A&A...534A.132V},
  archiveprefix = {arXiv},
  author = {Visser, R. and Doty, S.~D. and van Dishoeck, E.~F.},
  doi = {10.1051/0004-6361/201117249},
  eid = {A132},
  eprint = {1109.1741},
  journal = {\aap},
  month = {oct},
  pages = {A132},
  primaryclass = {astro-ph.GA},
  title = {The chemical history of molecules in circumstellar disks. II. Gas-phase species},
  volume = {534},
  year = {2011}
}
\end{document}